\documentclass[11pt]{article}
\pdfoutput=1
\usepackage{graphicx}
\graphicspath{{./figures/}}
\usepackage{appendix}
\usepackage{latexsym,amsmath,amsfonts,amssymb,booktabs}
\usepackage[font=small]{caption}
\usepackage{slashed,upgreek,amscd,cancel,tensor,color}
\usepackage{adjustbox}
\usepackage{soul}
\usepackage[normalem]{ulem}
\usepackage[numbers,compress,square]{natbib}
\usepackage{epsfig,latexsym}
\usepackage{amsmath}
\usepackage[pdfencoding=auto]{hyperref} 
\usepackage{url}
\numberwithin{equation}{section}
\usepackage{doi}
\usepackage{subcaption}
\definecolor{MyBlue}{rgb}{0.15,0.15,0.70}
\definecolor{linkblue}{rgb}{0,0,0.8}
\definecolor{linkgreen}{rgb}{0,0.5,0}

\hypersetup{
colorlinks=true,
citecolor=linkgreen,
linkcolor=linkblue,
urlcolor=linkblue
}

\input epsf
\usepackage{amssymb}
\usepackage{amsmath}
\usepackage{amsfonts}
\usepackage{upgreek}
\usepackage{latexsym}
\usepackage{stfloats}
\usepackage{afterpage}

\numberwithin{equation}{section}

\newcommand{\bea}{\begin{eqnarray}}
\newcommand{\eea}{\end{eqnarray}}
\newcommand{\be}{\begin{equation}}
\newcommand{\ee}{\end{equation}}

\newcommand{\kpv}{k_{\rm PV}}

\newcommand{\knl}{k_{\rm NL}}
\newcommand{\kvec}{\vec{k}}
\newcommand{\qvec}{\vec{q}}
\newcommand{\xvec}{\vec{x}}

\newcommand{\yvec}{\vec{y}}

\newcommand{\eqn}[1]{Eq.~(\ref{#1})}

\newcommand{\unitsk}{\, h \, { \rm Mpc^{-1}}}

\newcommand{\om}{\Omega_{\rm m}}

\newcommand{\xfl}{\xvec_{\rm fl}}

\newcommand{\andd}{\ , \quad \text{and}  \quad}

\newcommand{\secref}[1]{Sec.~\ref{#1}}

\newcommand{\appref}[1]{App.~\ref{#1}}
\newcommand{\figref}[1]{Fig.~\ref{#1}}
\newcommand{\tabref}[1]{Tab.~\ref{#1}}

\definecolor{linktest}{RGB}{25, 145, 73}
\definecolor{linklightblue}{RGB}{ 48, 122, 219}
\hypersetup{
colorlinks=true,
citecolor=linktest,
linkcolor=linklightblue,
urlcolor=linklightblue
}

 \definecolor{MattOrange}{rgb}{1.0,0.4,0.2}

\newcommand{\Comment}[1]{{}}

\begin{document}
\def\thefootnote{\fnsymbol{footnote}}
\setcounter{page}{1} \baselineskip=15.5pt \thispagestyle{empty}

\vspace*{-25mm}

\begin{flushright}
{\small CERN-TH-2026-367}
\end{flushright}


\begin{center}

{\Large \bf Late-time parity violation in tracer clustering}  \\[0.7cm]
{\large   Matthew Lewandowski \\[0.7cm]}

\end{center}

\begin{center}

\vspace{.0cm}

\begin{small}

{ \textit{  Theoretical Physics Department, CERN, 1211 Geneva, Switzerland}}
\vspace{.05in}

\end{small}
\end{center}

\vspace{0.5cm}

\begin{abstract}
We consider possible cosmological signals of parity violation generated at late times during the evolution of the Universe's large-scale structure, which could be present even if the primordial fluctuations preserve parity.  Using the Effective Field Theory of Large-Scale Structure, we derive leading parity-violating contributions to the bispectrum in redshift space and the trispectrum in real space, including both deterministic and stochastic contributions.  We find that two of the five quadrupoles of the redshift-space bispectrum, usually not considered in analyses of galaxy clustering, are sensitive exclusively to parity violation.  We also identify a particular non-local momentum dependence of the redshift-space trispectrum, a measurement of which would provide evidence for parity violation directly in the dark-matter sector.  In the presence of multiple fluids, such as cold dark matter and baryons, we find that contributions involving the relative velocity can be considerably less derivative suppressed and can have an enhanced squeezed limit, even for the equal-time bispectrum of a single tracer.  Our estimates motivate searches in current and upcoming large-scale-structure data sets.

\end{abstract}

\tableofcontents

\vspace{.5cm}

\def\thefootnote{\arabic{footnote}}
\setcounter{footnote}{0}

%
%
%
%

\section{Introduction and notation}  \label{introsec}

On sufficiently large scales, the clustering of matter in the Universe can be described perturbatively using the Effective Field Theory of Large-Scale Structure (EFT of LSS)~\cite{Baumann:2010tm, Carrasco:2012cv, Carrasco:2013mua, Senatore:2014via, Senatore:2014eva, Senatore:2014vja, Perko:2016puo}.  In the EFT of LSS, we systematically expand in the size of the long-wavelength density fluctuations, which are small on the scales of interest, and in spatial derivatives compared with the non-linear wavenumber $\knl$, corresponding to a length scale of roughly $10$~Mpc today.  The effects of short-distance physics on the evolution of the long-wavelength modes are parametrized by a set of EFT coefficients which, from the point of view of the long-wavelength theory, are unknown, but which can be determined by fitting to observations.  In this way, the EFT of LSS gives a systematically improvable description of gravitational clustering that respects the relevant symmetries of General Relativity, without requiring detailed knowledge of the complicated physics taking place on small scales.

An important aspect of the EFT of LSS is the description of galaxies as biased tracers of the underlying dark-matter distribution (see for example \cite{coles2, Fry:1992vr, McDonald:2009dh} for early work, and \cite{Desjacques:2016bnm} for a more modern review).  While cold dark matter (CDM) and baryons \cite{Lewandowski:2014rca, Angulo:2015eqa, Lewandowski:2015ziq, Schmidt:2016coo, Braganca:2020nhv, Edison:2025bmj} are described as effective fluids whose long-wavelength densities and momenta satisfy a set of coarse-grained equations of motion, the long-wavelength galaxy density is described as a composite operator built out of the long-wavelength fields of these fluids.  Taylor expanding this dependence in the size of the long-wavelength fluctuations and their spatial derivatives gives rise to what is known as the bias expansion.  As originally discussed in \cite{Senatore:2014eva}, and more recently in detail in \cite{Anastasiou:2025jsy, Edison:2025bmj} (see also \cite{Mirbabayi:2014zca, Baldauf:2014qfa, Angulo:2015eqa, Desjacques:2016bnm, DAmico:2022osl, DAmico:2022ukl, Donath:2023sav, Ansari:2024efj} for related work), the galaxy density at a given spacetime point $( \xvec , t )$ can in principle depend on the dark-matter fields throughout the past light cone of $( \xvec , t )$.  However, since matter typically travels distances of order the non-linear scale over the history of the Universe, we can organize the spatial dependence in a controlled derivative expansion.  On the other hand, the time scale associated with the non-linear modes that we integrate out is of order the Hubble time, so a similar expansion in time derivatives is not possible, since there is no hierarchy of scales.  Thus, the bias expansion, and indeed the EFT of LSS more generally, is local in space but non-local in time.

One of the main advantages of this approach is that it allows us to systematically include information from smaller scales and higher-point correlation functions in the analysis of cosmological data, where a great deal of statistical information is available.  The first applications of the EFT of LSS to galaxy clustering data (often referred to as full-shape analyses) used the one-loop power spectrum of galaxies in redshift space~\cite{DAmico:2019fhj, Ivanov:2019pdj, Colas:2019ret} to analyze data from the Baryon Oscillation Spectroscopic Survey (BOSS)~\cite{BOSS:2016wmc}, with \cite{DAmico:2019fhj} also including the tree-level bispectrum.  Subsequent analyses including the tree-level bispectrum were performed in \cite{Philcox:2021kcw, Cabass:2022wjy, Cabass:2022ymb, Ivanov:2023qzb}, and analyses including the one-loop bispectrum were performed in \cite{DAmico:2022gki, DAmico:2022osl}.

This by-now widely-adopted controlled theoretical framework has been used to measure or constrain the parameters of $\Lambda$CDM \cite{DAmico:2019fhj, Ivanov:2019pdj, Chen:2021wdi, DAmico:2021ymi, Zhang:2021yna, Zhang:2021uyp, Philcox:2021kcw, DAmico:2022osl, Simon:2022csv, Chudaykin:2022nru, Zhao:2023ebp, DESI:2024hhd, Chudaykin:2025aux, DAmico:2025zui}, spatial curvature \cite{Glanville:2022xes, Chudaykin:2025lww}, the sum of the neutrino masses \cite{Ivanov:2019hqk, Zhang:2021yna, Elbers:2025vlz, Chudaykin:2025lww}, primordial non-Gaussianities \cite{Cabass:2022wjy, DAmico:2022gki, Cabass:2022ymb, Cagliari:2025rqe, Chudaykin:2025vdh}, primordial features \cite{Calderon:2025xod}, massive particles present during inflation \cite{Cabass:2024wob}, early dark energy \cite{DAmico:2020ods, Simon:2022adh}, the equation of state and clustering properties of dark energy \cite{DAmico:2020kxu, DAmico:2020tty, Spaar:2023his, Lu:2025gki, Chudaykin:2025lww}, modifications of gravity \cite{Piga:2022mge}, and dark-matter interactions \cite{Rubira:2022xhb, Bottaro:2023wkd, Bottaro:2024pcb}, among other examples.  It has also recently been used by the Dark Energy Spectroscopic Instrument (DESI) collaboration in their full-shape analyses \cite{DESI:2024jxi, DESI:2024hhd, Elbers:2025vlz}, as well as in independent analyses of DESI data \cite{Chudaykin:2025aux, Chudaykin:2025lww, Chudaykin:2025vdh}.

As evidenced by the plethora of physical effects tested by the EFT of LSS, one of the main advantages of its controlled analytic framework is that new effects can be incorporated in a relatively straightforward manner.  In this spirit, we explore the signals associated with parity violation in the late Universe from a bottom-up perspective.  The power of the EFT approach to tracer clustering makes this a relatively simple exercise: we simply have to write down the leading new operators that are allowed if parity is no longer a symmetry of the system.  This approach, particularly suited for confrontation with data, allows us to be agnostic to the actual UV physics that creates these signals, and focus instead on all of the possible consistent perturbative signatures themselves.  That said, there are a number of well-motivated scenarios in which parity violation can arise in the dark sector, for example through chiral gauge interactions \cite{Co:2016akw} or a dark-sector analogue of the QCD $\theta$ term \cite{Lisanti:2009am}.  In fact, parity-violating interactions have already been explicitly considered in the non-relativistic EFT of self-interacting dark matter \cite{Bellazzini:2013foa}.  Other possible scenarios include the coupling of a rolling axion-like field to electromagnetism \cite{Fujita:2020ecn} or gravity \cite{Alexander:2009tp}.

Interest in using cosmology to constrain large-scale parity violation has grown over the last few years to include studies of galaxy shapes and intrinsic alignments \cite{Biagetti:2020lpx, Yin:2024fez, Kurita:2025hmp}, galaxy clustering \cite{Cahn:2021ltp, Hou:2022wfj, Philcox:2022hkh, Inomata:2024ald, Hou:2024udn}, compressed spectra and composite fields \cite{Jamieson:2024mau, Gao:2025yqd, Gao:2026zaz}, momentum fields \cite{Yap:2026lwz}, and apparent parity violation from relativistic effects \cite{Paul:2024uim, Paul:2024xff, Kongprachaya:2026tmr}.  This is partly due to hints of cosmic birefringence in the CMB \cite{Minami:2020odp, Diego-Palazuelos:2022dsq, Eskilt:2022cff, Eskilt:2026imm}, i.e. a preferred handedness in the rotation of the plane of linear polarization of photons as they propagate through the Universe,\footnote{Although see \cite{Lonappan:2026lof} for a recent discussion of systematic uncertainties.} and also initial hints of parity violation in galaxy clustering \cite{Hou:2022wfj, Philcox:2022hkh}.\footnote{Subsequent studies have called into question the statistical significance of these initial measurements, in particular due to uncertainties in the estimation of the covariance, and have so far found no conclusive evidence for parity violation in galaxy clustering \cite{Philcox:2024mmz, Krolewski:2024paz, Hewson:2024rnb, Slepian:2025kbb, Hou:2025cey, Gao:2026zaz}.  This remains an open question.}  Searches for parity violation in the temperature and polarization trispectra of the CMB have so far found no significant evidence for parity violation \cite{Philcox:2023ffy, Philcox:2023ypl}.  Interestingly, a recent analysis of radio galaxies at $z \sim 0.5$ \cite{Bruggen:2026uiv} finds, albeit with a statistical significance of only $1.4 \sigma$, a rotation of the plane of linear polarization of photons consistent in both sign and magnitude with that inferred from the CMB.  Thus, the hints of cosmic birefringence in both the CMB and radio galaxies, together with the absence of significant evidence for parity violation in the CMB trispectrum, raise the intriguing possibility that parity violation is generated by a \emph{late-time} mechanism, even if the primordial fluctuations are completely parity preserving.

Until now, most theoretical work on parity violation in LSS has focused on signals with a primordial origin \cite{Shiraishi:2016mok, Cabass:2022rhr, Niu:2022fki, Creque-Sarbinowski:2023wmb, Fujita:2023inz, Moretti:2024fzb, Yura:2025mus, Orlando:2025fec}.  Here we present the first systematic study of late-time parity violation in tracer clustering.  In particular, we study the bispectrum in redshift space, and the trispectrum in real space, which appear to us to have comparable sensitivities to parity violation.  We show that two of the five quadrupoles of the redshift-space bispectrum, which are usually not considered in analyses of galaxy clustering, are sensitive exclusively to parity violation (see \secref{rssmultipolessec}).  We study both deterministic and stochastic signals, and an important point is that observation of a parity-violating stochastic signal would not be simply a measurement of noise; it would be an indication that the short-scale physics that produces random fluctuations on large scales violates parity.  For the deterministic signals {involving only adiabatic modes}, we show in \secref{nlcsec} that a measurement of a specific parity-odd contribution to the redshift-space trispectrum, characterized by a pole in the total momentum entering the third-order response kernel, would provide evidence for parity violation in the dark-matter sector itself.

  We also discuss how parity violation can occur in systems with more than one large-scale fluid (we consider baryons, but a similar analysis would be applicable to many other multi-fluid systems), and we find that single-tracer observables involving the relative velocity can be boosted in squeezed configurations.\footnote{Because of the symmetry of the bispectrum and translation invariance, the squeezed limit of a parity-preserving single-tracer bispectrum is not similarly boosted, see \secref{pvisosec}.}  Observation of these specific signals would point to multiple fluids playing an important role in the generation of parity violation, possibly through parity-violating interactions between the two species.  We also find that, even if parity is fully preserved in the adiabatic equations of motion and is broken only by the effective force between the two species, the relative velocity can enter the bias expansion and generate parity-violating signals that are indistinguishable from those generated by parity violation in the purely adiabatic sector.  Interestingly, signals involving the relative velocity could be further enhanced in the presence of a long-range force acting only on dark matter \cite{Bottaro:2023wkd, Bottaro:2024pcb, Clini:2026kdj}, since such a force continuously sources a relative velocity between dark matter and baryons.  Thus, even a parity-preserving dark force can considerably enhance the observable signatures of parity-violating interactions. As we will see, all of these signals are generally more derivative suppressed than the leading clustering signals, but they are by no means necessarily out of reach for upcoming surveys.

As an example of where parity-violating signals can come from in the EFT, consider the following term involving the vorticity that can appear in the bias expansion of the tracer overdensity $\delta_t$ now that parity-violating operators are allowed
 \be \label{pvvort}
 \delta_{t} \supset \frac{1}{ \kpv} \epsilon^{ijk}(\partial_i v^j - \partial_j v^i)\partial_k \delta \ ,
 \ee
where the gradient of the velocity $\partial_i v^j$ can be written in terms of the divergence $\theta$ and vorticity $\omega^l$ as 
 \be
\partial_i v^j \propto   \frac{\partial_i \partial_j \theta }{\partial^2} - \epsilon^{jkl} \frac{\partial_i \partial_k \omega^l}{\partial^2}  \ .
\ee
We have suppressed the operator \eqn{pvvort} by the scale $\kpv$ which describes the strength of parity violation, such that if $\kpv \rightarrow \infty$, the parity-violating interaction becomes negligible.  Notice that \eqn{pvvort} is only possible to write down if $\partial_i v^j$ has an antisymmetric part, which in turn is only possible if the vorticity is nonzero.  Now, vorticity is generated in the dark-matter solution (from parity-preserving physics) starting from the second-order stress tensor \cite{Carrasco:2013mua, DAmico:2022ukl, Anastasiou:2025jsy, Edison:2025bmj}
\be \label{vort2exp}
 \omega^i_{(2)}  \propto \frac{1}{ \knl^2} \epsilon^{ijk} \partial_j \partial_l  \tau^{kl}_{(2)}   \ ,
\ee
and an example of a term in the dark-matter stress tensor that contributes to the vorticity is $\tau^{ij}_{(2)} \propto \partial_i \partial_k \Phi_{(1)} \partial_k \partial_j \Phi_{(1)}$, where $\Phi$ is the Newtonian gravitational potential.\footnote{Interestingly, \eqn{pvvort} would be the leading contribution from the anti-symmetric $\partial_i v^j - \partial_j v^i$, since the parity-even contribution has the form $(\partial_i v^j - \partial_j v^i)(\partial_i v^j - \partial_j v^i)$ and is suppressed by one more derivative and one more perturbation. }  In this way, the parity-violating term arises from an interplay between the parity-violating interaction itself \eqn{pvvort} (suppressed by $\kpv$), and the small-scale non-linear evolution that generates vorticity in the dark-matter solution (suppressed by $\knl^2$).  Without knowing the true microphysics, it is generally not possible to know exactly how these scales will enter the EFT, but in our main results below, we will follow this pattern and take one derivative to be suppressed by $\kpv$, and the rest to be suppressed by $\knl$.  We will consider other possibilities in \secref{resultssec}.  As we will see below, \eqn{pvvort} generates a parity-violating signal in the trispectrum (see \eqn{poadia} and \eqn{pvafull2}).

As another instructive example, consider that in the presence of two fluids, the relative velocity $v^i_I$ is a Galilean scalar and can appear without a gradient in the bias expansion.  Thus, the redshift space tracer density can contain a term like
\be
\delta_{r,t} \supset - \frac{c_{v_I} \hat z^i \hat z^j}{a H} \partial_i v^j_I \ ,
\ee
and the relative velocity could be sourced by a parity-violating interaction in the effective force acting between the two fluids to give
\be
v^i_I \supset \frac{a H f c_\gamma}{\kpv \knl^2} \epsilon^{ijk} \partial_j \Phi \partial_l \Phi \partial^2 ( \partial_k \Phi \partial_l \Phi ) 
\ee
Interestingly, since the effective force cancels in the equations of motion for the total momentum density, this provides a mechanism for generating parity-violating signals in tracer clustering even if parity is fully preserved in the adiabatic equations of motion.  We explore this possibility further in \secref{isobispsec}.

We first consider a single tracer and only adiabatic modes. For the bispectrum in redshift space, in \secref{pvbispsec}, we give a complete basis of the leading parity-violating response {terms and the leading local stochastic and semi-stochastic terms}. For the trispectrum in real space, in \secref{pvsec}, we give a complete basis of the leading {local} stochastic and semi-stochastic terms, and give instructive examples of the leading response terms. We also give examples of how these results can change in the presence of multiple tracers in \secref{pvbispsec}, and in the presence of multiple large-scale fluids in \secref{pvisosec}, specifically pointing out that terms containing the relative velocity can be enhanced.  {In \secref{nlcsec}, we give examples of non-locally-contributing response and stochastic terms in redshift space.}  In \secref{resultssec}, we estimate the sensitivity of current and future large-scale-structure surveys to late-time parity violation, finding that these surveys could be sensitive to parity violation on scales $\sim \mathcal{O}( 0.001 - 20) \unitsk$, and that these scales are not yet ruled out by existing analyses.  In \appref{pv1loopapp} we argue that the higher-derivative tree-level terms that we found are indeed generated by parity-violating loops, and are thus needed for renormalization.  In \appref{pvstochapp}, we derive all of the leading {local} stochastic and semi-stochastic terms in the real-space trispectrum, in \appref{baryonsapp} we give the relevant equations for the dark-matter-baryon EFT, and in \appref{estapp} we provide details for our estimations of parity violation sensitivity. 

\paragraph{Notation}

In this work, we use the following notation 
\be
\int_{\kvec_1 , \dots , \kvec_n} \equiv \int \frac{d^3 k_1 }{(2 \pi)^3} \cdots \frac{d^3 k_n}{(2 \pi)^3 } \ ,  \quad \int_{\kvec_1 , \dots , \kvec_n}^{\kvec} \equiv \int_{\kvec_1 , \dots , \kvec_n} ( 2 \pi)^3 \delta_D ( \kvec - \sum_{i = 1}^n \kvec_i )  \ , 
\ee
where $\delta_D$ is the Dirac delta function, and our Fourier conventions are
\be
f ( \xvec , t ) = \int_{\kvec} f (\kvec ,  t ) \,  e^{i \kvec \cdot \xvec}  \ . 
\ee
For a three-dimensional vector $\kvec$, we write $k \equiv | \kvec |$ for the magnitude, and $\hat k \equiv \kvec / k$ for the unit vector parallel to $\kvec$.  We use Latin letters like $i,j,k,l$ to denote spatial indices, in general we do not distinguish between upper and lower spatial indices, and repeated indices imply summation.  We also use the prime on correlation functions, $\langle \cdot \rangle' $ to denote the correlation function with the factor of $(2\pi)^3$ and Dirac delta function of {translation invariance} stripped off.

We denote the dark-matter overdensity by $\delta$, the peculiar velocity by $v^i$, and the gravitational potential by $\Phi$.  The building blocks of the bias expansion are
\be
r^{ij} \equiv \frac{2 \partial_i \partial_j \Phi}{3 \Omega_m a^2 H^2} = \frac{\partial_i \partial_j}{\partial^2} \delta \andd p^{ij} \equiv - \frac{\partial_i v^j}{a H f} \ ,
\ee
where the second equality in the definition of $r^{ij}$ follows from the Poisson equation.  Here, $a \equiv a(t)$ is the scale factor, $H \equiv H(a)$ is the Hubble rate, $\Omega_m \equiv \Omega_m(a)$ is the time-dependent matter fraction, $D \equiv D(a)$ is the linear growth factor, and $f \equiv f(a) = a D'(a) / D(a)$ is the logarithmic growth rate.  We use a prime on time-dependent functions to denote a derivative with respect to $a$, and a dot to denote a derivative with respect to cosmic time $t$.  The traces of the above tensors are $r^{ii} = \delta$ and $p^{ii} \equiv \theta$, where $\theta$ is the rescaled velocity divergence.  We similarly define the rescaled vorticity as
\be
\omega^i \equiv - \frac{1}{a H f} \epsilon^{ijk} \partial_j v^k \ .
\ee
Notice that while $r^{ij}$ is symmetric, $p^{ij}$ is in general not, due to the presence of vorticity.

We denote the $n$-th order contribution in perturbation theory to a field with a superscript $(n)$, or with a subscript $(n)$ when there are already spatial indices, e.g. $\delta^{(n)}$ and $r^{ij}_{(n)}$.  At linear order, for the growing adiabatic mode, we have
\be
r^{ij}_{(1)} ( \kvec , a ) = p^{ij}_{(1)} ( \kvec , a ) = \frac{k^i k^j}{k^2} \delta^{(1)} ( \kvec , a ) \ ,
\ee
 we define the linear power spectrum $P_{11}$ by
\be
\langle \delta^{(1)} ( \kvec , a ) \delta^{(1)} ( \kvec' , a ) \rangle = (2 \pi)^3 \delta_D ( \kvec + \kvec' ) P_{11} ( k , a ) \ ,
\ee
and assume Gaussian initial conditions throughout this work.  Unless otherwise stated, all correlation functions are evaluated at equal time, and we will often drop the time dependence of various quantities when the understanding is clear.

We denote the tracer overdensity in real space by $\delta_t$, and that in redshift space by $\delta_{r,t}$, where we work in the plane-parallel approximation with the line of sight given by $\hat z$.  The subscripts $+$ and $-$ denote parity-even and parity-odd contributions, respectively.  Finally, when considering multiple fluids in \secref{pvisosec}, we explicitly distinguish between the adiabatic and isocurvature modes with the subscripts $A$ and $I$, respectively (see \appref{baryonsapp} for definitions).

%
%
\section{Late-time parity violation in the bispectrum} \label{pvbispsec}

In this Section, we first show how the bispectrum of scalar tracers can have a parity-odd contribution in redshift space, and identify the two quadrupoles that are sensitive to parity violation.  Considering only adiabatic modes and a single tracer, we then derive complete bases for the response {terms and the local stochastic and semi-stochastic contributions} to the parity-odd tree-level bispectrum, in each case working at the lowest order in derivatives for which the contribution is nonzero.  We also show how considering multiple tracers can lead to a stochastic contribution that is less derivative suppressed.

In Fourier space, a parity transformation changes the sign of all of the external wavenumbers. As is well known, the real-space bispectrum $B$ of any ordinary scalars $\mathcal{O}_1 $, $\mathcal{O}_2$, and $\mathcal{O}_3$, defined by, 
\be
\langle \mathcal{O}_1 ( \kvec_1 ) \mathcal{O}_2 ( \kvec_2 ) \mathcal{O}_3 ( \kvec_3) \rangle = ( 2 \pi)^3 \delta_D ( \kvec_1 + \kvec_2 + \kvec_3 ) B ( \kvec_1 , \kvec_2 , \kvec_3 )  \ , 
\ee
cannot have a parity-odd part
\be \label{bisppvreal}
B_{-} ( \kvec_1 , \kvec_2 , \kvec_3 )  \equiv \frac{1}{2} \left( B ( \kvec_1 , \kvec_2 , \kvec_3 )  - B ( - \kvec_1 , - \kvec_2 , - \kvec_3 )\right)  \ . 
\ee
This follows immediately from homogeneity and isotropy.  By homogeneity, the wave vectors $\{\kvec_1 , \kvec_2 , \kvec_3\}$ satisfy $\kvec_1 + \kvec_2 + \kvec_3 = 0$, and by isotropy the bispectrum is invariant under a rotation $R$ of all of the wave vectors, i.e.
\be \label{bisprotinv}
B ( \kvec_1 , \kvec_2 , \kvec_3 )  = B (R \cdot \kvec_1 , R \cdot \kvec_2 , R\cdot \kvec_3 )  \ .
\ee   
Because $\kvec_1 + \kvec_2 + \kvec_3 = 0$, the vectors $\{\kvec_1 , \kvec_2 , \kvec_3\}$ lie in a plane, and a unit normal to that plane is given by $ \hat n = \kvec_1 \times \kvec_2 / | \kvec_1 \times \kvec_2|$ (for collinear configurations with $\kvec_1 \times \kvec_2 = 0$, we can instead choose any unit vector $\hat n$ perpendicular to the common direction, and the same argument applies).  Let $R_{\hat n} ( \omega)$ be the rotation matrix that rotates by an angle $\omega$ around the unit vector $\hat n$.  Then, since $\hat n$ is perpendicular to each $\{\kvec_1 , \kvec_2 , \kvec_3\}$ , we have
\be
R_{\hat n} ( \pi ) \cdot \kvec_i = - \kvec_i \ , 
\ee
for $i  = 1, 2, 3$.  Therefore, from \eqn{bisppvreal} and \eqn{bisprotinv} we have
\be
B_{-} ( \kvec_1 , \kvec_2 , \kvec_3 ) = \frac{1}{2} \left( B ( \kvec_1 , \kvec_2 , \kvec_3 ) - B (R_{\hat n} ( \pi)  \cdot \kvec_1 , R_{\hat n} ( \pi) \cdot \kvec_2 , R_{\hat n} ( \pi) \cdot \kvec_3 ) \right)= 0 \ ,
\ee
which means that the parity-odd part of a scalar bispectrum is zero by homogeneity and isotropy.  In words, this is simply because there are only two independent wave vectors, and they cannot be contracted in a nonzero way with $\epsilon^{ijk}$.

Since we now consider the bispectrum in redshift space, we need the renormalized redshift-space map.
The renormalized redshift-space overdensity $[\delta_{r,t}]_R$ in terms of the renormalized real-space overdensity  $[\delta_t]_R$ and velocity products $[ \pi_t^i v^j \dots v^k ]_R$ is \cite{ Senatore:2014vja, Lewandowski:2015ziq, Perko:2016puo, DAmico:2022ukl} (up to the order that we work in this paper)
\begin{align}
\begin{split} \label{rsssbiasren}
[\delta_{r,t}]_R  &  =   [\delta_t ]_R    - \frac{\hat{z}^i \hat{z}^j}{aH \bar \rho_t} \partial_i [ \pi_t^j ]_R + \frac{\hat{z}^i \hat{z}^j \hat{z}^k \hat{z}^l}{2 (a H)^2 \bar \rho_t } \partial_i \partial_j ( [ \pi_t^k   v^l ]_R ) \\
& \quad \quad - \frac{\prod_{a=1}^6 \hat{z}^{i_a} }{3! (a H)^3 \bar \rho_t} \partial_{i_1} \partial_{i_2} \partial_{i_3} ( [ \pi_t^{i_4} v^{i_5} v^{i_6} ]_R )  + \dots \ .
\end{split}
\end{align}
Here, $[\delta_t]_R$ is the full bias expansion, including higher derivatives and tadpole subtractions, and $\bar \rho_t$ is the background tracer mass density.  Then, in terms of 
\be
\pi^i_{t, \text{EFT} } \equiv \bar \rho_t ( 1 + [\delta_t]_R ) v^i_{\rm EFT} \ ,
\ee
where $v^i_{\rm EFT} = v^i_{0} + v^i_\tau$, $v^i_0$ is the velocity with the dark-matter stress tensor equal to zero, and $v^i_\tau$ is the velocity sourced by $\tau^{ij}$, we can write the renormalized products in terms of $v^i_{\rm EFT}$ and explicitly local-in-space counterterms $\mathcal{O}$ as  \cite{Lewandowski:2015ziq, DAmico:2022ukl}
\begin{align}
\begin{split} \label{rsscts}
[\pi^i_t]_R & = \pi^i_{t,\text{EFT}} + \mathcal{O}^i_{\pi_t} \ , \\
[\pi^i_t v^j]_R & = \pi^i_{t,\text{EFT}} v^j_{\rm EFT} + \left( \mathcal{O}^i_{\pi_t} v^j_{\rm EFT} + \text{1 perm.} \right) + \mathcal{O}^{ij}_{\pi_t v} \ , \\
[\pi^i_t v^j v^k]_R & = \pi^i_{t,\text{EFT}} v^j_{\rm EFT} v^k_{\rm EFT} + \left( \mathcal{O}^i_{\pi_t} v^j_{\rm EFT} v^k_{\rm EFT} + \text{2 perms.} \right) \\
& \quad \quad + \left( \mathcal{O}^{ij}_{\pi_t v} v^k_{\rm EFT} + \text{2 perms.} \right) + \mathcal{O}^{ijk}_{\pi_t v^2}   \ . 
\end{split}
\end{align}
Here, the counterterms $\mathcal{O}$ are in general Galilean scalar non-local-in-time integrals over an explicitly local-in-space derivative expansion of the dark-matter fields $r^{ij}$, $p^{ij}$, and stochastic fields \cite{Carrasco:2013mua, Senatore:2014eva, Senatore:2014vja, DAmico:2022ukl, Donath:2023sav, Anastasiou:2025jsy, Edison:2025bmj}.  In the form \eqn{rsscts}, at leading order in the derivative expansion, the non-locally-contributing counterterms \cite{DAmico:2022ukl} containing an inverse Laplacian acting on the total momentum at a given perturbative order come directly from the explicit factor of $v^i_{\rm EFT}$ in $[\pi^i_t]_R$, and are thus completely fixed by the dark-matter velocity solution, as argued generally on the basis of the equivalence principle in \cite{DAmico:2022ukl}, and made more explicit in \cite{Edison:2025bmj}.  Additional non-locally-contributing terms, containing inverse Laplacians acting on partial sums of momenta, can arise from inserting the dark-matter solutions into $[\delta_t]_R$, the products of $v^i_{\rm EFT}$, and the counterterms $\mathcal{O}$.

A particularly illuminating way to rewrite the renormalized redshift-space map at all orders is, for $\kvec \neq 0$,
\begin{align}
\begin{split} \label{rssexpform}
& [ \delta_{r,t} ]_R ( \kvec , \hat z , a ) = \int d^3 x \, e^{ - i \kvec \cdot \xvec } \exp \left( - \frac{ i \, ( \kvec \cdot \hat z ) \, \hat z^i v^i_{\rm EFT} ( \xvec , a ) }{ a H } \right) \\
& \hspace{.5in} \times \left[ 1 + [ \delta_t ]_R ( \xvec , a ) + \sum_{m \geq 1} \frac{1}{m!} \left( \frac{ - i \, \kvec \cdot \hat z }{ a H } \right)^m \frac{ \hat z^{i_1} \cdots \hat z^{i_m} \mathcal{O}^{i_1 \cdots i_m}_{\pi_t v^{m-1} } ( \xvec , a ) }{ \bar \rho_t } \right] \ .
\end{split}
\end{align}
Thus, all of the counterterms appearing inside the brackets are Galilean scalars, constructed by integrating along the fluid trajectory an explicitly local-in-space derivative expansion in the dark-matter fields $r^{ij}$, $p^{ij}$, and stochastic fields. This is simply a repackaging of the results already presented in \cite{DAmico:2022ukl} and rephrased in \cite{Edison:2025bmj}.    The dark-matter origin of the non-locally-contributing counterterms has been subsequently explored with explicit calculations at higher perturbative orders in \cite{Bakx:2026rmd, Philcox:2026myi, Ivanov:2026ybu}.

%
%
\subsection{Redshift-space multipoles including parity violation} \label{rssmultipolessec}

Contrary to real space, the situation is different in redshift space, where we have the extra line-of-sight direction $\hat z$ (we work in the plane-parallel approximation).  In general, the redshift-space bispectrum $B^r$ is given by 
\be
\langle \mathcal{O}^r_1 ( \kvec_1, \hat z ) \mathcal{O}^r_2 ( \kvec_2 , \hat z ) \mathcal{O}^r_3 ( \kvec_3, \hat z) \rangle = ( 2 \pi)^3 \delta_D ( \kvec_1 + \kvec_2 + \kvec_3 ) B^r ( \kvec_1 , \kvec_2 , \kvec_3 ; \hat z )  \ ,
\ee
and the parity-odd part of the redshift-space bispectrum comes from changing the sign of the wave vectors $\{\kvec_1 , \kvec_2 , \kvec_3 \}$, i.e.\footnote{Separately, the redshift-space map in the plane parallel approximation is invariant under $\hat z \rightarrow - \hat z$, so that $B^r ( \kvec_1 , \kvec_2 , \kvec_3 ; \hat z ) = B^r ( \kvec_1 , \kvec_2 , \kvec_3 ; - \hat z ) $.}
\be \label{brmindef}
B^{r}_- ( \kvec_1 , \kvec_2 , \kvec_3 ; \hat z ) \equiv \frac{1}{2}\left( B^r ( \kvec_1 , \kvec_2 , \kvec_3 ; \hat z ) - B^r ( - \kvec_1 , - \kvec_2 , - \kvec_3 ; \hat z ) \right) \ . 
\ee
Statistical isotropy now implies that the bispectrum is invariant under a simultaneous rotation of the vectors $\{\kvec_1 , \kvec_2 , \kvec_3 , \hat z\}$, i.e.
\be
B^r ( \kvec_1 , \kvec_2 , \kvec_3 ; \hat z ) = B^r ( R \cdot \kvec_1 , R \cdot \kvec_2 ,R \cdot \kvec_3 ; R \cdot\hat z ) \ . 
\ee
Choosing the same rotation $R_{\hat n} ( \omega)$ as above, this gives in particular
\be
B^r ( \kvec_1 , \kvec_2 , \kvec_3 ; R_{\hat n} ( \pi )^{-1} \cdot \hat z ) = B^r ( - \kvec_1 , - \kvec_2 ,- \kvec_3 ; \hat z ) \ . 
\ee
Notice that $R_{\hat n} ( \pi )^{-1} \cdot\hat z $ in general is not equal to $\pm \hat z$, since the directions of $\hat n$ and $\hat z$ are not necessarily aligned.  Thus, the parity-odd part can be written 
\be
B^{r}_- ( \kvec_1 , \kvec_2 , \kvec_3 ; \hat z ) =  \frac{1}{2} \left( B^r ( \kvec_1 , \kvec_2 , \kvec_3 ; \hat z ) - B^r ( \kvec_1 , \kvec_2 , \kvec_3 ; R_{\hat n} ( \pi )^{-1} \cdot \hat z ) \right)  \ , 
\ee
which is generally non-zero.  For reference, the parity-even part of the bispectrum $B^{r}_+$ is defined by
\be \label{bispppreal}
B^{r}_+ ( \kvec_1 , \kvec_2 , \kvec_3; \hat z )  \equiv \frac{1}{2} \left( B^r ( \kvec_1 , \kvec_2 , \kvec_3; \hat z )  + B^r ( - \kvec_1 , - \kvec_2 , - \kvec_3 ; \hat z)\right)  \ . 
\ee

We can now see what this means for the bispectrum multipoles specifically.  Let us focus on the bispectrum monopole and quadrupoles for convenience.  The bispectrum monopole $\bar B_{(0,0)} ( k_1 , k_2 , \hat k_1 \cdot \hat k_2)$ is given by 
\be
\bar B_{(0, 0)} ( k_1 , k_2 , \hat k_1 \cdot \hat k_2)  =  \left[ \int \frac{d^2 \hat z}{4 \pi} B^r ( \kvec_1 , \kvec_2 , \kvec_3; \hat z)\right]_{\kvec_3 = - \kvec_1 - \kvec_2} \ ,
\ee
three of the bispectrum quadrupoles $\bar B_{(2 , m)}( k_1 , k_2 , \hat k_1 \cdot \hat k_2)$ for $m = 1, 2 , 3$ can be written as 
\be
\bar B_{(2 , m)} ( k_1 , k_2 , \hat k_1 \cdot \hat k_2)  = 5 \left[ \int \frac{d^2 \hat z}{4 \pi} \mathcal{P}_2 ( \hat k_m \cdot \hat z ) B^r ( \kvec_1 , \kvec_2 , \kvec_3; \hat z)\right]_{\kvec_3 = - \kvec_1 - \kvec_2} \ ,
\ee
where $\mathcal{P}_2$ is the Legendre polynomial, and the remaining two bispectrum quadrupoles with $m = 4,5$ can be written as 
\begin{align}
\begin{split}
\bar B_{(2,4)} ( k_1 , k_2 , \hat k_1 \cdot \hat k_2)
&= 5 \sqrt{3} \left[
\int \frac{d^2 \hat z}{4\pi}
(\hat n \cdot \hat z) (\hat k_1 \cdot \hat z)
B^r ( \kvec_1 , \kvec_2 , \kvec_3 ; \hat z )
\right]_{\kvec_3 = -\kvec_1 - \kvec_2} \ , \\
\bar B_{(2,5)} ( k_1 , k_2 , \hat k_1 \cdot \hat k_2 )
&= 5 \sqrt{3} \left[
\int \frac{d^2 \hat z}{4\pi}
(\hat n \cdot \hat z) (\hat k_2 \cdot \hat z)
B^r ( \kvec_1 , \kvec_2 , \kvec_3 ; \hat z )
\right]_{\kvec_3 = -\kvec_1 - \kvec_2} \ ,
\end{split}
\end{align}
where again $ \hat n = \kvec_1 \times \kvec_2 / | \kvec_1 \times \kvec_2|$.\footnote{For collinear configurations, the triangle normal is undefined.
Nevertheless, rotational symmetry around the common wave vector
direction forces both parity-odd quadrupoles to vanish, so we have
$\bar B_{(2,4)}^{r,-} = \bar B_{(2,5)}^{r,-} = 0$ on these configurations.}  As we will show below, the monopole and the quadrupoles with $m = 1,2,3$ vanish for the parity-odd bispectrum, but the quadrupoles with $ m = 4,5$ are in general non-zero.

Starting with the parity-odd bispectrum monopole, we have
\begin{align}
\bar B^{r,-}_{(0 , 0)} ( k_1 , k_2 , \hat k_1 \cdot \hat k_2) & = \left[ \int \frac{d^2 \hat z}{4 \pi} B^{r}_- ( \kvec_1 , \kvec_2 , \kvec_3; \hat z)\right]_{\kvec_3 = - \kvec_1 - \kvec_2} \\
& = \left[ \int \frac{d^2 \hat z}{8 \pi} \left(  B^r ( \kvec_1 , \kvec_2 , \kvec_3 ; \hat z ) - B^r ( \kvec_1 , \kvec_2 , \kvec_3 ; R_{\hat n} ( \pi )^{-1} \cdot \hat z )   \right) \right]_{\kvec_3 = - \kvec_1 - \kvec_2}  \nonumber \\
& = 0  \ , \nonumber
\end{align}
by rotational symmetry of the integral, since 
\be
\int \frac{d^2 \hat z}{8 \pi} B^r ( \kvec_1 , \kvec_2 , \kvec_3 ; R_{\hat n} ( \pi )^{-1} \cdot \hat z )  = \int \frac{d^2 \hat z'}{8 \pi} B^r ( \kvec_1 , \kvec_2 , \kvec_3 ; \hat z' )
\ee
for $\hat z ' = R_{\hat n} ( \pi )^{-1} \cdot \hat z$ because the angular measure is invariant under the rotation.  For the quadrupoles with $m = 1,2,3$ evaluated on the parity-violating bispectrum, we have
\begin{align}
\bar B_{(2 , m)}^{r,-} ( k_1 , k_2 , \hat k_1 \cdot \hat k_2) &  = 5 \left[ \int \frac{d^2 \hat z}{8 \pi} \mathcal{P}_2 ( \hat k_m \cdot \hat z )  \left(  B^r ( \kvec_1 , \kvec_2 , \kvec_3 ; \hat z ) - B^r ( \kvec_1 , \kvec_2 , \kvec_3 ; R_{\hat n} ( \pi )^{-1} \cdot \hat z )   \right) \right]_{\kvec_3 = - \kvec_1 - \kvec_2} \nonumber\\
& = 5 \left[ \int \frac{d^2 \hat z}{8 \pi} \left( \mathcal{P}_2 ( \hat k_m \cdot \hat z ) - \mathcal{P}_2 ( \hat k_m \cdot (R_{\hat n} ( \pi) \cdot \hat z) )  \right) B^r ( \kvec_1 , \kvec_2 , \kvec_3 ; \hat z ) \right]_{\kvec_3 = - \kvec_1 - \kvec_2}  \nonumber\\
& = 0 \ ,
\end{align}
since $\hat k_m \cdot R_{\hat n} ( \pi)^{-1} = - \hat k_m$ and $\mathcal{P}_2 ( \hat k_m \cdot \hat z ) - \mathcal{P}_2 (-  \hat k_m \cdot \hat z ) = 0$. Thus, for the bispectrum quadrupole, the only two non-zero parity-odd contributions are $\bar B^{r,-}_{(2,4)} $ and $\bar B^{r,-}_{(2,5)}$ given by 
\begin{align}
\begin{split} \label{bispquadspv}
\bar B^{r,-}_{(2,4)} ( k_1 , k_2 , \hat k_1 \cdot \hat k_2 )
&= 5 \sqrt{3} \left[
\int \frac{d^2 \hat z}{4\pi}
(\hat n \cdot \hat z) (\hat k_1 \cdot \hat z)
B^r ( \kvec_1 , \kvec_2 , \kvec_3 ; \hat z )
\right]_{\kvec_3 = -\kvec_1 - \kvec_2} \ , \\
\bar B^{r,-}_{(2,5)} ( k_1 , k_2 , \hat k_1 \cdot \hat k_2 )
&= 5 \sqrt{3} \left[
\int \frac{d^2 \hat z}{4\pi}
(\hat n \cdot \hat z) (\hat k_2 \cdot \hat z)
B^r ( \kvec_1 , \kvec_2 , \kvec_3 ; \hat z )
\right]_{\kvec_3 = -\kvec_1 - \kvec_2} \ .
\end{split}
\end{align}

In general, we can define the bispectrum of three tracers $t_1$, $t_2$, and $t_3$ as
\be \label{tracerbisp}
\langle \delta^r_{t_1} ( \kvec_1, \hat z ) \delta^r_{t_2} ( \kvec_2 , \hat z ) \delta^r_{t_3} ( \kvec_3, \hat z) \rangle = ( 2 \pi)^3 \delta_D ( \kvec_1 + \kvec_2 + \kvec_3 ) B^r_{t_1 t_2 t_3} ( \kvec_1 , \kvec_2 , \kvec_3 ; \hat z )  \ .
\ee
Parity-violating terms in the redshift-space bispectrum will have the form\footnote{For a set $A = \{a_1 , \dots , a_n\}$ with $n$ elements, we use the notation
\be
\operatorname*{sym}_A f(a_1, \dots , a_n) = \frac{1}{n!} \sum_{\sigma \in S_n} f( a_{\sigma(1)} , \dots , a_{\sigma(n)} ) \ , 
\ee
where $S_n$ is the permutation group of $n$ elements.}
\be \label{brminform}
B^{r,-}_{t_1t_2t_3} ( \kvec_1 , \kvec_2 , \kvec_3; \hat z ) =  \operatorname*{sym}_{\{(t_1,\kvec_1) , (t_2,\kvec_2) ,(t_3, \kvec_3) \}}  i \epsilon^{ijk} k_1^i k_2^j \hat z^k \beta_{t_1t_2t_3} ( \kvec_1 , \kvec_2 , \kvec_3 ; \hat z) \ , 
\ee
where $\beta_{t_1t_2t_3} ( \kvec_1 , \kvec_2 , \kvec_3 ; \hat z)  =  -\beta_{t_1t_2t_3} ( \kvec_1 , \kvec_2 , \kvec_3 ;  -\hat z)$ to preserve the overall invariance under $\hat z \rightarrow - \hat z$.  Additionally, since the left-hand side of \eqn{tracerbisp} is invariant under swapping any two pairs $(t_i , \kvec_i ) \leftrightarrow (t_j , \kvec_j) $, only the part of $\beta_{t_1t_2t_3} $ that is antisymmetric under swapping $(t_i , \kvec_i ) \leftrightarrow (t_j , \kvec_j) $ for $i \neq j$, i.e. satisfies
\begin{align}
\begin{split} \label{betagentra}
\beta_{t_1t_2t_3} ( \kvec_1 , \kvec_2 , \kvec_3 ; \hat z) & = - \beta_{t_2t_1t_3} ( \kvec_2 , \kvec_1 , \kvec_3 ; \hat z)  \\
& = - \beta_{t_3t_2t_1} ( \kvec_3 , \kvec_2 , \kvec_1 ; \hat z) \\
& = - \beta_{t_1t_3t_2} ( \kvec_1 , \kvec_3 , \kvec_2 ; \hat z) \ , 
\end{split}
\end{align}
 contributes after symmetrization.  If we are interested in the bispectrum $B^{r}_{t,-} $ of the same field (i.e. a single-tracer bispectrum with $t_1 = t_2 = t_3 = t$), then the bispectrum is invariant under permutations of $\{ \kvec_1 , \kvec_2 , \kvec_3 \}$.  Since the prefactor in \eqn{brminform} is antisymmetric, only the totally antisymmetric part of $\beta_t$ contributes.  However, when correlating generic tracers $t_1$, $t_2$, $t_3$, the bispectrum $B^{r,-}_{t_1t_2t_3} $ is only symmetric if some of the tracers are the same, and the associated $\beta_{t_1 t_2 t_3}$ would inherit the relevant antisymmetry properties.  For our purposes, the distinction between the auto- and cross-bispectra will only make a substantive difference for the pure stochastic terms in \secref{purestochsec}.

%
\subsection{Response terms} \label{responsetermssec}

Let us now find the leading possible parity-violating response contributions to the bispectrum.  At first order in perturbations, there is no possible parity-violating term because that expression can only involve the wavenumber $\kvec_1$ and the line-of-sight $\hat z$, and two vectors cannot be contracted with $\epsilon^{ijk}$ to form a scalar.  At second order in perturbations, consider the redshift-space mapping \eqn{rsssbiasren}, whose first few terms we reproduce here for convenience 
\be \label{rssmap2}
[\delta_{r,t}]_R    =   [\delta_t ]_R    - \frac{\hat{z}^i \hat{z}^j}{aH \bar \rho_t} \partial_i [ \pi_t^j ]_R + \frac{\hat{z}^i \hat{z}^j \hat{z}^k \hat{z}^l}{2 (a H)^2 \bar \rho_t } \partial_i \partial_j ( [ \pi_t^k   v^l ]_R ) + \dots \ . 
\ee
Second-order contributions cannot come from $[\delta_t]_R$ because they only have two wavenumber $\kvec_1$ and $\kvec_2$, which cannot be contracted with $\epsilon^{ijk}$ to form a scalar.  Second-order contributions from the other two terms shown in \eqn{rssmap2} can contain parity-violating terms, but they must start with at least three derivatives.  We will give a basis for all such terms below, but first we can sketch out why this has to be true.  First consider $\hat{z}^i \hat{z}^j \partial_i [ \pi_t^j ]_R$, which starts with one external derivative.  Then, for $[ \pi_t^j ]_R$, we have to contract $\epsilon^{ijk}$ with two first-order fields, i.e. two factors of $r^{ij}_{(1)}$ or $p^{ij}_{(1)}$.  Since the two factors of $r^{ij}_{(1)} = p^{ij}_{(1)}$ are the same, the only way to make them different is to add derivatives, and the only way to contract all of the indices is to add two derivatives to one of the fields, bringing the total number of derivatives to three.  Similarly, the $\hat{z}^i \hat{z}^j \hat{z}^k \hat{z}^l \partial_i \partial_j ( [ \pi_t^k   v^l ]_R )$ term starts with two external derivatives.  Then, to from a non-zero term with two free indices, an $\epsilon^{ijk}$, and two $r^{ij}_{(1)}$ factors, we see that we have to add one derivative to one of the $r^{ij}_{(1)}$ factors, thus also giving a total number of three derivatives.  Other parity-violating terms coming from the rest of \eqn{rsssbiasren} start at orders higher than second order in perturbations and three derivatives, so we conclude that the leading contributions can come from  $[ \pi_t^j ]_R $ and $[ \pi_t^k   v^l ]_R$.

Given the above considerations, the possible sources of parity violation in the redshift-space tracer density at second order are
\be
[\delta_{r,t,-}^{(2)} ]_R =  - \frac{\hat{z}^i \hat{z}^j}{aH \bar \rho_t} \partial_i \left(\bar \rho_t v^j_{\tau,(2),-} + \mathcal{O}^j_{\pi_t , (2),-}   \right) + \frac{\hat{z}^i \hat{z}^j \hat{z}^k \hat{z}^l}{2 (a H)^2 \bar \rho_t } \partial_i \partial_j \mathcal{O}^{kl}_{\pi_t v, (2),-}  \ . 
\ee
Above, $\mathcal{O}^j_{\pi_t ,-} $ and $\mathcal{O}^{kl}_{\pi_t v,-} $ are parity-violating redshift-space counterterms, and $v^j_{\tau,-}$ is the parity-violating dark-matter velocity solution sourced by the stress tensor $\tau^{ij}$, coming from the $v^i_{\rm EFT}$ in the exponent of \eqn{rssexpform}.  Generally, $\mathcal{O}^j_{\pi_t ,-} $, $\mathcal{O}^{kl}_{\pi_t v,-} $, and $\tau^{ij}$ are non-local-in-time integrals over local-in-space contractions of long-wavelength fields \cite{Carrasco:2013mua,Senatore:2014eva,Senatore:2014vja, DAmico:2022ukl,Donath:2023sav,Anastasiou:2025jsy,Edison:2025bmj}.   Since no nonzero parity-odd operator linear in the adiabatic perturbations exists with the relevant index symmetries, the operators contributing here start at second order in perturbations. Consequently, expanding their evolution along the fluid trajectory produces corrections only at third and higher orders.  Renormalization of the momentum density has one possible parity-violating term 
\be \label{momdenstren}
\mathcal{O}^i_{\pi_t ,(2),-}  = \frac{\bar \rho_t a H f}{\knl^2 \kpv} c_{\pi_t} \epsilon^{iab} r^{ac}_{(1)} \partial^2 r^{bc}_{(1)} \ , 
\ee
while the renormalization of the contact operator $[\pi_t^i v^j]_R$ has two (we take only the symmetric part here since it appears multiplied by $\hat z^i \hat z^j$)
\begin{align}
\begin{split}
\mathcal{O}^{ij}_{\pi_t v,(2),-}  & = \frac{\bar \rho_t (aHf)^2}{\knl^2 \kpv }\Big( \frac{c_{\pi_t v,1}}{2} ( \epsilon^{iab} r^{ja}_{(1)} \partial_b \delta^{(1)} +  \epsilon^{jab} r^{ia}_{(1)} \partial_b \delta^{(1)})  \\
& \quad \quad + \frac{c_{\pi_t v,2}}{2} (\epsilon^{iab} r^{ac}_{(1)} \partial_b r^{cj}_{(1)} + \epsilon^{jab} r^{ac}_{(1)} \partial_b r^{ci}_{(1)}  )  \Big)   \ . 
\end{split}
\end{align}
The fact that these are the only possible parity-violating terms at second order can be found by simply enumerating all possible tensor contractions.  The parity-violating velocity counterterms $v^i_{\tau,(2), -}$ have to be the same form as \eqn{momdenstren} because\footnote{Note that there are no non-locally-contributing parity-violating response terms in $v^i_{\tau,(2), -}$ because they would be proportional to $\partial_j \partial_k \tau^{jk}_{(2),-}$, which must vanish because it is not possible to form a non-zero contraction of $\epsilon^{ijk}$ with two wave vectors, see \secref{nlcsec}.}
\be
v^i_{\tau,(2), -} \propto  \partial_j \tau^{ij}_{(2),-} \ ,
\ee
and $\tau^{ij}_{(2),-} $ is a local-in-space contraction of the long-wavelength fields, and $\mathcal{O}^i_{\pi_t ,(2),-} $ is the only term of that form.   Thus, writing
\be
v^i_{\tau,(2), -}  = \frac{ a H f}{\knl^2 \kpv} c_{v_\tau} \epsilon^{iab} r^{ac}_{(1)} \partial^2 r^{bc}_{(1)} \ , 
\ee
we have
\begin{align}
\begin{split} \label{delta2rtmpv}
[\delta_{r,t,-}^{(2)}]_R
= \frac{1}{\knl^2 \kpv} \Big[
&-f(c_{v_\tau}+c_{\pi_t})\,
\hat z^i \hat z^j \partial_i
\left(
\epsilon^{jab} r^{ac}_{(1)} \partial^2 r^{bc}_{(1)}
\right)
\\
&+\frac{f^2}{2} c_{\pi_t v,1}\,
\hat z^i \hat z^j \hat z^k \hat z^l
\partial_i \partial_j
\left(
\epsilon^{kab} r^{la}_{(1)} \partial_b \delta^{(1)}
\right)
\\
&+\frac{f^2}{2} c_{\pi_t v,2}\,
\hat z^i \hat z^j \hat z^k \hat z^l
\partial_i \partial_j
\left(
\epsilon^{kab} r^{ac}_{(1)} \partial_b r^{cl}_{(1)}
\right)
\Big] \ .
\end{split}
\end{align}

Writing this in Fourier space 
\be
[\delta_{r,t,-}^{(2)}]_R ( \kvec , \hat z , a ) =  \int_{\kvec_1, \kvec_2}^{\kvec} K_{t,-}^{r,(2)} ( \kvec_1 , \kvec_2 , \hat z ; a )  \delta^{(1)} (\kvec_1,a)  \delta^{(1)} (\kvec_2, a) \ , 
\ee
we find the second-order kernel
\begin{align}
\begin{split} \label{bisppvkernel}
K_{t,-}^{r,(2)} ( \kvec_1 , \kvec_2 , \hat z ; a )
={}&
\frac{i \epsilon^{ijk} k_1^i k_2^j \hat z^k}
{2 \knl^2 \kpv k_1^2 k_2^2}
\Bigg[
-f(c_{v_\tau}+c_{\pi_t})
\big[(\kvec_1+\kvec_2)\cdot\hat z\big]
(\kvec_1\cdot\kvec_2)(k_1^2-k_2^2)
\\
&\quad
-\frac{f^2}{2}c_{\pi_t v,1}
\big[(\kvec_1+\kvec_2)\cdot\hat z\big]^2
\Big[
(\kvec_1\cdot\hat z)k_2^2
-(\kvec_2\cdot\hat z)k_1^2
\Big]
\\
&\quad
+\frac{f^2}{2}c_{\pi_t v,2}
\big[(\kvec_1+\kvec_2)\cdot\hat z\big]^2
(\kvec_1\cdot\kvec_2)
\big[(\kvec_1-\kvec_2)\cdot\hat z\big]
\Bigg] \ ,
\end{split}
\end{align}
where it is understood that $f$ and the $c$ coefficients depend on time.  This leads to a contribution to the bispectrum of 
\begin{align}
\begin{split} \label{bpvshapeexp}
B_{t,-}^{r} ( \kvec_1 , \kvec_2 , \kvec_3 ; \hat z )
={}&
2 K_{t,-}^{r,(2)} ( -\kvec_1 , -\kvec_2 , \hat z ; a )
K^{r,t}_1 ( \kvec_1 , \hat z )
K^{r,t}_1 ( \kvec_2 , \hat z ) P_{11}(k_1,a) P_{11}(k_2,a)\\
& \quad + \text{2 perms.} \ ,
\end{split}
\end{align}
where 
\be
K^{r,t}_1 ( \kvec , \hat z )  \equiv b_1 + f ( \hat k \cdot \hat z)^2 \ , 
\ee
is the linear Kaiser factor, and $b_1$ is the linear bias.  

We can compare this to the leading parity-even tree-level bispectrum, which is given by
\begin{align}
\begin{split} 
& B_{t,+}^{r, \text{tree}} ( \kvec_1 , \kvec_2 , \kvec_3 ; \hat z )  = \left( \langle \delta^{(1)}_{t} (\kvec_1, \hat z) \delta^{(1)}_{t} ( \kvec_2 , \hat z ) \delta^{(2)}_{t} ( \kvec_3 , \hat z)\rangle' + \text{ 2 perms.} \right) \\
& = 2 K_2^{r,t} ( \kvec_1 , \kvec_2; \hat z ) K^{r,t}_1 ( \kvec_1 , \hat z )
K^{r,t}_1 ( \kvec_2 , \hat z ) P_{11}(k_1 , a ) P_{11} ( k_2 , a) + \text{ 2 perms.}  \ , 
\end{split}
\end{align}
where $K_2^{r,t}$ is the second-order tracer kernel (see for example \cite{DAmico:2022ukl}),
which means that the leading parity-even bispectrum roughly scales like 
\be \label{btreeest}
B_{t,+}^{r, \text{tree}}  ( k , a )  \sim  b_1^3 P_{11} ( k , a)^2 \ . 
\ee
For the sake of estimates, we will take each perturbative bias kernel to scale like $b_1$.  Overall, the parity-violating signal is suppressed by three derivatives with respect to the parity-even tree-level monopole 
\be \label{brmtest}
B_{t,-}^{r}  ( k , a ) \sim \frac{k^3}{\knl^2 \kpv } \frac{f c^{r}_{B,-} }{b_1} B_{t,+}^{r, \text{tree}} ( k , a ) \ ,
\ee
where $c^{r}_{B,-}$ represents the coefficients in \eqn{bisppvkernel}.  {The fact that the bispectrum in redshift space can contain a parity violating signal ultimately comes from the fact that $\langle \delta \delta \pi^i \rangle$ can be parity odd, which was mentioned in \cite{Yap:2026lwz}.  Similarly, the trispectrum in redshift space can also have a parity-odd contribution \cite{Cabass:2022oap}.}

%
%
\subsection{Stochastic terms}
\label{rssstochsec}

We now consider the parity-odd stochastic contributions to the redshift-space bispectrum of a single tracer.  These come in two types: purely stochastic terms with no dependence on the long-wavelength modes (i.e. no factor of $P_{11}$), and semi-stochastic terms, which have one factor of $P_{11}$.  {Here we consider only the local contributions, for which the momentum dependence remaining after factoring out the long modes is polynomial at each order in derivatives.  We give examples of non-locally-contributing stochastic and semi-stochastic terms in \secref{nlcsec}.  We start by finding the most general local expressions that survive symmetrization over the external legs.}  Then we will show that those general expressions can actually be realized by stochastic-field insertions.  We will also focus on the bispectrum of a single tracer, but we note below that the bispectrum of multiple tracers can start at a lower derivative suppression.

\subsubsection{Pure stochastic terms} \label{purestochsec}
The {local} purely stochastic contribution has the form
\be \label{rssbstoch}
B_{t,-}^{r,\rm stoch} ( \kvec_1 , \kvec_2 , \kvec_3 ; \hat z) 
= \frac{i}{\bar n_t^2 \kpv \knl^4}
\operatorname*{sym}_{\{\kvec_1,\kvec_2,\kvec_3\}}
\epsilon^{ijk} k_1^i k_2^j \hat z^k\,
\beta_t^{\rm stoch}(\kvec_1,\kvec_2,\kvec_3;\hat z) \ ,
\ee
where we have extracted (with foresight) the normalization appropriate to the leading non-zero contribution.  {For the local contributions,} $\beta_t^{\rm stoch}$ is polynomial in the momenta at each order in derivatives.  As mentioned at the end of \secref{rssmultipolessec}, the symmetry of the bispectrum under $\hat z \rightarrow - \hat z$ requires $\beta_t^{\rm stoch}(\kvec_1,\kvec_2,\kvec_3;\hat z) = - \beta_t^{\rm stoch}(\kvec_1,\kvec_2,\kvec_3; - \hat z)$, and only the totally antisymmetric part of $\beta_t^{\rm stoch}$ contributes to \eqn{rssbstoch} (and so for our purposes, we can simply impose that $\beta_t^{\rm stoch}$ is totally antisymmetric).  The lowest possible terms are linear combinations of $\kvec_i \cdot\hat z$.  Each is symmetric under exchanging the other two momenta, so all of them vanish after the symmetrization in \eqn{rssbstoch}.  Thus, there is no {local} contribution to $B_{t,-}^{r,\rm stoch} $ at $\mathcal{O}(k^3)$, so the first possible contribution is at $\mathcal{O}(k^5)$.

 To count the independent shapes at $\mathcal{O}(k^5)$, we eliminate $\kvec_3$ and expand in a basis of scalar invariants
\be
\{ k_1^2 , k_2^2, \kvec_1\cdot\kvec_2 , \kvec_1\cdot\hat z , \kvec_2\cdot\hat z \}
\ee
to get
\begin{align}
\begin{split} \label{rssbstochpoly}
\bar\beta_t^{\rm stoch}(\kvec_1,\kvec_2;\hat z)
&\equiv \beta_t^{\rm stoch}(\kvec_1,\kvec_2,-\kvec_1-\kvec_2;\hat z)\\
&=\sum_{S_r} C_{n_1 n_2 n_3 n_4 n_5}
(k_1^2)^{n_1}(k_2^2)^{n_2}(\kvec_1\cdot\kvec_2)^{n_3}
(\kvec_1\cdot\hat z)^{n_4}(\kvec_2\cdot\hat z)^{n_5} \ ,
\end{split}
\end{align}
where $C_{n_1 n_2 n_3 n_4 n_5}$ are free coefficients and $S_r$ contains the non-negative integer tuples satisfying
\be
2(n_1+n_2+n_3)+n_4+n_5=3\ ,\qquad n_4+n_5\ \text{odd} \ .
\ee
There are ten such combinations.   Now, since the original $\beta_t^{\rm stoch}$ must be anti-symmetric when exchanging any two momenta, we must have 
\begin{align}
\bar\beta_t^{\rm stoch}(\kvec_2,\kvec_1;\hat z)
&=-\bar\beta_t^{\rm stoch}(\kvec_1,\kvec_2;\hat z)\ ,\\
\bar\beta_t^{\rm stoch}(\kvec_1,-\kvec_1-\kvec_2;\hat z)
&=-\bar\beta_t^{\rm stoch}(\kvec_1,\kvec_2;\hat z) \ , 
\end{align}
which gives a system of equations for the coefficients $C_{n_1 n_2 n_3 n_4 n_5}$ of rank eight, leaving two independent shapes, which we can take to be 
\begin{align}
\begin{split} \label{rssbstochbasis}
\beta_t^{\rm stoch}(\kvec_1,\kvec_2,\kvec_3;\hat z)
={}& f c_{t,1}^{\rm stoch}
\Big[
(k_1^2-k_2^2)(\kvec_3\cdot\hat z)
+(k_2^2-k_3^2)(\kvec_1\cdot\hat z)
\\
&\qquad\qquad
+(k_3^2-k_1^2)(\kvec_2\cdot\hat z)
\Big]
\\
&+f^2 c_{t,2}^{\rm stoch}
\big[(\kvec_1-\kvec_2)\cdot\hat z\big]
\big[(\kvec_2-\kvec_3)\cdot\hat z\big]
\big[(\kvec_3-\kvec_1)\cdot\hat z\big] \ .
\end{split}
\end{align}
Both give non-zero, linearly independent bispectra after the full symmetrization in \eqn{rssbstoch}, and roughly scale like
\be \label{rssbstochscale}
B_{t,-}^{r,\rm stoch} (k,a)\sim
\frac{1}{ \bar n_t^2 b_1^4 P_{11} ( k , a)^2}\frac{k^5}{\kpv\knl^4}(b_1 f c^{\rm stoch}_B ) B_{t,+}^{r, \text{tree}} ( k , a )\ ,
\ee
where $c^{\rm stoch}_B$ represents the free coefficients in \eqn{rssbstochbasis}.  Since expansion along the fluid trajectory introduces a long mode, there is trivially no affect from the long-wavelength velocity on the purely stochastic terms.

These shapes can be realized with the following scalar insertions.  For the first shape, consider
\be \label{rssstochreal1}
\frac{\epsilon^{iab}\hat z^i\hat z^j}{\kpv\knl^4}
\left\langle X(\xvec_1)X(\xvec_2)
\left(\partial_j\big[(\partial_a\partial^2X (\xvec_3))(\partial_bX (\xvec_3))\big]\right)
\right\rangle \ ,
\ee
where $X$ is a Gaussian stochastic field with correlations 
\be \label{stochx}
\langle X( \kvec_1 ) X ( \kvec_2 ) \rangle = ( 2 \pi)^3 \delta_D ( \kvec_1 + \kvec_2 ) \frac{1}{\bar n_t} + \cdots  \ . 
\ee
This can be generated by a stochastic contribution to the momentum density renormalization $\mathcal O^i_{\pi_t}$ proportional to $\epsilon^{iab}(\partial_a\partial^2X)(\partial_bX)$, and gives a contribution proportional to $c_{t,1}^{\rm stoch}$ in \eqn{rssbstochbasis}.  For the second shape, consider
\be \label{rssstochreal2}
\frac{\epsilon^{iab}\hat z^i\hat z^j\hat z^k\hat z^l}{\kpv\knl^4}
\left\langle X(\xvec_1)X(\xvec_2)
\left(\partial_k\partial_l\big[(\partial_aX (\xvec_3) )(\partial_b\partial_jX (\xvec_3) )\big]\right)
\right\rangle \ ,
\ee
where again $X$ is a Gaussian stochastic field with correlations \eqn{stochx}.
This comes from $\mathcal O^{ij}_{\pi_t v}$ proportional to $\epsilon^{iab}(\partial_aX)(\partial_b\partial_jX)$, and gives a contribution proportional to $c_{t,2}^{\rm stoch}$ \eqn{rssbstochbasis}.  These shapes can be realized in other possible ways (for example with non-Gaussian stochastic fields), but since \eqn{rssbstochbasis} gives a basis for the final form of the bispectrum, they must all reduce to that form. 

As a final note, we point out that the cancellation at $\mathcal{O}(k^3)$ uses the fact that all three tracers are identical.  For multiple tracers, permutation symmetry only requires that $\beta_{t_1t_2t_3}^{\rm stoch} $ must be antisymmetric under the simultaneous exchange of momenta and tracer labels \eqn{betagentra}.  This means that 
\be
\beta_{t_1t_2t_3}^{\rm stoch}  ( \kvec_1 , \kvec_2 , \kvec_3 ; \hat z ) =  \hat z \cdot  \left( c_{t_1 t_2 t_3}^{\rm stoch} ( \kvec_1 - \kvec_2) + c^{\rm stoch}_{t_2 t_3 t_1}  (\kvec_2 - \kvec_3)+ c^{\rm stoch}_{t_3 t_1 t_2}  (\kvec_3 - \kvec_1) \right) \ , 
\ee
for $c^{\rm stoch}_{t_a t_b t_c} = c^{\rm stoch}_{t_b t_a t_c}$, leads to a non-zero contribution to the stochastic bispectrum 
\begin{align}
\begin{split}
B_{t_1 t_2 t_3}^{r,-,\rm stoch} ( \kvec_1 , \kvec_2 , \kvec_3 ; \hat z) & \supset \frac{i f \epsilon^{ijk} k_1^i k_2^j \hat z^k}{\bar n_t^2 \knl^2 \kpv} \Big( ( c_{t_1 t_2 t_3}^{\rm stoch} + c_{t_2 t_3 t_1}^{\rm stoch} -2 c_{t_3 t_1 t_2}^{\rm stoch} ) \kvec_1 \cdot \hat z \\
&  \quad \quad \quad  + (2 c^{\rm stoch}_{t_2 t_3 t_1} - c^{\rm stoch}_{t_1 t_2 t_3} - c^{\rm stoch}_{t_3 t_1 t_2}) \kvec_2 \cdot \hat z \Big)  \ , 
\end{split}
\end{align}
(which however vanishes if $ c_{t_1 t_2 t_3}^{\rm stoch} = c_{t_2 t_3 t_1}^{\rm stoch} = c_{t_3 t_1 t_2}^{\rm stoch}$).  Thus, the purely stochastic cross-bispectrum can start at $k^3/(\kpv\knl^2)$, i.e.
\be \label{multirssbstochscale}
B_{t_1 t_2 t_3}^{r,-,\rm stoch}(k,a)\sim
\frac{1}{\bar n_t^2 b_1^4 P_{11} ( k , a)^2}\frac{k^3}{\kpv\knl^2}(b_1 f c^{\rm stoch}_{B_{123}} ) B_{t,+}^{r, \text{tree}} ( k , a )\ ,
\ee
while the bispectrum of three identical tracers starts at $\mathcal{O}(k^5/(\kpv\knl^4))$. 

\subsubsection{Semi-stochastic terms}
 At tree level, the {local} semi-stochastic contribution contains one long-mode contraction and one stochastic contraction.  Choosing $\kvec_1$ as the long leg, we have
\begin{align}
\begin{split} \label{rssbss}
B_{t,-}^{r,\mathrm{ss}} ( \kvec_1 , \kvec_2 , \kvec_3 ; \hat z) 
={}&\frac{i}{\bar n_t\kpv\knl^2}
\operatorname*{sym}_{\{\kvec_1,\kvec_2,\kvec_3\}}
\epsilon^{ijk}k_2^j\hat z^k\,
\frac{k_1^i k_1^l P_{11}(k_1,a)}{k_1^2}\\
&\times\left[b_1+f\frac{(\kvec_1\cdot\hat z)^2}{k_1^2}\right]
\beta_t^{l,\mathrm{ss}}(\kvec_1,\kvec_2,\kvec_3;\hat z) \ .
\end{split}
\end{align}
The factor in square brackets is the linear redshift-space kernel on the long leg, while $k_1^i k_1^l/k_1^2$ comes from the tidal tensor $r^{il}_{(1)}$.  {For the local contributions, the remaining vector} $\beta_t^{l,\mathrm{ss}}$ is polynomial in the momenta at each order in derivatives.  

With the long leg fixed, only the part of $k_1^l\beta_t^{l,\mathrm{ss}}$ antisymmetric under $\kvec_2\leftrightarrow\kvec_3$ contributes.  Defining
\be
\bar\beta_t^{\mathrm{ss}}(\kvec_1,\kvec_2;\hat z)
\equiv k_1^l\beta_t^{l,\mathrm{ss}}(\kvec_1,\kvec_2,-\kvec_1-\kvec_2;\hat z)\ ,
\ee
we can therefore impose
\be \label{rssbsscond}
\bar\beta_t^{\mathrm{ss}}(\kvec_1,-\kvec_1-\kvec_2;\hat z)
=-\bar\beta_t^{\mathrm{ss}}(\kvec_1,\kvec_2;\hat z) \ .
\ee
At linear order in momenta, the only possible term in $\bar\beta_t^{\mathrm{ss}}$ is $\kvec_1\cdot\hat z$, which is symmetric under this exchange and hence gives zero.  The next possible term in $\bar\beta_t^{\mathrm{ss}}$ is cubic, giving an overall contribution of order $k^3P_{11}$ after including the $\epsilon^{ijk}$ prefactor and tidal denominator.

For $\bar\beta_t^{\mathrm{ss}}$ at cubic order, we use the same monomial expansion as in \eqn{rssbstochpoly}, with the additional restriction
\be
2n_1+n_3+n_4\geq1 \ ,
\ee
which enforces that $\bar \beta_t^{\rm ss}$ has one explicit factor of $k_1^l$ already.  There are eight such combinations.  Imposing \eqn{rssbsscond} gives coefficient constraints of rank five, leaving three independent shapes.  Substituting $\kvec_3=-\kvec_1-\kvec_2$, the three independent terms are
\begin{align}
\begin{split} \label{rssbssbasis}
\bar\beta_t^{\mathrm{ss}}(\kvec_1,\kvec_2;\hat z)
={}& \frac{3}{2} f c_{t,1}^{\mathrm{ss}} \Big[(\kvec_1\cdot\hat z)\,\kvec_1\cdot(\kvec_1+2\kvec_2)-k_1^2\big[(\kvec_1+2\kvec_2)\cdot\hat z\big]\Big] \\
&+3 f c_{t,2}^{\mathrm{ss}} k_1^2\big[(\kvec_1+2\kvec_2)\cdot\hat z\big]
+3 f^2 c_{t,3}^{\mathrm{ss}}(\kvec_1\cdot\hat z)^2\big[(\kvec_1+2\kvec_2)\cdot\hat z\big] \ .
\end{split}
\end{align}
All three survive full symmetrization and are linearly independent for a generic $P_{11}$.  Exchanges involving the long leg change the argument of $P_{11}$ as well as its linear redshift-space kernel; they do not impose further antisymmetry conditions on the fixed-long-leg numerator.  The leading scaling is therefore
\be \label{rssbssscale}
B_{t,-}^{r,\mathrm{ss}}(k,a)\sim
\frac{1 }{\bar n_t b_1^2 P_{11}(k,a)}\frac{k^3}{\kpv\knl^2} (f c^{\rm ss}_B) B_{t,+}^{r,\text{tree}} ( k , a )  \ ,
\ee
where $c^{\rm ss}_B$ represents the free coefficients in \eqn{rssbssbasis}.  

We can realize the above shapes with the following scalar insertions 
\begin{align}
&\frac{\epsilon^{iab}\hat z^i\hat z^j}{\kpv\knl^2}
\langle\delta^{(1)}_{r,t}(\xvec_1)X(\xvec_2)
\partial_j[r^{ac}_{(1)}(\xvec_3)\partial_b\partial_cX(\xvec_3)]
\rangle \ , \label{rssssreal1}\\
&\frac{\epsilon^{iab}\hat z^i\hat z^j}{\kpv\knl^2}
\langle\delta^{(1)}_{r,t}(\xvec_1)X(\xvec_2)
\partial_j[(\partial_a\delta^{(1)}(\xvec_3))(\partial_bX(\xvec_3))]
\rangle \ , \label{rssssreal2}\\
&\frac{\epsilon^{iab}\hat z^i\hat z^j\hat z^k\hat z^l}{\kpv\knl^2}
\langle\delta^{(1)}_{r,t}(\xvec_1)X(\xvec_2)
\partial_k\partial_l[r^{ja}_{(1)}(\xvec_3) \partial_bX(\xvec_3)]
\rangle \ , \label{rssssreal3}
\end{align}
where $X$ is a Gaussian stochastic field with correlation \eqn{stochx}.
The first two arise from $\mathcal O^{i}_{\pi_t}$, while the third arises from $\mathcal O^{ij}_{\pi_t v}$.  After including all external-leg assignments, \eqn{rssssreal1}, \eqn{rssssreal2}, and \eqn{rssssreal3}, multiplied respectively by $f c_{t,1}^{\rm ss}$, $f c_{t,2}^{\rm ss}$, and $f^2 c_{t,3}^{\rm ss}$, generate the corresponding terms in \eqn{rssbssbasis}.  These examples establish that all three allowed shapes can be realized by individual scalar density insertions.  

One could ask whether the expansion along the fluid trajectory can create more shapes than we have found above.  The answer, at least to the order that we work, is no, and this can be seen by the following direct calculation.  Let $\delta^{(1)}_{r,t,\epsilon} ( \xvec, \hat z, a)$ be the full purely stochastic contribution (containing both parity-even and parity-odd terms).  The fluid expansion of this comes from $\delta^{(1)}_{r,t,\epsilon} ( \xfl ( \xvec , a , a_{\rm in}), \hat z, a)$, which in Fourier space gives up to first order in the long mode (neglecting $D(a_{\rm in}) / D(a)$)
\be
[\delta^{(1)}_{r,t,\epsilon} ( \xfl ( \xvec , a , a_{\rm in}), \hat z, a)]_{\kvec} = \delta^{(1)}_{r,t,\epsilon} ( \kvec, \hat z, a) +  \int_{\qvec} \frac{\vec q \cdot (\kvec - \vec q)}{q^2} \delta^{(1)}(\vec q,a) \delta^{(1)}_{r,t,\epsilon}(\kvec-\vec q,\hat z,a) + \cdots \ .
\ee
This second-order piece is a semi-stochastic term, and would contribute to the bispectrum through
\be
\langle \delta^{(1)}_{r,t} ( \xvec_1, \hat z , a) \delta^{(1)}_{r,t,\epsilon} ( \xfl ( \xvec_2 , a , a_{\rm in}), \hat z, a) \delta^{(1)}_{r,t,\epsilon} ( \xfl ( \xvec_3 , a , a_{\rm in}), \hat z, a) \rangle  \ , 
\ee
which in Fourier space gives the bispectrum 
\begin{align}
\begin{split} \label{fsstochfl}
& \left[b_1+f\frac{(\kvec_1\cdot\hat z)^2}{k_1^2}\right]\frac{P_{11}(k_1,a)}{k_1^2} \left[(\kvec_1\cdot\kvec_2)P_{r,t,\epsilon}(\kvec_2,\hat z,a)+(\kvec_1\cdot\kvec_3)P_{r,t,\epsilon}(\kvec_3,\hat z,a)\right]+\text{2 cyc.}  \ ,
\end{split}
\end{align}
where 
\be \label{stochpsgen}
\langle \delta^{(1)}_{r,t,\epsilon} ( \kvec , \hat z , a ) \delta^{(1)}_{r,t,\epsilon} ( \kvec ' , \hat z , a ) \rangle = (2 \pi)^3 \delta_D ( \kvec + \kvec') P_{r,t,\epsilon}( \kvec , \hat z , a ) \ . 
\ee
The power spectrum of the stochastic fields, at all orders in derivatives, must satisfy $P_{r,t,\epsilon}( \kvec , \hat z , a ) = P_{r,t,\epsilon}( -\kvec , \hat z , a )$ because we can exchange the two fields on the left-hand-side of \eqn{stochpsgen}.  Thus, we see that \eqn{fsstochfl} is parity-even, regardless of the parity properties of $\delta^{(1)}_{r,t,\epsilon} ( \kvec, \hat z, a) $.  
This is because the power spectrum of the stochastic fields is parity even, and all of the kernels in momentum space, including the one associated with $v^i_{(1)}\partial_i \delta^{(1)}_{r,t} ( \xvec, \hat z , a) $, are parity even.

%
%
%
\section{{Late-time parity violation in the trispectrum}} \label{pvsec}

In this Section, we consider the leading late-time parity-violating contributions to the tree-level trispectrum in real space for a single tracer.  For the response terms, we give several illustrative examples without attempting to construct a complete basis.  For the {local} stochastic and semi-stochastic terms, we derive complete bases at the lowest order in derivatives for which each contribution is nonzero.  {We discuss non-locally-contributing terms in redshift space in \secref{nlcsec}.}

The parity-odd part of the trispectrum $T_-$ in terms of the full trispectrum $T$ is defined analogously to the bispectrum in \secref{pvbispsec}
\be
T_{-}( \kvec_1 , \kvec_2 , \kvec_3 , \kvec_4) \equiv \frac{1}{2}\left( T ( \kvec_1 , \kvec_2 , \kvec_3 , \kvec_4) - T ( -\kvec_1 , -\kvec_2 , -\kvec_3 , -\kvec_4)  \right) \ , 
\ee
which is purely imaginary and has the form
\be \label{taudef}
T_{- }( \kvec_1 , \kvec_2 , \kvec_3 , \kvec_4)  = \operatorname*{sym}_{\{\kvec_1 , \dots , \kvec_4\}}   i \epsilon^{ijk} k_1^i k_2^j k_3^k  \, \tau( \kvec_1 , \kvec_2 , \kvec_3 , \kvec_4)  \ , 
\ee
where $\tau$ is parity even and real.  The parity even part of the trispectrum $T_+$ is similarly defined by 
\be
T_{+}( \kvec_1 , \kvec_2 , \kvec_3 , \kvec_4) \equiv \frac{1}{2}\left( T ( \kvec_1 , \kvec_2 , \kvec_3 , \kvec_4) + T ( -\kvec_1 , -\kvec_2 , -\kvec_3 , -\kvec_4)  \right) \ , 
\ee
and is real.  The leading tree-level trispectrum is given by
\begin{align}
\begin{split}
T^{\rm tree}_t ( \kvec_1 , \kvec_2 , \kvec_3 , \kvec_4) & = \left( \langle \delta^{(1)}_{t} (\kvec_1) \delta^{(1)}_{t} ( \kvec_2 ) \delta^{(1)}_{t} ( \kvec_3) \delta^{(3)}_{t} (\kvec_4) \rangle' + \text{ 3 perms.} \right) \\
& \quad \quad +  \left(  \langle \delta^{(1)}_{t} (\kvec_1) \delta^{(1)}_{t} ( \kvec_2 ) \delta^{(2)}_{t} ( \kvec_3) \delta^{(2)}_{t} (\kvec_4) \rangle' + \text{ 5 perms.} \right)  \ , 
\end{split}
\end{align}
which means that the leading parity-even trispectrum roughly scales like
\be \label{ttreeest}
T_{t, +}^{\rm tree} ( k , a )  \sim b_1^4 P_{11} ( k , a)^3 \ . 
\ee

We start with the response terms.  The lowest-order tree-level term that violates parity in the real-space trispectrum starts at third order in perturbations, because it is not possible to build a scalar with $\epsilon^{ijk}$ and less than three different wave vectors.  At third order in perturbations, a term that violates parity is, for example,
\be \label{poadia}
\delta_{t}^{(3)} \supset \frac{c_{T,-}}{k_{\rm PV} \knl^2} \epsilon^{ijk} r^{il} \partial_l r^{jm} \partial^2 r^{km} \ , 
\ee
where $k_{\rm PV}$ is the scale associated to the microphysics that breaks parity.  As can be seen in \eqn{pvvort}, this kind of term can come from a parity-violating interaction suppressed by $\kpv$ that involves the gravitationally generated vorticity that is suppressed by $\knl^2$.   The term in \eqn{poadia} contributes
\begin{align}
\begin{split} \label{pvafull2}
T_{t,-}   \supset  \frac{ 24 i b_1^3 c_{T,-} }{\kpv \knl^2}  \operatorname*{sym}_{\{\kvec_1 , \dots , \kvec_4\}}  \epsilon^{ijk} k_1^i k_2^j k_3^k \,  \frac{ \kvec_1 \cdot \kvec_2 \, \kvec_2 \cdot \kvec_3}{k_1^2 k_2^2}  \,  P_{11} ( k_1 , a ) P_{11} ( k_2 , a ) P_{11} ( k_3 , a)  \ ,
 \end{split}
 \end{align}
 which we can estimate as
 \be \label{tminaest}
 T_{t,-}  ( k , a ) \sim \frac{ k^3}{\kpv \knl^2} \frac{c_{T,-}}{b_1} T_{t,+}^{\rm tree} ( k , a ) \ .
 \ee
These kinds of terms are suppressed by three derivatives with respect to the leading parity-even contribution \eqn{ttreeest}.\footnote{This is six less derivatives than the tree-level term discussed in \cite{Cabass:2022oap}.  Also, it appears to us likely that the full independent set of higher-derivative tree-level terms similar to \eqn{pvafull2} are counterterms for the UV limits of some of the one-loop trispectrum terms discussed in \cite{Cabass:2022oap}, and thus are needed for renormalization.  However, the specific topology shown in Eq. (54) of that reference vanishes for any parity-violating interaction vertex.  We briefly discuss these issues in \appref{pv1loopapp}.}  However, depending on the scale $\kpv$, it can be quite close in size to the one-loop term, see \secref{resultssec}.  Using arguments similar to those for the bispectrum response terms, contributions from the fluid trajectory start at higher order.

 Parity violation can also happen in the stochastic terms.  Stochastic terms describe how short-wavelength modes can randomly combine into a long-wavelength mode.  If the microphysics describing the short-wavelength modes violates parity, then those modes can combine into a long-wavelength configuration that violates parity.  The purely stochastic parity-even trispectrum is
 \be
 T_{t,+}^{\rm stoch} = \frac{1}{\bar n_t^3} \ ,
 \ee
where $\bar n_t$ is the number density of the tracer.  Higher-derivative corrections to this term are made by dot products of $\kvec_1$, $\kvec_2$, $\kvec_3$, and $\kvec_4$.  The parity-even higher derivative correction thus starts at order $k^2$
 \be
 T_{t,+}^{\rm stoch, HD}(k,a) \sim \frac{1}{\bar n_t^3} \frac{k^2}{\knl^2}\ .
 \ee
 These terms are typically included in data analyses which include loops (see for example \cite{DAmico:2022gki, DAmico:2022osl} with the one-loop power spectrum and one-loop bispectrum).  The first non-zero {local} parity-odd correction to the purely stochastic term, however, starts at order $k^9$ from a term like 
\begin{align}
\begin{split} \label{pvafull}
T_{t,-}^{ \text{stoch}}   \supset  \frac{ 24 i  }{\bar n_t^3 \kpv \knl^8}  \operatorname*{sym}_{\{\kvec_1 , \dots , \kvec_4\}}  \epsilon^{ijk} k_1^i k_2^j k_3^k \, (\kvec_1 \cdot \kvec_2)^2 (\kvec_1 \cdot \kvec_3) \ .
 \end{split}
 \end{align}
 Indeed, this is the lowest order in $k$ term that can be created by contracting $\kvec_1$, $\kvec_2$, $\kvec_3$, and $\kvec_4$ with one $\epsilon^{ijk}$ and the rest with $\delta_K^{ij}$, after imposing momentum conservation (see \appref{pvstochapp}).  

There are also the so-called semi-stochastic terms, which are generated by a mix of stochastic fields and long-wavelength fields.  There are two types of semi-stochastic contributions to the parity-even trispectrum.  The first has one factor of $P_{11}$ and the leading order in derivatives is schematically given by
\be \label{tass1}
T_{t,+}^{\text{ss}, 1} ( k , a ) \sim \frac{1}{\bar n_t^2} b_1^2 P_{11} ( k , a )  \ ,
\ee
while the second type has two factors of $P_{11}$ and the leading order in derivatives is schematically given by
 \be \label{tass2}
T_{t,+}^{\text{ss}, 2} ( k , a ) \sim \frac{1}{\bar n_t} b_1^3 P_{11} ( k , a )^2 \ . 
\ee

Semi-stochastic terms can also be generated in a parity-violating way.  First we consider the {local} terms with one factor of $P_{11}$.  {As shown in \appref{pvstochapp}, the lowest possible order in derivatives is suppressed by $k^5$ with respect to \eqn{tass1}} and has the form
\be\label{tminass1}
T_{t,-}^{\text{ss},1} \supset \frac{ 12 i b_1 c_T^{\rm ss,1}}{\kpv \knl^4 \bar n_t^2}\operatorname*{sym}_{\{\kvec_1 , \dots , \kvec_4\}}  \epsilon^{ijk} k_1^i k_2^j k_3^k \frac{(k_1^2-k_2^2) \kvec_3 \cdot ( \kvec_1 + \kvec_2)}{k_3^2} P_{11}(k_3 , a )  \ .
\ee  
This term scales roughly like
\begin{align}
\begin{split}  \label{tminass1est}
T_{t,-}^{\text{ss},1} (k,a) & \sim  \frac{k^5}{\kpv \knl^4} \frac{c_T^{\rm ss,1}}{b_1} T_{t,+}^{\text{ss},1} (k,a) \\
& \sim  \frac{k^5}{\kpv \knl^4}  \frac{1}{\bar n_t^2 b_1^4 P_{11} (k,a)^2} (b_1 c_T^{\rm ss,1}) T_{t,+}^{\text{tree}} ( k , a )   \ . 
\end{split}
\end{align}
Next, we consider the {local} semi-stochastic terms with two factors of $P_{11}$, which turn out the be the least suppressed with respect to their parity-even counterpart.  {As shown in \appref{pvstochapp}, the lowest possible order in derivatives is suppressed by $k^3$ with respect to \eqn{tass2}}, and has the form, for example,
\be \label{tminass2}
T_{t,-}^{\text{ss},2} \supset     \frac{24 i b_1^2 c_T^{\rm ss,2} }{\kpv \knl^2 \bar n_t}  \operatorname*{sym}_{\{\kvec_1 , \dots , \kvec_4\}}    \epsilon^{ijk} k_1^i k_2^j k_3^k  \frac{\kvec_2 \cdot \kvec_3}{ k_2^2}  P_{11} ( k_1 ,a)   P_{11} ( k_2 , a )  \ , 
\ee
which scales roughly like
\begin{align}
\begin{split} \label{tminass2est}
T_{t,-}^{\text{ss},2} (k,a) &\sim  \frac{k^3}{\kpv \knl^2}  \frac{c_T^{\rm ss,2}}{b_1} T_{t,+}^{\text{ss},2} (k,a)  \\
& \sim  \frac{k^3}{\kpv \knl^2}  \frac{c_T^{\rm ss,2} }{\bar n_t b_1^2 P_{11} (k,a)} T_{t,+}^{\rm tree} ( k , a ) \ . 
\end{split}
\end{align}

Similar to the semi-stochastic bispectrum, there are no extra shapes in $T_{t,-}^{\text{ss},1}$ and $T_{t,-}^{\text{ss},2}$ from the fluid trajectory (to the order that we work).  This is because $T_{t,-}^{\text{ss},1}$ involves the bispectrum of the stochastic field, which, in real space, is parity even due to homogeneity and isotropy.  $T_{t,-}^{\text{ss},2}$ involves the power spectrum of the stochastic fields, which is also parity even.  All of the other momentum-dependent kernels, including those from the fluid expansion, that make up the trispectrum are also parity-even, and so the final signal is also parity even.

%
\section{Parity violation with isocurvature modes} \label{pvisosec}

Above, we have only considered adiabatic modes.  However, it is {not inconceivable that if parity is broken, it is actually preserved to lowest order for the adiabatic modes}.  Physically, this could come about if the parity-violating mechanism only arises when considering the difference between the two species, through the relative velocity for example.  Here, we consider the case of two fluids for demonstration.  These two fluids can be CDM plus baryons (see for example \cite{Tseliakhovich:2010bj, Dalal:2010yt, Yoo:2011tq, Mirbabayi:2014zca, Angulo:2015eqa, Blazek:2015ula, Lewandowski:2015ziq, Schmidt:2016coo, Braganca:2020nhv}), an ultralight scalar field such as an axion \cite{Verdiani:2025jcf}, or a warm dark-matter species \cite{Celik:2025wkt}.  With two species, we have two sets of fluid variables, and it is often convenient to work in terms of the adiabatic mode (the one that directly couples to gravity through the Poisson equation), and the isocurvature mode (the one related to the relative fluctuations), and we give the relevant equations and definitions for the case of CDM plus baryons in \appref{baryonsapp}.  However, with the appropriate transfer functions, our results below are applicable for any two-fluid system.  The general bias expansion for the tracer overdensity can now contain the isocurvature modes, including the relative velocity $v_I^i$ with no spatial derivatives \cite{Tseliakhovich:2010bj, Dalal:2010yt, Yoo:2011tq, Mirbabayi:2014zca, Angulo:2015eqa, Blazek:2015ula, Lewandowski:2015ziq, Schmidt:2016coo, Braganca:2020nhv}.  At linear order in particular, we have
\begin{align}
\begin{split} \label{littlettfs}
\delta^{(1)}_I ( \kvec , a ) & = t_{\delta_I} ( k , a) \delta_A^{(1)} ( \kvec , a )  \ , \\
 \theta^{(1)}_A ( \kvec , a ) & = t_{\theta_A} ( k , a) \delta_A^{(1)} ( \kvec , a )  \ , \\
  \theta^{(1)}_I ( \kvec , a ) & = d_{\theta_I}(a)   t_{\theta_I} ( k , a) \delta_A^{(1)} ( \kvec , a )  \ , 
\end{split}
\end{align}
where $t_{\delta_I}$, $ t_{\theta_A}$, and $t_{\theta_I} $ are ratios of the relevant transfer functions.\footnote{For CDM and baryons, we have
\begin{align}
\begin{split}
t_{\delta_I} ( k , a )  \equiv \frac{T_I ( k , a ) }{T_A ( k , a) } \ , \quad t_{\theta_A} ( k , a )  \equiv \frac{a T_A' ( k , a ) }{f T_A ( k , a) }   \andd t_{\theta_I} ( k , a )  \equiv \frac{a T_I '  ( k , a ) }{ f T_A ( k , a) }  \ ,
\end{split}
\end{align}
where $T_A$ and $T_I$ are defined in \eqn{tatidef}.  Roughly, following \cite{Braganca:2020nhv}, their sizes can be estimated as
\be
t_{\delta_I} ( k , a ) \sim \epsilon^2 \frac{D(a_0)}{D(a)} \ , \quad t_{\theta_A} ( k , a ) \sim 1 \andd |t_{\theta_I} ( k , a )| \sim \epsilon^3 \left( \frac{a}{a_0} \right)^{-1/2} \frac{D(a_0)}{D(a)} \ ,
\ee
where $\epsilon \equiv \sqrt{a_{\rm in} / a_0} \approx 0.07$, and $a_{\rm in} \approx 5 \times 10^{-3}$ is approximately the time when the adiabatic and isocurvature modes are comparable.  Here, we have used that $\delta_I$ is dominated by the constant isocurvature mode, while $\theta_I$ only receives a contribution from the decaying isocurvature mode, for which we have assumed the EdS time dependence.  For our numerical estimates below, we use the full scale- and time-dependent transfer functions computed with CLASS. }
We have added the unknown time dependent function $d_{\theta_I}(a) $ to $  \theta^{(1)}_I$ to account for the fact that the linear equation for $\theta^{(1)}_I$ may contain an unsuppressed linear term coming from the relative velocity (as is the case for baryons \cite{Braganca:2020nhv}).  The isocurvature modes can also be sourced by EFT counterterms through non-linear evolution, in the same way that the adiabatic modes are.  

Since $v^i_I$ can be included in the bias expansion, we need to consider in what units.  Restoring the velocity units of $v^i_I$, there are two obvious possibilities.  The first is in units of the speed of light, and the second is in units of the non-linear scale, i.e. 
\be
\frac{v^i_I}{c} \ , \quad \text{vs.} \quad  \frac{v^i_I}{v_{\rm NL}} \ , \quad \text{where} \quad v_{\rm NL} = \frac{a H f}{\knl} \ .
\ee
If bias terms are generated by purely relativistic effects, one would expect the relativistic suppression $v^i_I / c$.  However, it seems to us not unlikely that the tracer distribution on large scales is actually sensitive to relative velocities on the order of the non-linear scale, given that this is the main dynamical scale in the problem.  For example, if baryons and CDM simply have an order-one velocity difference, we would expect galaxy formation to be sensitive to this.  Similar points have been made in related contexts, for example \cite{Schmidt:2016coo, Schmidt:2017lqe}, where they include galaxy bias terms where the relative velocity is in units of the virial velocity of the halo, which is approximately $v_{\rm NL}$ (at least for the estimates that we are interested in for this work).  This is also the scaling explicitly assumed in \cite{Angulo:2015eqa} and is consistent with the power counting in \cite{Celik:2025wkt}.\footnote{Specifically, \cite{Angulo:2015eqa} includes a term in the bias expansion of the form $v^i_I \partial_i \delta / H = (\knl v^i_I / H)(\partial_i \delta / \knl)$, while \cite{Celik:2025wkt} includes the relative velocity in the galaxy velocity expansion as $v_g^i = v_m^i + \beta_r v_I^i$, with $\beta_r$ allowed to be order one, suggesting that the adiabatic and relative velocities should be normalized by the same characteristic velocity scale.}   Thus, for the sake of this work, we will include the relative velocity in the units $v^i_I / v_{\rm NL}$.

Operationally, there are (at least) two different ways that isocurvature modes could imprint a parity-violating signal on the tracer distribution.  The first is through the relative velocity $v^i_I$, which is a Galilean scalar and can now appear in the bias expansion without a gradient.  This can lead to shapes genuinely distinct from the adiabatic shapes that we found above, but it can also lead to the same shapes that we found above.  The second possibility does not involve the bare $v^i_I$, but since we now have two non-identical fields, we can form distinct non-vanishing shapes from the all adiabatic case.  We will consider these two possibilities in the bispectrum and trispectrum below.  

As a summary, we find the following noteworthy results.  First, as we will see, even if parity is preserved in the underlying adiabatic dynamics, it can have an effect on tracer clustering that is of the same form that we found in the previous sections, proportional to all adiabatic fields.  Second, terms which contain the relative velocity without spatial derivatives have an enhanced signal in the equal-time squeezed limit bispectrum, even for a single tracer.  This can be contrasted with the parity-even case, where the leading squeezed limit of the bispectrum for a single tracer vanishes because of translation invariance \cite{Crisostomi:2019vhj, Lewandowski:2019txi}.    In this section, we do not find a complete basis of parity-violating operators, rather we discuss certain examples that highlight the specific role of the isocurvature modes.  For this reason, we ignore possible flow terms for simplicity.

%

\subsection{Bispectrum in redshift space}  \label{isobispsec}

We start with the first type of effect, that coming from the relative velocity $v^i_I$.  In this case, there are two possibilities worth mentioning.  Considering again the redshift-space map \eqn{rssmap2} and the redshift-space counterterms \eqn{rsscts}, with two fluids we can now have the relative velocity itself as a counterterm in $[\pi_t^i]_R$, i.e.
\be \label{opivict}
\mathcal{O}^i_{\pi_t} \supset \bar \rho_t \, c_{v_I} v^i_I \ . 
\ee
The relative velocity can be sourced by the stress tensors and the effective force $\gamma^i$ in \eqn{eomvel2}.  A particularly interesting example is the case where parity violation only enters through the effective force, for example
\be
\gamma^i \propto \frac{\bar \rho (a H)^2 f}{\kpv \knl^2} \epsilon^{ijk} r^{jl}_{A} \partial^2 r^{kl}_{A} \ .
\ee
In this case, parity is preserved in the purely adiabatic sector, since the effective force cancels there.  However, this force sources the relative velocity, contributing
\be \label{visotrisp}
v^i_{I,(2)} \supset \frac{a H f c_{\gamma}}{\kpv \knl^2} \epsilon^{ijk} r^{jl}_{A,(1)} \partial^2 r^{kl}_{A,(1)} \ , 
\ee
which inserted into \eqn{opivict} and the redshift-space map, gives
\be \label{viback}
[\delta_{r,t,-}^{(2)}]_R \supset - \frac{c_{v_I}}{aH} \hat z^i \hat z^j \partial_i v^j_{I,(2)}
= - \frac{f c_{v_I} c_\gamma}{\kpv \knl^2} \hat z^i \hat z^j \partial_i \left( \epsilon^{jab} r^{ac}_{A,(1)} \partial^2 r^{bc}_{A,(1)} \right) \ .
\ee
This is the same form as the first term in \eqn{delta2rtmpv}.  Thus, we see that even if parity is preserved in the adiabatic sector (i.e. neither the bias \eqn{opivict} nor the adiabatic solutions break parity explicitly), we can generate the same kind of parity violation as the purely adiabatic case through the relative velocity $v^i_I$.  

The second possibility is that the linear relative velocity $v^i_{I,(1)}$ itself appears in parity-violating counterterms.  For example, we can have
\begin{align}
\begin{split} \label{rssisocts}
\mathcal{O}^i_{\pi_t,(2),-} &\supset \frac{\bar \rho_t}{\kpv} c_{\pi_t}^{v_I} \epsilon^{iab} v^a_{I,(1)} \partial_b \delta_A^{(1)} \ , \\
\mathcal{O}^{ij}_{\pi_t v,(2),-} &\supset \frac{\bar \rho_t aHf}{\kpv} \frac{c_{\pi_t v}^{v_I}}{2} \left( \epsilon^{iab} v^a_{I,(1)} r^{jb}_{A,(1)} + \epsilon^{jab} v^a_{I,(1)} r^{ib}_{A,(1)} \right) \ .
\end{split}
\end{align}
Neither of these terms are possible in the purely adiabatic case, since the adiabatic velocity cannot appear without a spatial derivative in the Galilean-invariant counterterms.  Inserting these into \eqn{rssmap2}, we have
\begin{align}
\begin{split} \label{delta2rtmpviso}
[\delta_{r,t,-}^{(2)}]_R \supset {}&
- \frac{c_{\pi_t}^{v_I}}{aH\kpv} \hat z^i \hat z^j \partial_i \left( \epsilon^{jab} v^a_{I,(1)} \partial_b \delta_A^{(1)} \right)  + \frac{f c_{\pi_t v}^{v_I}}{2aH\kpv} \hat z^i \hat z^j \hat z^k \hat z^l \partial_i \partial_j \left( \epsilon^{kab} v^a_{I,(1)} r^{lb}_{A,(1)} \right) \ .
\end{split}
\end{align}
 Using \eqn{littlettfs}, we have
\be
v^i_{I,(1)} ( \kvec , a ) = i a H f \frac{k^i}{k^2} d_{\theta_I}(a) t_{\theta_I}(k,a) \delta_A^{(1)} ( \kvec , a ) \ ,
\ee
so that the contribution from the above to the symmetrized second-order kernel is
\begin{align}
\begin{split} \label{bisppvkerneliso}
K_{t,-,v_I}^{r,(2)} ( \kvec_1 , \kvec_2 , \hat z ; a )
\equiv {}& \frac{i \epsilon^{ijk} k_1^i k_2^j \hat z^k}{2 \kpv k_1^2 k_2^2} d_{\theta_I}(a) \Bigg[
f c_{\pi_t}^{v_I} \big[(\kvec_1+\kvec_2)\cdot\hat z\big]
\Big[ k_2^2 t_{\theta_I}(k_1,a) - k_1^2 t_{\theta_I}(k_2,a) \Big] \\
& \quad - \frac{f^2}{2} c_{\pi_t v}^{v_I} \big[(\kvec_1+\kvec_2)\cdot\hat z\big]^2
\Big[ (\kvec_2\cdot\hat z) t_{\theta_I}(k_1,a) - (\kvec_1\cdot\hat z) t_{\theta_I}(k_2,a) \Big]
\Bigg] \ .
\end{split}
\end{align}
Both of these terms give non-zero contributions to the bispectrum after including all permutations in \eqn{bpvshapeexp}, even if $t_{\theta_I}(k,a)$ is independent of $k$.  Roughly, these contributions scale like
\be \label{brmtestiso}
B_{t,-,v_I}^{r}(k,a) \sim \frac{k}{\kpv} \frac{f c_{B,-}^{v_I}}{b_1} d_{\theta_I}(a) t_{\theta_I}(k,a) B_{t,+}^{r,\rm tree}(k,a) \ ,
\ee
where $c_{B,-}^{v_I}$ represents the coefficients in \eqn{bisppvkerneliso}.  Thus, compared with the purely adiabatic contribution \eqn{brmtest}, these terms are suppressed by two fewer spatial derivatives, but are additionally suppressed by the isocurvature transfer function $t_{\theta_I}$. 

Terms with an explicit $v^i_I$ can also give rise to new { local semi-stochastic} terms.  For example, similar to \eqn{rssisocts}, we can have
\be
\mathcal{O}^i_{\pi_t,(2),-} \supset \frac{\bar \rho_t}{\kpv} c_{\pi_t,\epsilon}^{v_I} \epsilon^{ijk} v^j_{I,(1)} \partial_k X \ ,
\ee
where $X$ is a stochastic scalar with correlation \eqn{stochx}.  This gives the semi-stochastic contribution
\begin{align}
\begin{split}
B_{t,-,v_I}^{r,\rm ss} \supset {}& \frac{i f c_{\pi_t,\epsilon}^{v_I} d_{\theta_I}(a)}{\bar n_t \kpv} \epsilon^{ijk} k_1^i k_2^j \hat z^k
\left[ b_1 + f ( \hat k_1 \cdot \hat z )^2 \right] \\
& \quad \times \frac{P_{11}(k_1,a) t_{\theta_I}(k_1,a)}{k_1^2} \big[ ( \kvec_3 - \kvec_2 ) \cdot \hat z \big] + \text{2 cyc.} \ ,
\end{split}
\end{align}
which we can estimate as
\be \label{rssbssscaleiso}
B_{t,-,v_I}^{r,\rm ss}(k,a) \sim \frac{1}{\bar n_t b_1^2 P_{11}(k,a)} \frac{k}{\kpv} f c_{\pi_t,\epsilon}^{v_I} d_{\theta_I}(a) t_{\theta_I}(k,a) B_{t,+}^{r,\rm tree}(k,a) \ .
\ee
Thus, similar to the response terms, the presence of the relative velocity allows for a semi-stochastic contribution that is suppressed by two fewer spatial derivatives than its purely adiabatic counterpart \eqn{rssbssscale}, and is enhanced in the squeezed limit.

The other broad possibility is without the explicit $v^i_I$, but using the fact that we now have two non-identical fields in the bias expansion.   For example, we can now have
\begin{align}
\begin{split} \label{rssisocts2}
\mathcal{O}^i_{\pi_t,(2),-} \supset {}&
\frac{\bar \rho_t aHf}{\kpv} c_{\pi_t,1}^{\delta_I} \epsilon^{ijk} p_{I,(1)}^{jl} r_{A,(1)}^{kl}  + \frac{\bar \rho_t aHf}{\kpv \knl^2} c_{\pi_t,2}^{\delta_I} \epsilon^{ijk} \partial_j \delta_I^{(1)} \partial_k \delta_A^{(1)} \ .
\end{split}
\end{align}
Both of these terms would vanish identically if we replaced the isocurvature fields with their adiabatic counterparts, since $p_{A,(1)}^{ij} = r_{A,(1)}^{ij}$.  Inserting these into \eqn{rssmap2}, we have
\begin{align}
\begin{split}
[\delta_{r,t,-}^{(2)}]_R \supset {}&
- \frac{f c_{\pi_t,1}^{\delta_I}}{\kpv} \hat z^i \hat z^j \partial_i \left( \epsilon^{jab} p_{I,(1)}^{ac} r_{A,(1)}^{bc} \right)  - \frac{f c_{\pi_t,2}^{\delta_I}}{\kpv \knl^2} \hat z^i \hat z^j \partial_i \left( \epsilon^{jab} \partial_a \delta_I^{(1)} \partial_b \delta_A^{(1)} \right) \ .
\end{split}
\end{align}
Using \eqn{littlettfs}, the contribution to the symmetrized second-order kernel is
\begin{align}
\begin{split} \label{bisppvkerneliso2}
K_{t,-,\delta_I}^{r,(2)} ( \kvec_1 , \kvec_2 , \hat z ; a )
\equiv {}& \frac{i f \epsilon^{ijk} k_1^i k_2^j \hat z^k}{2 \kpv} \big[(\kvec_1+\kvec_2)\cdot\hat z\big]  \Bigg[ - c_{\pi_t,1}^{\delta_I} d_{\theta_I}(a) \frac{\kvec_1 \cdot \kvec_2}{k_1^2 k_2^2}
\Big[ t_{\theta_I}(k_1,a) - t_{\theta_I}(k_2,a) \Big] \\
& \hspace{2in} + \frac{c_{\pi_t,2}^{\delta_I}}{\knl^2}
\Big[ t_{\delta_I}(k_1,a) - t_{\delta_I}(k_2,a) \Big] \Bigg] \ .
\end{split}
\end{align}
In contrast to \eqn{bisppvkerneliso}, both of these terms vanish if the corresponding transfer functions are independent of $k$.  Roughly, these two contributions to the bispectrum scale respectively like 
\begin{align}
\begin{split} \label{brmtestiso2}
B_{t,-,\delta_I,1}^{r}(k,a) &\sim \frac{k}{\kpv} \frac{f c_{\pi_t,1}^{\delta_I}}{b_1} d_{\theta_I}(a) \frac{ \partial t_{\theta_I}(k,a)}{\partial \log k} B_{t,+}^{r,\rm tree}(k,a) \ , \\
B_{t,-,\delta_I,2}^{r}(k,a)  &\sim \frac{k^3}{\kpv \knl^2} \frac{f c_{\pi_t,2}^{\delta_I}}{b_1} \frac{ \partial t_{\delta_I}(k,a)}{\partial \log k} B_{t,+}^{r,\rm tree}(k,a) \ .
\end{split}
\end{align}

The bispectrum induced by the terms with the bare relative velocity \eqn{bisppvkerneliso} has the unique feature that it is enhanced in the equal-time squeezed limit, even for a single tracer.  To see this, consider the configuration $\{ \qvec , \kvec - \qvec / 2 , -\kvec - \qvec / 2 \}$, with $q \ll k$.  Keeping only the terms enhanced by $k/q$, we have from \eqn{bpvshapeexp} and \eqn{bisppvkerneliso}
\begin{align}
\begin{split}
B_{t,-,v_I}^{r} ( \qvec , \kvec - \qvec / 2 , -\kvec - \qvec / 2 ; \hat z )
\rightarrow {}& -\frac{i f}{\kpv} d_{\theta_I} ( a ) t_{\theta_I} ( q , a )
K_1^{r,t}(\qvec , \hat z) P_{11} ( q , a ) \\
& \quad \times \Bigg\{ \frac{ \epsilon^{ijk} q^i k^j \hat z^k }{q^2} ( \kvec \cdot \hat z )
\left[ c_{\pi_t}^{v_I} - \frac{f}{2} c_{\pi_t v}^{v_I} ( \hat k \cdot \hat z )^2 \right] \\
& \quad \quad \times K_1^{r,t}(\kvec , \hat z)  P_{11} ( k , a )
+ ( \kvec \rightarrow -\kvec ) \Bigg\} \ .
\end{split}
\end{align}
Since both $\epsilon^{ijk} q^i k^j \hat z^k$ and $\kvec \cdot \hat z$ change sign under $\kvec \rightarrow -\kvec$, the two contributions add, giving
\begin{align}
\begin{split}
B_{t,-,v_I}^{r} ( \qvec , \kvec - \qvec / 2 , -\kvec - \qvec / 2 ; \hat z )
\rightarrow {}& -\frac{2 i f}{\kpv} d_{\theta_I} ( a ) t_{\theta_I} ( q , a )
\frac{ \epsilon^{ijk} q^i k^j \hat z^k }{q^2} ( \kvec \cdot \hat z ) \\
& \quad \times \left[ c_{\pi_t}^{v_I} - \frac{f}{2} c_{\pi_t v}^{v_I} ( \hat k \cdot \hat z )^2 \right] \\
& \quad \times K_1^{r,t}(\qvec , \hat z) K_1^{r,t}(\kvec , \hat z)  P_{11} ( q , a ) P_{11} ( k , a ) \ ,
\end{split}
\end{align}
which is enhanced by $ \sim t_{\theta_I} ( q , a ) / q$.\footnote{For CDM and baryons with adiabatic initial conditions, the enhancement is eventually cut off in the strict soft limit $q \rightarrow 0$.  Indeed, on sufficiently large scales, the two species share the same leading velocity perturbation, so that $v_\sigma^i ( \qvec , a ) = i q^i [ A(a) + q^2 B_\sigma(a) + \dots ] \zeta ( \qvec )$ for $\sigma \in \{c,b\}$, where $A(a)$ is independent of the species.  Thus, $v_I^i ( \qvec , a ) \propto i q^i q^2 \zeta ( \qvec )$ in the soft limit \cite{Ma:1995ey, Weinberg:2003sw}.  Numerically, using the CLASS transfer functions including reionization, we find that $t_{\theta_I}(q,a)/q$ reaches its maximum at $q \sim 10^{-3} \unitsk$ for the redshifts considered in this work, well below typical minimum wavenumbers $\sim 0.01 \unitsk$ used in clustering analyses.}  Thus, this template scales like $\sim \mathcal{O}(k^2 / ( q \kpv))$ in the squeezed limit, and thus can have its signal boosted there.
 Note that this enhancement does \emph{not} occur for the terms \eqn{bisppvkerneliso2} built without the bare $v^i_I$. 

It is interesting to compare this with the parity-preserving case.  For example, consider the contribution to the bias expansion $\delta_t \supset c_{v_I\delta} v_I^i \partial_i \delta_A / ( a H f )$.  In this case, keeping again only the terms enhanced by $k/q$, we have
\begin{align}
\begin{split}
B_{t,+,v_I}^{r} ( \qvec , \kvec - \qvec / 2 , -\kvec - \qvec / 2 ; \hat z )
\rightarrow {}& - c_{v_I\delta} d_{\theta_I} ( a ) t_{\theta_I} ( q , a )
K_1^{r,t}(\qvec , \hat z)  P_{11} ( q , a ) \\
& \quad \times \Bigg\{ \frac{ \qvec \cdot \kvec }{q^2}
K_1^{r,t}(\kvec , \hat z) P_{11} ( k , a )
+ ( \kvec \rightarrow -\kvec ) \Bigg\} = 0 \ .
\end{split}
\end{align}
As discussed in \cite{Crisostomi:2019vhj,Lewandowski:2019txi}, this cancellation follows simply from translation invariance and the symmetry of the bispectrum under exchange of the two short modes, independently of whether the standard consistency relations are satisfied.  In fact, an enhanced squeezed limit of this kind can survive in the parity-preserving case if the two short modes correspond to different tracers \cite{Peloso:2013spa,Creminelli:2013nua,Crisostomi:2019vhj}.

In our case, the combination of parity violation, multiple fluids, and the preferred direction $\hat z$ in redshift space allows us to construct a contribution which is linear in the long relative velocity and symmetric under exchange of the two short modes.  Thus, the enhancement survives even for a single tracer.  We also note that this enhancement is consistent with the equivalence principle.  While a common long-wavelength velocity can be removed by a time-dependent spatial translation, leading to the usual large-scale structure consistency relations \cite{Creminelli:2013mca,Creminelli:2013poa}, the relative velocity $v_I^i$ is invariant under such a transformation.  Consequently, the response to a long relative velocity is physical, and its amplitude is not fixed, but rather depends on the EFT coefficients, such as $c_{\pi_t}^{v_I}$ and $c_{\pi_t v}^{v_I}$.

%
%
\subsection{Trispectrum in real space} \label{isotrispsec}

We now consider the same possibilities for the trispectrum in real space.  As in the case of the bispectrum, we will give some examples of the types of contributions that can arise, without attempting to construct a complete basis.

First, consider the case where parity violation enters only through the effective force $\gamma^i$ in \eqn{eomvel2}.  As discussed above, this force transfers momentum between the two species while conserving the total momentum, so that it does not directly source the adiabatic momentum density.  However, it can still generate parity-violating contributions to the relative velocity, which can subsequently enter the tracer bias expansion.  For example, consider the same contribution to the relative velocity that we considered for the bispectrum, \eqn{visotrisp}.  In the presence of two fluids, the bias expansion can contain the term
\be
\delta_t \supset c_{v_I\delta} \frac{v_I^i}{v_{\rm NL}} \frac{\partial_i \delta_A}{\knl} = \frac{c_{v_I\delta}}{a H f} v_I^i \partial_i \delta_A \ ,
\ee
which, using \eqn{visotrisp}, gives
\be \label{isogammabias}
\delta_{t,-}^{(3)} \supset \frac{c_{v_I\delta} c_\gamma}{\kpv \knl^2} \epsilon^{ijk} \partial_i \delta_A^{(1)} r^{jl}_{A,(1)} \partial^2 r^{kl}_{A,(1)} \ .
\ee
Thus, even if parity is preserved in the purely adiabatic dynamics and in the bias expansion itself, we can generate a parity-violating contribution to the trispectrum involving only adiabatic linear fields.  This contribution has the same derivative suppression as \eqn{poadia} and is degenerate with a contribution that could have been included directly in the purely adiabatic bias expansion.

Similarly, we could have a third-order contribution to the effective force of the form
\be
\gamma^i \propto \frac{\bar \rho (a H)^2 f}{\kpv \knl^2} \epsilon^{ljk} r_A^{li} r_A^{jm} \partial^2 r_A^{km} \ .
\ee
Taking the divergence, we have
\be 
\partial_i \left( \epsilon^{ljk} r_A^{li} r_A^{jm} \partial^2 r_A^{km} \right)
= \epsilon^{ljk} \left( \partial_l \delta_A \, r_A^{jm} \partial^2 r_A^{km}
+ r_A^{li} \partial_i r_A^{jm} \partial^2 r_A^{km} \right) \ ,
\ee
where we used the fact that $r_A^{ij} = \partial_i \partial_j \delta_A / \partial^2$.  Through the equations of motion, this generates contributions to $\delta_I$ of precisely the same form as the operators in \eqn{isogammabias} and \eqn{poadia}, respectively.  These contributions can then enter the tracer overdensity through the linear relative-density bias $\delta_t \supset b_{\delta_I} \delta_I$.  Again, these effects are degenerate with contributions from the purely adiabatic bias expansion.

Next, we consider the possibility that the linear relative velocity itself appears in parity-violating bias terms.  Unlike the adiabatic velocity, the relative velocity can appear without a spatial derivative, so we can have, for example,
\begin{align}
\begin{split} \label{tisovibias}
\delta_{t,-,1} & = \frac{c^I_1}{\kpv \knl} \epsilon^{ijk} \frac{v_I^i}{v_{\rm NL}} r_A^{jl} \partial^2 r_A^{lk}
= \frac{c^I_1}{a H f \kpv} \epsilon^{ijk} v_I^i r_A^{jl} \partial^2 r_A^{lk} \ , \\
\delta_{t,-,2} & = c^I_2 \frac{\knl}{\kpv} \epsilon^{ijk} \frac{v_I^i}{v_{\rm NL}} p_I^{jm} r_A^{mk}
= \frac{c^I_2 \knl^2}{a H f \kpv} \epsilon^{ijk} v_I^i p_I^{jm} r_A^{mk} \ .
\end{split}
\end{align}
The first term involves one isocurvature mode, while the second involves two.  Notice that the second term does not require any additional spatial derivatives, so that its coefficient is dimensionless.  In this case, we have assumed that the strength of parity violation is controlled by the dimensionless ratio $\knl/\kpv$, consistent with the power counting adopted in \eqn{rssisocts}.  Without further assumptions about the microphysics responsible for parity violation, however, this scaling is of course not unique.

Using \eqn{littlettfs}, these contribute respectively
\begin{align}
\begin{split} \label{tisovishapes}
T_{t,-,I,1} & \supset \frac{24 i d_{\theta_I}(a) c^I_1 b_1^3}{\kpv}
\operatorname*{sym}_{\{\kvec_1,\dots,\kvec_4\}}
\epsilon^{ijk} k_1^i k_2^j k_3^k \, \frac{\kvec_2 \cdot \kvec_3}{k_1^2 k_2^2} \, t_{\theta_I}(k_1,a)   P_{11}(k_1,a) P_{11}(k_2,a) P_{11}(k_3,a) \ , \\
T_{t,-,I,2} & \supset \frac{-24 i \knl^2 d_{\theta_I}(a)^2 c^I_2 b_1^3}{\kpv}
\operatorname*{sym}_{\{\kvec_1,\dots,\kvec_4\}}
\epsilon^{ijk} k_1^i k_2^j k_3^k \, \frac{\kvec_2 \cdot \kvec_3}{k_1^2 k_2^2 k_3^2} \\
& \hspace{2in} \times t_{\theta_I}(k_1,a) t_{\theta_I}(k_2,a) P_{11}(k_1,a) P_{11}(k_2,a) P_{11}(k_3,a) \ .
\end{split}
\end{align}
The first of these terms is non-zero even if $t_{\theta_I}$ is independent of $k$.  The second, however, vanishes in this limit, as can be seen by exchanging $\kvec_2 \leftrightarrow \kvec_3$ in \eqn{tisovishapes}.  This is also clear directly from \eqn{tisovibias}, since in this limit $p_{I,(1)}^{ij}$ is proportional to $r_{A,(1)}^{ij}$, so that the contraction with $\epsilon^{ijk}$ vanishes.

Terms with an explicit $v^i_I$ can also give rise to new {local semi-stochastic} terms.  For example, similar to the first term in \eqn{tisovibias}, we can have
\be
\delta_t \supset \frac{c_{T,v_I}^{\rm ss,2}}{\kpv \knl} \epsilon^{ijk} \frac{v_I^i}{v_{\rm NL}} r_A^{jl} \partial_k \partial_l X \ ,
\ee
where $X$ is a stochastic scalar with correlation \eqn{stochx}.  This gives the semi-stochastic contribution
\begin{align}
\begin{split}
T_{t,-,v_I}^{\rm ss,2} \supset {}& \frac{24 i b_1^2 c_{T,v_I}^{\rm ss,2} d_{\theta_I}(a)}{\kpv \bar n_t}
\operatorname*{sym}_{\{\kvec_1 , \dots , \kvec_4\}} \epsilon^{ijk} k_1^i k_2^j k_3^k  \frac{\kvec_2 \cdot \kvec_3}{k_1^2 k_2^2} t_{\theta_I}(k_1,a) P_{11}(k_1,a) P_{11}(k_2,a) \ ,
\end{split}
\end{align}
which we can estimate as
\be
T_{t,-,v_I}^{\rm ss,2}(k,a) \sim \frac{1}{\bar n_t b_1^2 P_{11}(k,a)} \frac{k}{\kpv} c_{T,v_I}^{\rm ss,2} d_{\theta_I}(a) t_{\theta_I}(k,a) T_{t,+}^{\rm tree}(k,a) \ .
\ee
Thus, as in the case of the bispectrum, this contribution is suppressed by two fewer spatial derivatives than its purely adiabatic counterpart \eqn{tminass2est}, and is enhanced in the squeezed limit.

Finally, we consider contributions that do not involve the bare relative velocity.  As in the case of the bispectrum, the presence of two non-identical fields allows us to construct operators that would otherwise vanish in the purely adiabatic case.  We can also have contributions obtained by simply replacing an adiabatic field by an isocurvature field in a non-vanishing purely adiabatic operator.  Examples of these two possibilities are
\begin{align}
\begin{split} \label{tisobias}
\delta_{t,-,3} & = \frac{c^I_3}{\kpv \knl^2} \epsilon^{ijk} \partial_i \delta_I r_A^{jm} \partial^2 r_A^{mk} \ , \\
\delta_{t,-,4} & = \frac{c^I_4}{\kpv} \epsilon^{ijk} p_I^{im} r_A^{jm} \partial_k \delta_A \ .
\end{split}
\end{align}
The first term would be non-zero if we replaced $\delta_I$ with $\delta_A$, while the second would vanish identically if we replaced $p_{I,(1)}^{ij}$ with $p_{A,(1)}^{ij}$, since $p_{A,(1)}^{ij} = r_{A,(1)}^{ij}$.  In particular, the second term is suppressed by two fewer spatial derivatives than the purely adiabatic contribution \eqn{poadia}.

These contribute respectively
\begin{align}
\begin{split} \label{tisoshapes}
T_{t,-,I,3} & \supset \frac{24 i c^I_3 b_1^3}{\kpv \knl^2}
\operatorname*{sym}_{\{\kvec_1,\dots,\kvec_4\}}
\epsilon^{ijk} k_1^i k_2^j k_3^k \, \frac{\kvec_2 \cdot \kvec_3}{k_2^2} \, t_{\delta_I}(k_1,a)  P_{11}(k_1,a) P_{11}(k_2,a) P_{11}(k_3,a) \ , \\
T_{t,-,I,4} & \supset -\frac{24 i d_{\theta_I}(a) c^I_4 b_1^3}{\kpv}
\operatorname*{sym}_{\{\kvec_1,\dots,\kvec_4\}}
\epsilon^{ijk} k_1^i k_2^j k_3^k \, \frac{\kvec_1 \cdot \kvec_2}{k_1^2 k_2^2} \, t_{\theta_I}(k_1,a) P_{11}(k_1,a) P_{11}(k_2,a) P_{11}(k_3,a) \ .
\end{split}
\end{align}
As expected, the first contribution is non-zero even if $t_{\delta_I}$ is independent of $k$, in which case it is degenerate with a purely adiabatic contribution.  The second contribution vanishes if $t_{\theta_I}$ is independent of $k$, as can be seen by exchanging $\kvec_1 \leftrightarrow \kvec_2$ in \eqn{tisoshapes}.

Putting everything together, we can roughly estimate the sizes of the above contributions as
\begin{align}
\begin{split} \label{finalisoscalings}
T_{t,-,I,1}(k,a) & \sim \frac{c^I_1}{b_1} \frac{k}{\kpv} d_{\theta_I}(a) t_{\theta_I}(k,a) T_{t,+}^{\rm tree}(k,a) \ , \\
T_{t,-,I,2}(k,a) & \sim \frac{c^I_2}{b_1} \frac{\knl^2}{k \kpv} d_{\theta_I}(a)^2 t_{\theta_I}(k,a) \frac{\partial t_{\theta_I}(k,a)}{\partial \log k} T_{t,+}^{\rm tree}(k,a) \ , \\
T_{t,-,I,3}(k,a) & \sim \frac{c^I_3}{b_1} \frac{k^3}{\kpv \knl^2} t_{\delta_I}(k,a) T_{t,+}^{\rm tree}(k,a) \ , \\
T_{t,-,I,4}(k,a) & \sim \frac{c^I_4}{b_1} \frac{k}{\kpv} d_{\theta_I}(a) \frac{\partial t_{\theta_I}(k,a)}{\partial \log k} T_{t,+}^{\rm tree}(k,a) \ , \\
T_{t,-,v_I}^{\rm ss,2}(k,a) & \sim \frac{c_{T,v_I}^{\rm ss,2}}{\bar n_t b_1^2 P_{11}(k,a)} \frac{k}{\kpv} d_{\theta_I}(a) t_{\theta_I}(k,a) T_{t,+}^{\rm tree}(k,a) \ .
\end{split}
\end{align}
As in the case of the bispectrum, we have estimated differences of transfer functions evaluated at different wavenumbers by their logarithmic derivatives, assuming order-one ratios of the relevant wavenumbers.

For the baryon-CDM two-fluid system, $t_{\theta_I} \ll t_{\delta_I}$ at late times, since $t_{\delta_I}$ receives a contribution from the constant isocurvature mode while $t_{\theta_I}$ is proportional to the decaying isocurvature mode.  However, the contributions involving $t_{\theta_I}$ can be enhanced with respect to the third contribution in \eqn{finalisoscalings} by the fact that they involve fewer spatial derivatives.  In particular, the second contribution is quite interesting in this respect, since it is enhanced by $\knl/k$, although it involves two powers of the relative-velocity transfer function.  The relative importance of these contributions can be quite different for other two-fluid systems, depending on the evolution of their isocurvature modes.

As in the case of the bispectrum, the contributions involving the bare relative velocity have an enhanced squeezed limit.  To see this, consider the configuration $\{ \qvec , \kvec_1 - \qvec / 3 , \kvec_2 - \qvec / 3 , \kvec_3 - \qvec / 3 \}$, with $\kvec_1 + \kvec_2 + \kvec_3 = 0$ and $q \ll k_1 , k_2 , k_3$.  Keeping only the terms enhanced by $k/q$, we have from \eqn{tisovishapes}
\begin{align}
\begin{split}
&T_{t,-,I,1} ( \qvec , \kvec_1 - \qvec / 3 , \kvec_2 - \qvec / 3 , \kvec_3 - \qvec / 3 )  \rightarrow \frac{i d_{\theta_I} ( a ) c^I_1 b_1^3}{\kpv}
\frac{\epsilon^{ijk} q^i k_1^j k_2^k}{q^2} t_{\theta_I} ( q , a ) P_{11} ( q , a ) \\
& \hspace{2in} \times \left[ ( \kvec_1 \cdot \kvec_2 )
\left( \frac{1}{k_1^2} - \frac{1}{k_2^2} \right)
P_{11} ( k_1 , a ) P_{11} ( k_2 , a ) + \text{2 cyc.} \right] \ ,
\end{split}
\end{align}
and
\begin{align}
\begin{split}
&T_{t,-,I,2} ( \qvec , \kvec_1 - \qvec / 3 , \kvec_2 - \qvec / 3 , \kvec_3 - \qvec / 3 ) \rightarrow - \frac{i \knl^2 d_{\theta_I} ( a )^2 c^I_2 b_1^3}{\kpv}
\frac{\epsilon^{ijk} q^i k_1^j k_2^k}{q^2} t_{\theta_I} ( q , a ) P_{11} ( q , a ) \\
& \hspace{1.7in} \times \Bigg[ \frac{\kvec_1 \cdot \kvec_2}{k_1^2 k_2^2}
\Big[ t_{\theta_I} ( k_1 , a ) - t_{\theta_I} ( k_2 , a ) \Big]
P_{11} ( k_1 , a ) P_{11} ( k_2 , a ) + \text{2 cyc.} \Bigg] \ ,
\end{split}
\end{align}
where the cyclic permutations are over $\{ \kvec_1 , \kvec_2 , \kvec_3 \}$, and we have used that $\epsilon^{ijk} q^i k_1^j k_2^k = \epsilon^{ijk} q^i k_2^j k_3^k = \epsilon^{ijk} q^i k_3^j k_1^k$.  Both contributions are generically non-zero, and are enhanced by a factor of $k/q$ compared with the derivative scalings in \eqn{finalisoscalings}.  Again, this enhancement does not occur for the contributions in \eqn{tisoshapes} which do not involve the bare relative velocity.

In contrast to the bispectrum, in the squeezed limit of the trispectrum, the three short modes provide two independent wave vectors, so that we can form a non-zero contraction $\epsilon^{ijk} v_{I,L}^i k_1^j k_2^k$ even in real space, where $v_{I,L}^i$ is the long-wavelength relative velocity.  Furthermore, while this contraction is antisymmetric under exchange of any two of the three short modes, the quantities in square brackets in the above two equations are also antisymmetric under these exchanges, so that the full contributions are symmetric, as required.

%
\subsection{Enhanced relative velocities}

\begin{figure}[t!]
  \centering
  \includegraphics[width=0.75\textwidth]{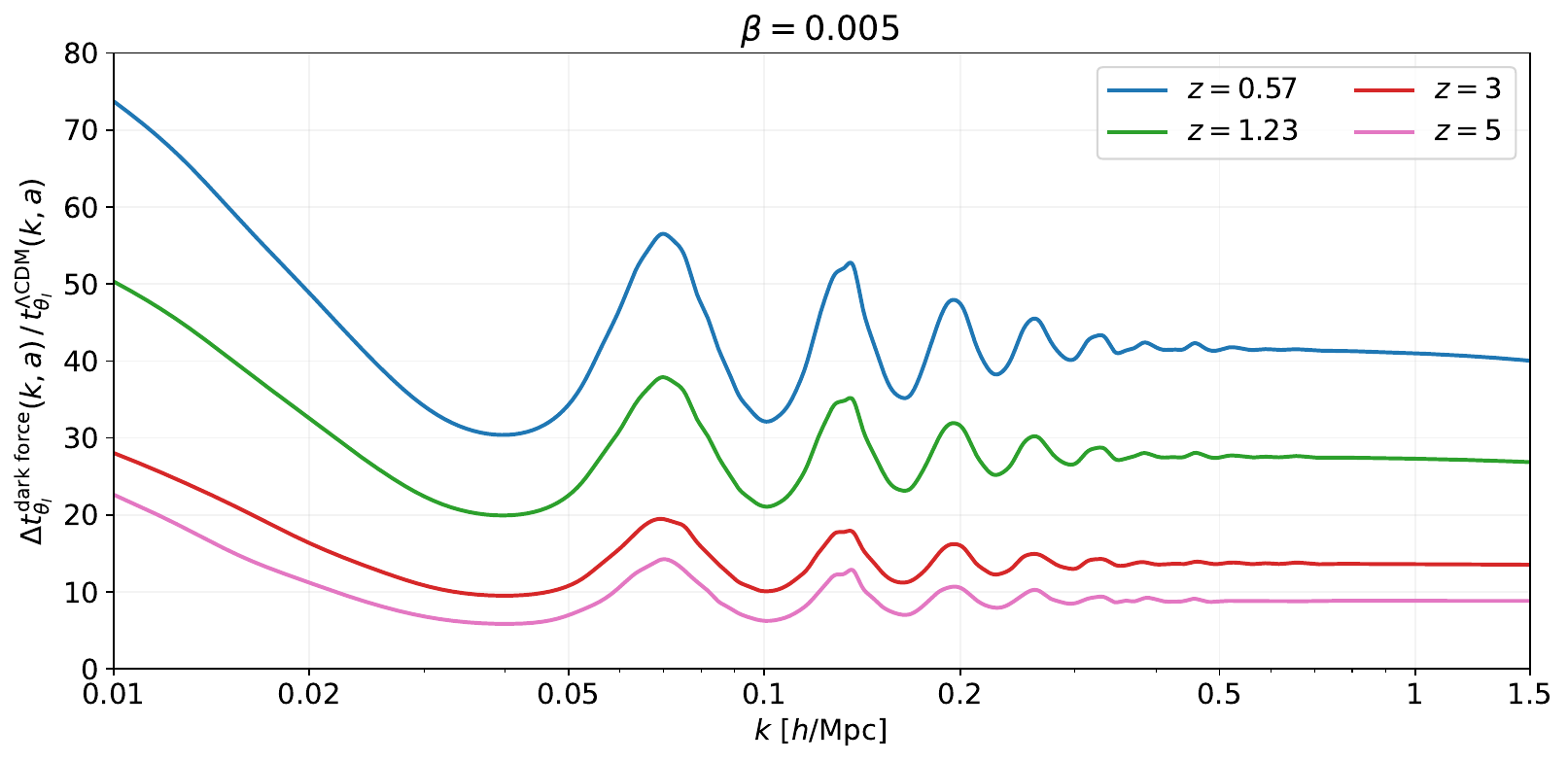}
  \caption{Ratio of the additional contribution to the relative-velocity transfer function from a long-range dark force $t_{\theta_I}^{\rm dark\, force}$, approximately given by \eqn{tdarkforce}, to the standard $\Lambda$CDM contribution $t_{\theta_I}^{\Lambda\rm CDM}$, for $\beta = 0.005$ and $f_\chi \simeq 0.84$.  The enhancement is particularly large at low redshifts, since the standard relative velocity is a decaying mode, while the relative velocity sourced by the dark force grows with the adiabatic velocity during matter domination.}
  \label{darkforcefig}
\end{figure}

So far, we have considered the relative velocity between CDM and baryons generated by their different evolution before recombination.  However, the relative velocity can also be generated dynamically at late times if the two species experience different forces.  An interesting example of this is provided by models with a long-range force acting only on dark matter \cite{Bottaro:2023wkd, Bottaro:2024pcb, Clini:2026kdj}.  In this case, even starting with purely adiabatic initial conditions, a relative velocity is generated by the different accelerations of dark matter and baryons.

For example, in the model considered in \cite{Bottaro:2023wkd}, in matter domination and on sub-horizon scales, the additional relative perturbations generated by the dark force are given, to leading order in the strength of the interaction, by
\be
\delta_I^{(1)} \simeq - \frac{\partial_i v_I^{i,(1)}}{a H} \simeq \frac{5}{3} \beta f_\chi \delta_A^{(1)} \ ,
\ee
where $\beta$ is the strength of the dark force relative to gravity and $f_\chi$ is the fraction of the total matter density participating in the interaction.  Thus, in the notation of \eqn{littlettfs}, taking $d_{\theta_I}(a) = 1$ and $f(a) \simeq 1$, this gives an additional contribution
\be \label{tdarkforce}
t_{\theta_I}^{\rm dark\, force} ( k , a ) \approx \frac{5}{3} \beta f_\chi \simeq 7 \times 10^{-3} \left( \frac{\beta}{0.005} \right) \left( \frac{f_\chi}{0.84} \right) \ ,
\ee
where we have taken a representative value of $\beta$ motivated by the recent analysis of \cite{Clini:2026kdj}.  Interestingly, in this case the relative velocity grows with the adiabatic velocity during matter domination, so that the ratio of the two is approximately constant in time, as opposed to decaying in the standard baryon case.  As can be seen in \figref{darkforcefig}, this dark-force transfer function can be a factor of $\sim \mathcal{O}(10-40)$ larger than the standard baryon transfer function for the scales and redshifts of interest in this work.

The expressions derived in \secref{isobispsec} and \secref{isotrispsec} can readily be applied to this situation by using the appropriate transfer functions in \eqn{littlettfs}.  In particular, as we have seen above, both the bispectrum contributions in \eqn{bisppvkerneliso} and the trispectrum contribution $T_{t,-,I,1}$ in \eqn{tisovishapes} are non-zero even for a scale-independent $t_{\theta_I}$.  Thus, in the presence of such an interaction, the parity-violating signals involving the relative velocity could be considerably larger than for the standard baryon case.  It is important to note that the parity-violation mechanism need not be connected to the mechanism generating the dark force (although that is certainly an intriguing possibility), we simply use the enhanced relative velocity in the parity-violating interactions.

%
\section{Non-locally-contributing terms} \label{nlcsec}

Starting from the redshift-space map \eqn{rssexpform}, we can find some of the leading parity-violating non-locally-contributing counterterms in redshift space.  In this section, we simply point out how these terms can arise, but we do not give a full basis.  {As discussed below \eqn{rsscts}, these terms arise from inserting the dark-matter solutions into the tracer bias expansion and the redshift-space map.  In particular, at leading order in the derivative expansion, the non-locally-contributing terms containing an inverse Laplacian acting on the total momentum are completely fixed by the dark-matter velocity solution.}  Now, using the equations of motion for the momentum density $\pi^i$ in \cite{DAmico:2022ukl}, we have that the scalar and vector parts of $\pi^i$ that are sourced by $\tau^{ij}$, which we call $\pi_{S,\tau}$ and $\pi^i_{V,\tau}$ respectively, are given by
\begin{align}
\begin{split}
\pi_{S,\tau} ( \xvec , a ) &= - \int_{a_{\rm in}}^a \frac{da'}{a' H(a')} \, G_S ( a , a' ) \partial_i \partial_j S_\tau^{ij} ( \xvec , a' ) \ , \\
\pi_{V,\tau}^i ( \xvec , a ) &= - \int_{a_{\rm in}}^a \frac{da'}{a' H(a')} \, G_V ( a , a' ) \epsilon^{ijk} \partial_j \partial_l S_\tau^{kl} ( \xvec , a' ) \ ,
\end{split}
\end{align}
where all of the terms in the equations of motion sourced by $\tau^{ij}$ are 
\be
S_\tau^{ij} \equiv \left[ \frac{2 M_{\rm Pl}^2}{a^2} \left( \partial_i \Phi \partial_j \Phi - \frac{1}{2} \delta_K^{ij} ( \partial_l \Phi )^2 \right) + \frac{\pi^i \pi^j}{\rho} \right]_\tau + \tau^{ij} \ ,
\ee
and the subscript $\tau$ denotes contributions sourced by at least one insertion of the stress tensor $\tau^{ij}$ in perturbation theory.  The Green's functions are 
\be
G_S ( a , a' ) \equiv \frac{a'^2 H(a)}{a H(a')} \partial_a G_\delta ( a , a' ) \andd G_V ( a , a' ) = \frac{1}{a'} \left( \frac{a'}{a} \right)^4 \Theta_H ( a - a' ) \ ,
\ee
where $G_\delta$ is the retarded Green's function for $\delta$ which satisfies
\begin{align}
\begin{split}
\left[ a^2 \partial_a^2 + \left( 3 + a \frac{H'(a)}{H(a)} \right) a \partial_a - \frac{3}{2} \Omega_m(a) \right] G_\delta ( a , a' ) &= \delta_D ( a - a' ) \ .
\end{split}
\end{align}
This gives the following solution for $\pi^i_\tau$
\begin{align}
\begin{split} \label{pitauNLC}
\pi_\tau^i ( \xvec , a ) = - \int_{a_{\rm in}}^a \frac{da'}{a' H(a')} \Bigg[ & G_V ( a , a' ) \partial_j S_\tau^{ij} ( \xvec , a' ) \\
& + \left( G_S ( a , a' ) - G_V ( a , a' ) \right) \frac{\partial_i \partial_j \partial_k}{\partial^2} S_\tau^{jk} ( \xvec , a' ) \Bigg] \ .
\end{split}
\end{align}
As discussed in \cite{DAmico:2022ukl}, the second term in \eqn{pitauNLC} is the potentially non-locally-contributing term, and arises because the scalar and vector parts of the momentum density have different Green's functions due to the gravitational interaction of the scalar part.  They arise from the local $\tau^{ij}$, but they contribute to $\pi^i$ non-locally because of the Green's function, which is why \cite{DAmico:2022ukl} called them `non-locally-contributing' terms.  

Now, we would like to relate this to the counterterm velocity $v^i_\tau$.  Using that\footnote{Fields with the subscript $0$ are solutions with $\tau^{ij} = 0$, sometimes called `standard perturbation theory' solutions.} $ v^i_{\rm EFT} \equiv v^i_0 + v^i_\tau  $, $\delta_{\rm EFT} \equiv \delta_0 + \delta_\tau$, and 
\be
\pi^i_0 = \bar \rho ( 1 + \delta_0 ) v^i_0 \andd  \andd \pi^i_{\rm EFT} = \bar \rho ( 1 + \delta_0 + \delta_\tau ) ( v^i_0 + v^i_\tau ) = \pi^i_0 + \pi^i_\tau \ ,
\ee
we have
\be
v^i_\tau = \frac{1}{1 + \delta_0 + \delta_\tau} \left( \frac{\pi^i_\tau}{\bar \rho} - \delta_\tau v^i_0 \right) \ .
\ee
We now consider separately contributions from response terms and stochastic terms.  We find generally the same derivative suppression that we found above, but these indeed do contribute distinct shapes.  A noteworthy point is that, for the response terms considered below, {at leading order in the derivative expansion,} an inverse Laplacian acting on the total momentum $\kvec = \kvec_1 + \kvec_2 + \kvec_3$ can only arise from the parity-violating velocity solution $v^i_{\tau,(3),-}$ entering directly through the exponential in \eqn{rssexpform}.  Indeed, a parity-violating tracer counterterm must contain at least two perturbations, so that at third order it can contain at most a second-order velocity solution, giving an inverse Laplacian acting on a partial sum of momenta.  Thus, a measurement of parity violation with this particular non-local momentum dependence would provide evidence for parity violation in the dark-matter sector itself.

%
\subsection{Non-locally-contributing response terms}

First, we consider the response terms, focusing on the adiabatic modes.  In this case, since $v^i_{\tau,(1),-} = \delta_{\tau,(1),-} = \delta_{\tau,(2),-} = 0$, the parity-violating contributions at second and third order are
\begin{align}
\begin{split}
v^i_{\tau,(2),-} &= \frac{\pi^i_{\tau,(2),-}}{\bar \rho} \andd v^i_{\tau,(3),-} = \frac{1}{\bar \rho} \left( \pi^i_{\tau,(3),-} - \delta_{\rm EFT}^{(1)} \pi^i_{\tau,(2),-} \right) \ .
\end{split}
\end{align}
  Now, at second order in perturbations, we immediately have
\be
\partial_i \partial_j S_{\tau,(2),-}^{ij} = \partial_i \partial_j \tau_{(2),-}^{ij} = 0 \ ,
\ee
since this would have to be a parity-odd scalar constructed from only two linear fields, which is impossible by rotational invariance.  Thus, the second-order parity-violating momentum density and velocity solutions do not contain any non-locally-contributing terms, as we used in \secref{pvbispsec}.

At third order, however, there is no such restriction.  In particular, since $\delta_{\tau,(2),-} = \Phi_{\tau,(2),-} = 0$, we have
\be \label{stau3pv}
S_{\tau,(3),-}^{ij} = \tau_{(3),-}^{ij} + \bar \rho \left( v^i_{{\rm EFT},(1)} v^j_{\tau,(2),-} + v^j_{{\rm EFT},(1)} v^i_{\tau,(2),-} \right) \ .
\ee
For example, consider the following contribution to the third-order stress tensor
\be \label{taunlcpv}
\tau^{ij}_{(3),-} \supset \frac{\bar \rho (a H)^2}{\kpv \knl^2} \frac{c_{\tau,3}(a)}{2} \delta^{(1)} \left( \epsilon^{ikl} r^{km}_{(1)} \partial_l r^{mj}_{(1)} + \epsilon^{jkl} r^{km}_{(1)} \partial_l r^{mi}_{(1)} \right) \ .
\ee
Using \eqn{pitauNLC}, and expanding the exponential in \eqn{rssexpform}, this gives the following non-locally-contributing term
\begin{align}
\begin{split}
[\delta_{r,t,-}^{(3)}]_R & \supset - \frac{\hat z^i \hat z^j}{a H} \partial_i v^j_{\tau,(3),-}  \supset \frac{c_{\rm NLC}(a)}{\kpv \knl^2} \frac{( \hat z \cdot  \partial )^2}{\partial^2} \partial_i \partial_j \left( \epsilon^{ikl} \delta^{(1)} r^{km}_{(1)} \partial_l r^{mj}_{(1)} \right) \ ,
\end{split}
\end{align}
where we have absorbed the time integral over the Green's functions and the time dependence of the linear fields into $c_{\rm NLC}(a)$.  To see explicitly the non-local momentum dependence, the corresponding third-order kernel is
\begin{align}
\begin{split}
K_{t,-}^{r,(3)} ( \kvec_1 , \kvec_2 , \kvec_3 , \hat z ; a ) \supset {}&
- \frac{i c_{\rm NLC}(a)}{\kpv \knl^2} \frac{( \kvec \cdot \hat z )^2}{k^2} \operatorname*{sym}_{\{ \kvec_1 , \kvec_2 , \kvec_3 \}}  \epsilon^{ijk} k_1^i k_2^j k_3^k \frac{( \kvec_1 \cdot \kvec_2 ) ( \kvec \cdot \kvec_2 )}{k_1^2 k_2^2} \ ,
\end{split}
\end{align}
where $\kvec = \kvec_1 + \kvec_2 + \kvec_3$.  In particular, the symmetrization does not produce an overall factor of $k^2$ which would cancel the inverse Laplacian.  Thus, although the stress tensor \eqn{taunlcpv} is explicitly local in space, its contribution to the redshift-space density is non-locally-contributing.  This term contributes to the tree-level trispectrum in redshift space, and is suppressed by three spatial derivatives, similar to the leading parity-violating response terms that we found in \secref{pvbispsec} and \secref{pvsec}.

%
\subsection{Non-locally-contributing stochastic terms}

For the stochastic terms, the situation is somewhat different, since non-locally-contributing terms can arise already at first order in perturbations.  For example, consider the following stochastic contribution to the dark-matter stress tensor
\be
S_{\tau,\epsilon,(1)}^{ij} = \tau_{\epsilon,(1)}^{ij} = \frac{\bar \rho (a H)^2}{\knl^2} c_{\tau,\epsilon}(a) X^{ij} \ ,
\ee
where $X^{ij}$ is a symmetric stochastic tensor.  In this case, using \eqn{pitauNLC} and expanding the exponential in \eqn{rssexpform}, we have
\begin{align}
\begin{split} \label{rssnlcstoch}
[\delta_{r,t,\epsilon}^{(1)}]_R & \supset - \frac{\hat z^i \hat z^j}{a H} \partial_i v^j_{\tau,\epsilon,(1)} \supset \frac{c_{{\rm NLC},\epsilon}(a)}{\knl^2} \hat z^i \hat z^j \frac{\partial_i \partial_j}{\partial^2} \partial_k \partial_l X^{kl} \ ,
\end{split}
\end{align}
where again we have absorbed the time integral into the definition of $c_{{\rm NLC},\epsilon}(a)$.  Notice that \eqn{rssnlcstoch} does not itself violate parity.  However, when correlated with other stochastic fields that enter parity-violating operators, it can give rise to new parity-violating shapes.

For example, consider the following two contributions to the renormalization of the momentum density
\be \label{rssnlcstochcts}
\mathcal{O}^i_{\pi_t,(2),-} \supset \frac{\bar \rho_t a H f}{\kpv} \epsilon^{ijk} \left( \frac{c_1}{\knl^2} \partial_j \partial_l X + c_2 r^{jl}_{(1)} \right) X^{kl} \ ,
\ee
where $X$ is a Gaussian stochastic scalar with correlation \eqn{stochx}, independent of $X^{ij}$, and we take, for simplicity,
\be
\langle X^{ij} ( \kvec_1 ) X^{kl} ( \kvec_2 ) \rangle' = \frac{1}{2 \bar n_t} \left( \delta_K^{ik} \delta_K^{jl} + \delta_K^{il} \delta_K^{jk} \right) + \dots \ .
\ee
The first term in \eqn{rssnlcstochcts}, together with \eqn{rssnlcstoch} and a stochastic contribution $\delta_t \supset X$, gives a purely stochastic contribution to \eqn{rssbstoch} with
\begin{align}
\begin{split}
\beta_t^{\rm stoch} ( \kvec_1 , \kvec_2 , \kvec_3 ; \hat z ) \supset {}&
f c_1 c_{{\rm NLC},\epsilon} \frac{( \kvec_1 \cdot \hat z )^2}{k_1^2} \Big[ ( \kvec_1 \cdot \kvec_2 ) ( \kvec_3 \cdot \hat z )  - ( \kvec_1 \cdot \kvec_3 ) ( \kvec_2 \cdot \hat z ) \Big] + \text{2 cyc.} \ .
\end{split}
\end{align}
Similarly, the second term in \eqn{rssnlcstochcts}, together with \eqn{rssnlcstoch} and a linear long mode, gives a semi-stochastic contribution to \eqn{rssbss} with
\begin{align}
\begin{split}
\bar \beta_t^{\rm ss} ( \kvec_1 , \kvec_2 ; \hat z ) \supset {}&
3 f c_2 c_{{\rm NLC},\epsilon} \Bigg[ \frac{( \kvec_2 \cdot \hat z )^2}{k_2^2} ( \kvec_1 \cdot \kvec_2 ) ( \kvec_3 \cdot \hat z )  - \frac{( \kvec_3 \cdot \hat z )^2}{k_3^2} ( \kvec_1 \cdot \kvec_3 ) ( \kvec_2 \cdot \hat z ) \Bigg] \ ,
\end{split}
\end{align}
where $\kvec_3 = - \kvec_1 - \kvec_2$.  Both of these contributions survive the full symmetrization and are linearly independent of the local shapes in \eqn{rssbstochbasis} and \eqn{rssbssbasis}, respectively, because of the additional inverse powers of momenta coming from \eqn{rssnlcstoch}.  However, they have the same overall derivative suppression as their local counterparts, and thus have the same rough scalings as \eqn{rssbstochscale} and \eqn{rssbssscale}.  We leave a complete classification of the non-locally-contributing stochastic terms to future work.

%
%
%
\section{Sensitivity estimates} \label{resultssec}

In order to get a rough idea of the sensitivity of current and future surveys to late-time parity violation, we now give estimates of the possible sizes of the above parity-violating bias terms, focusing specifically on a BOSS-like galaxy survey at $z_{\rm eff} = 0.57$ \cite{BOSS:2016wmc,Reid:2015gra,BOSS:2016psr,Font-Ribera:2013rwa}, a DESI-like galaxy survey \cite{DESI:2016fyo} at $z_{\rm eff} = 1.23$, and possible neutral hydrogen surveys at $z_{\rm eff} = 3$ and $z_{\rm eff}  = 5$ (see for example \cite{Villaescusa-Navarro:2018vsg, Crichton:2021hlc, Randrianjanahary:2023rgp}).    Here, we treat neutral hydrogen as a biased tracer of the underlying matter distribution (see for example \cite{Castorina:2016bfm, Villaescusa-Navarro:2018vsg, Modi:2019ewx, Obuljen:2022cjo}). {For the stochastic and semi-stochastic signals, we include only the local contributions in our estimates.  We do not include the non-locally-contributing shapes discussed in \secref{nlcsec}, as they give similar results to other shapes that we consider.}  For the bispectrum in redshift space, we consider the response term $B_{t,-}^{r}$ from \eqn{brmtest}, the stochastic term $B_{t,-}^{r,\rm stoch}$ from \eqn{rssbstochscale}, the multi-tracer stochastic term $B_{t_1t_2t_3}^{r,-,\rm stoch}$ from \eqn{multirssbstochscale}, the semi-stochastic term $B_{t,-}^{r,\rm ss}$ from \eqn{rssbssscale}, {and the two relative-velocity contributions $B_{t,-,v_I}^{r}$ from \eqn{brmtestiso} and $B_{t,-,v_I}^{r,\rm ss}$ from \eqn{rssbssscaleiso}}.  For the trispectrum in real space, we consider the all-adiabatic response term $T_{t,-}$ from \eqn{tminaest}, {the two adiabatic semi-stochastic terms $T_{t,-}^{\rm ss,1}$} from \eqn{tminass1est} and $T_{t,-}^{\rm ss,2}$ from \eqn{tminass2est}, {and the two relative-velocity contributions $T_{t,-,I,1}$ and $T_{t,-,v_I}^{\rm ss,2}$ from \eqn{finalisoscalings}}.

In order to make these estimates, we proceed in the following way.  First, we estimate the non-linear scale $\knl(a)$ and the maximum wavenumber $k_{\rm max}^{\ell L}(a)$ that can be used in an $\ell$-loop analysis for each survey (we will consider analyses that include up to one loop, two loops, and three loops\footnote{Although very ambitious, high-loop calculations can be particularly relevant at high redshifts for samples with a large $\bar n_t$, and thus low shot noise.}).  Next, starting from the estimated statistical errors on the power spectrum, we estimate the corresponding errors on the bispectrum and trispectrum (using the approximate perturbative signal-to-noise ratios of the power spectrum to the bispectrum and trispectrum \cite{Spezzati:2025zsb}).  Finally, using the scaling estimates for the parity-violating signals derived above, corrected for their dependence on the momentum configurations, we estimate the value of $\kpv$ for which the cumulative signal-to-noise up to $k_{\rm max}^{\ell L}(a)$ is equal to unity.  Ideally, we would do a full Fisher analysis using the bispectrum and trispectrum multipole estimators and covariances, but since our estimates here are only meant to be rough order-of-magnitude estimates, we leave that exciting prospect to future work.  Here we simply want to check whether or not there is any reasonably possible sensitivity to the signals that we have discussed.  As we will see below, it indeed seems like there is, and so we believe that this motivates a more detailed investigation.

%
\subsection{Survey parameters}
First we estimate $\knl(a)$, which is the scale suppressing the higher-derivative operators.  The leading $\ell$-loop parity-even $N$-point functions $N_{+}^{\ell L}$ roughly scale like \cite{Carrasco:2013sva}
\be \label{lloopest}
N_{+}^{\ell L} (k,a) \sim  N_{+}^{\rm tree} ( k , a ) \left[\left( \frac{k}{\knl(a)}\right)^{3 + n(k)}  \right]^\ell \ ,
\ee
where $\knl(a)$ is calibrated to be $\knl ( a_{\rm BOSS} ) = k_{\rm NL, BOSS} = 0.7 \unitsk$ at $a_{\rm BOSS} = 1/ 1.57$ for BOSS, and at other times is \cite{Braganca:2023pcp}
\be
\int_0^{\knl(a)} dq \, q^2 \, P_{11}(q, a) = \int_{0}^{k_{\rm NL, BOSS}} dq \, q^2 \, P_{11} ( q , a_{\rm BOSS} )  \ , 
\ee
and the slope is 
\be
n(k)  = \frac{d \log P^{\rm smooth}_{11} ( k , a )}{d \log k} \ ,
\ee 
where $P^{\rm smooth}_{11}$ is the smoothed linear power spectrum.  The slope $n(k)$ is approximately given by $n(k) \approx -1.5$ for $k \approx 0.1 \unitsk$, $n(k) \approx -1.8$ for $k\approx 0.2 \unitsk$, and $n(k) \approx -2.1$ for $k \approx 0.5 \unitsk$ in our Universe.

\begin{table}[t!]
  \centering
  \begin{tabular}{cccc}
    \toprule
    $z_{\rm eff}$ &  $b_1$ & $\bar n_t$ $(h^{-1} \text{Mpc})^{-3}$ & $V_{\rm eff}$ $(h^{-1} \text{Mpc})^3$ \\
    \midrule
    0.57 & 2 & $ 2.1 \times 10^{-4}$ & $3.3 \times 10^9$ \\
    1.23 & 1.5 & $2.8 \times 10^{-4}$ & $20 \times 10^9$ \\
    3   &   2.56       & 0.026 & $61\times 10^9$ \\
    5     &   3.18   & 0.143 & $50\times 10^9$ \\
    \bottomrule
  \end{tabular}
    \caption{Parameters used for covariance estimates.  Parameters for BOSS at $z_{\rm eff} = 0.57$ and a DESI-like galaxy survey at $z_{\rm eff} = 1.23$ are computed by summing the inverse power-spectrum monopole covariances computed from Tab. 5 and Tab. 6, respectively, of \cite{Braganca:2023pcp}, and approximating those results as single covariances at $z_{\rm eff}$ (BOSS specifications come from \cite{BOSS:2016wmc,Reid:2015gra,BOSS:2016psr,Font-Ribera:2013rwa} and DESI specifications come from \cite{DESI:2016fyo}).  Redshifts used for BOSS are $z = 0.55, 0.65, 0.75$, while for DESI they are the bins from $z = 1.15$ to $z = 1.65$.  For neutral hydrogen, we interpret $\bar n_t$ as an effective number density given by the inverse of the shot noise, $\bar n_t = 1 / P_{\rm HI}^{\rm SN}$ \cite{Castorina:2016bfm}.  The values of $b_1$ and $P_{\rm HI}^{\rm SN}$ at $z_{\rm eff} = 3$ and $z_{\rm eff} = 5$ are taken from Tab. 5 of \cite{Villaescusa-Navarro:2018vsg}, while the volumes are computed from \eqn{veff} with $f_{\rm sky} = 0.36$ \cite{Randrianjanahary:2023rgp}..}   \label{paramstab}
\end{table}

Below we will consider our signals at multiple redshifts.  In order to estimate the maximum wavenumbers that we can include in a realistic analysis, we compare the mistake that we make by not including the next loop order to the cosmic variance.  For estimation purposes, we do this for the power spectrum, and we assume that the maximum wavenumber at a given loop order is the same for the power spectrum, bispectrum, and trispectrum.  From the Gaussian covariance for the power-spectrum, we have the cosmic variance squared given by (averaging over the angular dependence and ignoring shot noise \cite{Braganca:2023pcp})
\be \label{cosvareq}
\left( \frac{\delta P(k,a)}{P^{\rm tree} ( k,a) } \right)^2
=
\frac{4 \pi^2}{k^2 V_{\rm eff} \delta k}
\left[
\int_{-1}^{1} \frac{d\mu}{2}
\left[1+\frac{f(a)}{b_1}\mu^2\right]^{-4}
\right]^{-1}
\ , 
\ee
where $P^{\rm tree} ( k , a ) = b_1^2 P_{11} ( k , a )$, $\delta k$ is the bin size (we take $\delta k = 0.01 \unitsk$ throughout), and $f(a) \equiv a D' ( a ) /D(a)$ is the logarithmic growth rate.   The effective volume between $z_1$ and $z_2$ can be computed from 
\be \label{veff}
V_{\rm eff} (z_1 , z_2) = f_{\rm sky} \frac{4 \pi}{3} \left( \chi ( z_2)^3 - \chi ( z_1)^3 \right) \ ,
\ee
where $\chi(z)$ is the comoving radial distance in units of $h^{-1}$ Mpc
\be
\chi(z) \equiv \int_0^z dz' \frac{c}{H(z') / h} \ . 
\ee
We have used $f_{\rm sky} = 0.36 = 15,000 \text{ deg}^2 / 41,253 \text{ deg}^2$ from Tab. 1 of \cite{Randrianjanahary:2023rgp} for HIRAX \cite{Crichton:2021hlc} for the neutral hydrogen surveys at $z_{\rm eff} = 3$ and $z_{\rm eff} = 5$, and $\Delta z = 1$ centered on $z_{\rm eff}$.  Other relevant parameters are shown in \tabref{paramstab}.

We can estimate the maximum wavenumbers up to which the EFT can be used at one, two, and three loops, $k_{\rm max}^{1L}$, $k_{\rm max}^{2L}$, and $k_{\rm max}^{3L}$ respectively, as a function of redshift in the following way.  Assuming that at a given loop order, the EFT can be used up to roughly the same wavenumber in all $N$-point functions (this is true for the one-loop power spectrum and bispectrum \cite{DAmico:2022gki, DAmico:2022osl}, for example), we can estimate the $k_{\rm max}$ of the bispectrum and trispectrum by estimating it for the power spectrum.  For the power spectrum, we can find the $\ell$-loop $k_{\rm max}^{\ell L}$ by estimating when the $(\ell + 1)$-loop would contribute the same cumulative squared signal-to-noise as the omitted two-loop contribution in BOSS up to $k_{\rm max,BOSS}^{1L} = 0.22 \unitsk$ (which we use as our benchmark for the allowed theoretical uncertainty), i.e. \cite{Braganca:2023pcp} 
\be \label{kmaxest}
\sum_{k = k_{\rm min}}^{k_{\rm max}^{\ell L}(a)}
\frac{\left(P^{(\ell+1)L}(k,a) / P^{\rm tree}(k,a)\right)^2}
{\left(\delta P(k,a) / P^{\rm tree}(k,a)\right)^2}
=
\sum_{k = k_{\rm min}}^{k_{\rm max,BOSS}^{1L}}
\frac{\left(P^{2L}(k,a_{\rm BOSS}) / P^{\rm tree}(k,a_{\rm BOSS})\right)^2}
{\left(\delta P(k,a_{\rm BOSS}) / P^{\rm tree}(k,a_{\rm BOSS})\right)^2 |_{\rm BOSS}}
\ ,
\ee
where $(\delta P / P^{\rm tree})^2 |_{\rm BOSS}$ is given by \eqn{cosvareq} with $b_1 = 2$, $V_{\rm eff} = 3.3 \times 10^9 ( h^{-1} \text{Mpc})^3$, and $f(a_{\rm BOSS}) = 0.77$,  $k_{\rm min} = 0.01 \unitsk$, and as in \eqn{lloopest}, 
\be 
\frac{P^{\ell L}(k,a)}{P^{\rm tree} ( k , a ) } \approx \left[ \left( \frac{k}{\knl(a)}\right)^{3 + n(k)}  \right]^\ell \ . 
\ee
We find the $k_{\rm max}^{1L}$, $k_{\rm max}^{2L}$, and $k_{\rm max}^{3L}$ values given in \tabref{kmaxtab}, using continuum integrals to evaluate \eqn{kmaxest}.  

\begin{table}[t!]
  \centering
  \begin{tabular}{ccccc}
    \toprule
    $z$ & $\knl(z)$ & $k_{\rm max}^{1L}(z)$
        & $k_{\rm max}^{2L}(z)$ & $k_{\rm max}^{3L}(z)$ \\
    \midrule
0.57 & 0.700  & 0.220 & 0.278 & 0.323 \\
1.23 & 1.286  & 0.248 & 0.334 & 0.407 \\
3    & 5.513  & 0.392 & 0.587 & 0.775 \\
5    & 22.647 & 0.645 & 1.039 & 1.459 \\
    \bottomrule
  \end{tabular}
  \caption{Nonlinear scales and estimated one-, two-, and three-loop
  $k_{\rm max}$ values using \eqn{kmaxest}, neglecting shot noise.
  All wavenumbers are in $\unitsk$.
  The $z=0.57$ row corresponds to the BOSS calibration.}
  \label{kmaxtab}
\end{table}

%
\subsection{Estimates of $\kpv$ sensitivity} \label{estimatessec}

We can now give a rough estimate of the sensitivity to the parity-violating signals that we have discussed.  As mentioned above, ideally one could do a full Fisher forecast using the covariance for the bispectrum quadrupole and the trispectrum monopole (we leave this exciting direction for future work).  However, we can get a very rough estimate using just the power-spectrum covariance by rescaling by the approximate ratio of the signal-to-noise in the bispectrum and trispectrum with respect to the power spectrum.  Schematically, our estimates for $\kpv$ will take the form of \eqn{kpvreacheq}, where $\mathcal{T}^{(1)}_i$ is the theoretical bispectrum or trispectrum parity-violating template, and $\sigma_i^2$ is the variance (rescaled to have the same signal-to-noise as the bispectrum or trispectrum).

More specifically, in \appref{bisptrispest}, as a proxy for the sensitivity of measurements to late-time parity-violating physics, we estimate $k_{\rm PV}^{S/N=1}$, the value of $\kpv$ for which the expected cumulative signal-to-noise of a parity-violating template equals unity.  In order to make these estimates, we first write the signal-to-noise of the bispectrum and trispectrum as a sum over the length of the longest side, with summations over the other sides included in the summand (see \eqn{longestside}).  In this way, these sums are put into a form similar to the power spectrum, with an effective covariance for the sum over the longest side where the contribution from a given $k$ represents the combined information from all triangles or tetrahedra configurations whose largest side lies in that bin.   We then use that the signal-to-noise of higher $N$-point functions is expected to be suppressed with respect to that of the power spectrum by factors of the variance of $\delta ( \xvec)$, $\Delta^2$ in \eqn{delta2} \cite{Spezzati:2025zsb}.  In order to roughly account for the different information content of the observables, we replace the effective covariance of the bispectrum and trispectrum with the appropriately rescaled power-spectrum covariance.  While this approach approximately preserves the total amount of signal-to-noise, an important drawback is that we do not necessarily capture the specific configuration dependence of the information in the covariance.  

 Our theoretical signals are based on the various scaling estimates (that only depend on one scale $k$), such as \eqn{brmtest}.  However, since these simple scalings do not take into account that the signal might be enhanced or suppressed in certain configurations (for example, the terms with a bare $v^i_I$ are enhanced in the squeezed limit, many templates are zero on equilateral configurations, etc.), we rescale them by a factor that compares the sum over bins of the actual template squared, such as \eqn{bpvshapeexp}, to the sum over bins of the squared leading tree-level contribution.  This is done explicitly in \appref{bisptrispest}.  
 
 \begin{table}[t!]
  \centering
  \resizebox{\textwidth}{!}{%
  \begin{tabular}{c|ccc|ccc|ccc|ccc}
    \toprule
    $z_{\rm eff}:$ & \multicolumn{3}{c|}{$0.57$} & \multicolumn{3}{c|}{$1.23$} & \multicolumn{3}{c|}{$3$} & \multicolumn{3}{c}{$5$} \\
    & $1L$ & $2L$ & $3L$ & $1L$ & $2L$ & $3L$ & $1L$ & $2L$ & $3L$ & $1L$ & $2L$ & $3L$ \\
    \midrule
    $B_{t,-}^{r}$
    & 0.011 & 0.024 & 0.042 & 0.0055 & 0.014 & 0.024 & 0.013 & 0.078 & 0.25 & 0.0044 & 0.035 & 0.13 \\
    $B_{t,-}^{r,\rm stoch}$
    & 0.0025 & 0.014 & 0.063 & 0.0016 & 0.021 & 0.096 & $1\times10^{-6}$ & $7\times10^{-5}$ & 0.0011 & $4\times10^{-8}$ & $6\times10^{-6}$ & 0.00017 \\
    $B_{t_1t_2t_3}^{r,-,\rm stoch}$
    & 0.070 & 0.27 & 0.83 & 0.13 & 0.90 & 2.8 & 0.00068 & 0.016 & 0.15 & 0.00015 & 0.0077 & 0.12 \\
    $B_{t,-}^{r,\rm ss}$
    & 0.045 & 0.14 & 0.35 & 0.043 & 0.21 & 0.51 & 0.0062 & 0.083 & 0.48 & 0.0020 & 0.045 & 0.36 \\
    $B_{t,-,v_I}^{r}$
    & 0.0012 & 0.0023 & 0.0036 & 0.0034 & 0.0066 & 0.0094 & 0.16 & 0.68 & 1.8 & 0.91 & 5.3 & 17 \\
    $B_{t,-,v_I}^{r,\rm ss}$
    & 0.0020 & 0.0053 & 0.011 & 0.011 & 0.035 & 0.068 & 0.029 & 0.27 & 1.3 & 0.15 & 2.5 & 17 \\
    \midrule
    $T_{t,-}$
    & 0.0015 & 0.0035 & 0.0064 & 0.00040 & 0.0011 & 0.0019 & 0.0014 & 0.010 & 0.036 & 0.00041 & 0.0041 & 0.017 \\
    $T_{t,-}^{\rm ss,1}$
    & 0.00042 & 0.0026 & 0.012 & 0.00016 & 0.0022 & 0.010 & $2\times10^{-7}$ & $1\times10^{-5}$ & 0.00018 & $5\times10^{-9}$ & $8\times10^{-7}$ & $3\times10^{-5}$ \\
    $T_{t,-}^{\rm ss,2}$
    & 0.0062 & 0.021 & 0.053 & 0.0035 & 0.018 & 0.043 & 0.00062 & 0.010 & 0.068 & 0.00017 & 0.0049 & 0.044 \\
    $T_{t,-,I,1}$
    & 0.00010 & 0.00021 & 0.00036 & 0.00016 & 0.00034 & 0.00051 & 0.011 & 0.060 & 0.18 & 0.059 & 0.45 & 1.6 \\
    $T_{t,-,v_I}^{\rm ss,2}$
    & 0.00020 & 0.00060 & 0.0013 & 0.00065 & 0.0023 & 0.0046 & 0.0023 & 0.028 & 0.15 & 0.011 & 0.24 & 1.9 \\
    \bottomrule
  \end{tabular}%
  }
  \caption{  Roughly estimated values of $k_{\rm PV}^{S/N=1}$ in $\unitsk$ for analyses retaining up to one, two, or three loops. We use the survey parameters in \tabref{paramstab}, the cutoffs in \tabref{kmaxtab}, and the error estimates described in \appref{estapp}. For the rows shown, we set $c_{v_\tau}+c_{\pi_t}$, $c_{t,1}^{\rm stoch}$, $c_{123}^{\rm stoch}$, $c_{t,2}^{\rm ss}$, $c_{\pi_t}^{v_I}$, {$c_{\pi_t,\epsilon}^{v_I}$,} $c_{T,-}$, $c_T^{\rm ss,1}$, $c_T^{\rm ss,2}$, $c_1^I${, and $c_{T,v_I}^{\rm ss,2}$} to unity, respectively, with all other independent parity-violating coefficients set to zero in each row.  For the terms with the unknown $d_{\theta_I}$, we take $d_{\theta_I} =1$.  We see that, while many templates are only sensitive to very small values of $\kpv$, some could be sensitive to $\kpv \sim \mathcal{O}(0.001-1) \unitsk$ at low redshifts, and even $\kpv \sim \mathcal{O}(1-20) \unitsk$ at high redshifts. }
  \label{kpvtab}
\end{table}

For our evaluations, we use the estimates in \eqn{kpvbispest} and \eqn{kpvtrispest}, with the redshifts, linear biases $b_1$, number densities $\bar n_t$, and volumes $V_{\rm eff}$ given in \tabref{paramstab}. We sum over bins with centers $k = 0.01, 0.02, \ldots$ in units of $\unitsk$, taking $\delta k = k_{\rm min} = 0.01 \unitsk$, and include bins up to the corresponding $k_{\rm max}^{\ell L}(a)$ in \tabref{kmaxtab} for $\ell=1,2,3$. These cutoffs are obtained using \eqn{kmaxest}. We use the redshift-dependent $\knl(a)$ values in \tabref{kmaxtab} as the scale suppressing spatial derivatives, both in the parity-violating templates and in the loop estimates.   For the bispectrum templates, we use \eqn{brmtest}, \eqn{rssbstochscale}, \eqn{multirssbstochscale}, \eqn{rssbssscale}, {\eqn{brmtestiso}, and the scaling of $B_{t,-,v_I}^{r,\rm ss}$ in \eqn{rssbssscaleiso}.}  For the trispectrum, we use \eqn{tminaest}, \eqn{tminass1est}, \eqn{tminass2est}, and {the $T_{t,-,I,1}$ and $T_{t,-,v_I}^{\rm ss,2}$ contributions in \eqn{finalisoscalings}}.  For each of the entries in \tabref{kpvtab}, we respectively set $c_{v_\tau}+c_{\pi_t}$, $c_{t,1}^{\rm stoch}$, $c_{123}^{\rm stoch}$, $c_{t,2}^{\rm ss}$, {$c_{\pi_t}^{v_I}$, $c_{\pi_t,\epsilon}^{v_I}$, $c_{T,-}$}, $c_T^{\rm ss,1}$, $c_T^{\rm ss,2}$, {$c_1^I$, and $c_{T,v_I}^{\rm ss,2}$ to unity} with all other independent parity-violating coefficients set to zero, retaining the explicit factors of $b_1$, $f(a)$, $\bar n_t$, $\knl(a)$, and the isocurvature transfer function where applicable. We take $f(a_{\rm BOSS})=0.77$, while at $z=1.23$, $3$, and $5$ we use $f\simeq0.903$, $0.981$, and $0.993$, respectively.  The reference power spectrum entering the data-error estimates is $P(k,a)=b_1^2P_{11}(k,a)$, with shot noise retained in both its single-bin errors and cumulative signal-to-noise \eqn{snpsum}.  For all numerical evaluations, we use the cosmological parameters
$\Omega_m = 0.307115$, $\Omega_b = 0.048$, $h = 0.6777$,
$\ln(10^{10} A_s) = 3.059$, and $n_s = 0.9676$.  Our results are shown in \tabref{kpvtab}.

From \tabref{kpvtab}, we can draw the following broad lessons.  As expected, analyses that include higher-loop contributions can be more sensitive to late-time parity-violating physics, in some cases by more than an order of magnitude for each additional loop.  For the single-tracer adiabatic terms, the {local} semi-stochastic bispectrum $B_{t,-}^{r,\rm ss}$ seems to be the most promising, with sensitivities of $\kpv \sim \mathcal{O}(0.01-0.1) \unitsk$ for a one-loop analysis at low redshifts and $\kpv \sim \mathcal{O}(0.1-1) \unitsk$ for a three-loop analysis at all redshifts.  Interestingly, while the {sensitivity to the adiabatic semi-stochastic terms is generally} greater at low redshifts, the sensitivity to the deterministic adiabatic terms is fairly similar across the redshifts that we consider.  Multi-tracer analyses can be even more sensitive to parity violation, since the multi-tracer stochastic signal $B_{t_1t_2t_3}^{r,-,\rm stoch}$ is less derivative suppressed than the single-tracer stochastic signal $B_{t,-}^{r,\rm stoch}$.  For example, for a DESI-like survey at $z_{\rm eff} = 1.23$, we find $\kpv^{S/N=1} \simeq 0.13$, $0.90$, and $2.8 \unitsk$ for a one-loop, two-loop, and three-loop analysis, respectively.

We would like to stress that the stochastic terms here are not just noise.  They represent genuine signals that can only be present if the microphysics that produces these EFT operators violates parity.  However, the size of these signals depends a lot on the actual scale of the stochastic correlations.  In this work we have assumed that this scale is set by the tracer number density $\bar n_t$, which, for example, leads to the extremely small values of $\kpv^{S/N=1}$ for some of the stochastic terms at high redshifts, where $\bar n_t$ is large.  In this sense, the scaling of the deterministic terms is perhaps the most trustworthy, although this level of detail can only be settled by explicitly computing the contributions from specific parity-violating UV models.

\begin{table}[t!]
  \centering
  \resizebox{0.85\textwidth}{!}{%
  \begin{tabular}{c|ccc|ccc|ccc|ccc}
    \toprule
    $z_{\rm eff}:$ & \multicolumn{3}{c|}{$0.57$} & \multicolumn{3}{c|}{$1.23$} & \multicolumn{3}{c|}{$3$} & \multicolumn{3}{c}{$5$} \\
    & $1L$ & $2L$ & $3L$ & $1L$ & $2L$ & $3L$ & $1L$ & $2L$ & $3L$ & $1L$ & $2L$ & $3L$ \\
    \midrule
    $B_{t,-,v_I}^{r}$
    & 0.054 & 0.097 & 0.15 & 0.090 & 0.18 & 0.27 & 2.3 & 9.7 & 25 & 8.7 & 50 & 160 \\
    $B_{t,-,v_I}^{r,\rm ss}$
    & 0.089 & 0.23 & 0.46 & 0.28 & 0.95 & 1.9 & 0.41 & 3.9 & 18 & 1.5 & 24 & 160 \\
    $T_{t,-,I,1}$
    & 0.0045 & 0.0091 & 0.015 & 0.0042 & 0.0094 & 0.015 & 0.15 & 0.85 & 2.6 & 0.56 & 4.3 & 15 \\
    $T_{t,-,v_I}^{\rm ss,2}$
    & 0.0090 & 0.025 & 0.054 & 0.017 & 0.062 & 0.13 & 0.032 & 0.40 & 2.2 & 0.11 & 2.3 & 18 \\
    \bottomrule
  \end{tabular}%
  }
  \caption{Same as \tabref{kpvtab} {for the four contributions involving the relative velocity}, but including the additional contribution to the relative velocity from a long-range dark force discussed in \eqn{tdarkforce}, with $\beta = 0.005$ and $f_\chi \simeq 0.84$.  In particular, we make the replacement $t_{\theta_I} ( k , a ) \rightarrow t_{\theta_I}^{\Lambda\rm CDM} ( k , a ) + t_{\theta_I}^{\rm dark\, force} ( k , a )$ throughout the calculation, keeping all other parameters fixed.  The estimated sensitivities $\kpv^{S/N=1}$, given in $\unitsk$, are enhanced by factors of approximately $40$, $27$, $14$, and $9.5$ at $z = 0.57$, $1.23$, $3$, and $5$, respectively.}
  \label{kpvdarkforcetab}
\end{table}

Perhaps the most interesting result of \tabref{kpvtab} is the sensitivity to parity violation coming from the relative velocity $v_I^i$ at high redshifts.  While these contributions are quite small at low redshifts, at $z_{\rm eff} = 5$ they give the largest sensitivities of all of the terms that we have considered, both for the bispectrum and the trispectrum.  {This is particularly striking for the bispectrum, where for $B_{t,-,v_I}^{r}$ we find} $\kpv^{S/N=1} \simeq 0.91$, $5.3$, and $17 \unitsk$ for a one-loop, two-loop, and three-loop analysis, respectively.  {Interestingly, even though the semi-stochastic terms are suppressed by $1/\bar n_t$, for a three-loop analysis at $z_{\rm eff} = 5$ we find essentially the same sensitivity to $B_{t,-,v_I}^{r,\rm ss}$ as to $B_{t,-,v_I}^{r}$, namely $\kpv^{S/N=1} \simeq 17 \unitsk$.  The same is true for the trispectrum, where we find $\kpv^{S/N=1} \simeq 1.9 \unitsk$ and $1.6 \unitsk$ for $T_{t,-,v_I}^{\rm ss,2}$ and $T_{t,-,I,1}$, respectively.  There are several reasons why the relative-velocity contributions are so large at high redshifts.}  First, since the linear relative velocity is a decaying mode, it is relatively larger compared with the growing adiabatic mode at high redshifts.  Second, these terms are suppressed by only one spatial derivative, and in particular have no explicit suppression by $\knl(a)$, which becomes quite large at high redshifts (see \tabref{kmaxtab}).  Finally, these terms are enhanced in squeezed configurations, and since we keep $k_{\rm min}$ fixed while increasing $k_{\rm max}$, increasingly squeezed configurations are available at high redshifts. 

It is worth seeing how our results change if there is an enhanced relative velocity, coming for example from a long-range force that acts only on the dark matter \cite{Bottaro:2023wkd, Bottaro:2024pcb, Clini:2026kdj}.  In this case, using \eqn{tdarkforce}, we find that $t_{\theta_I}^{\rm dark\, force} ( k , a )$ is enhanced with respect to the standard $ t_{\theta_I} ( k , a ) $ by $\sim \mathcal{O}(10-50)$, see \figref{darkforcefig}.  In \tabref{kpvdarkforcetab}, {we show our results for the $\kpv$ sensitivity of both the response and semi-stochastic terms involving $v_I^i$ including} the enhanced $t_{\theta_I}^{\rm dark\, force} $, finding that sensitivities are enhanced with respect to the standard baryon case by factors of approximately $40$, $27$, $14$, and $9.5$ at $z = 0.57$, $1.23$, $3$, and $5$, respectively. One interesting take-away from our results (both with and without the extra dark force) is that if parity violation were to be observed with the particular squeezed-limit enhancement discussed in \secref{isobispsec} and \secref{isotrispsec}, this would provide evidence that multiple fluids are playing an important role in the generation of the parity-violating signal, since such an enhancement is forbidden by Galilean invariance in the single-fluid case.  This could point to parity violation within the non-CDM sector (for example the baryons), or between the two sectors (for example mediated by the dark force).   Our results here, while quite approximate, certainly motivate a more accurate forecast, and ultimately, searches in current and upcoming clustering datasets.\footnote{To give an idea of the dependence of our results on the choice of suppression scales, taking $\knl(a) \rightarrow \kpv$ in the parity-violating signals generally increases the estimated sensitivities, particularly at high redshifts, where many of the adiabatic contributions become sensitive to $\kpv \sim \mathcal{O}(1) \unitsk$.  Alternatively, taking $\bar n_t \rightarrow \kpv^3$ {in the adiabatic stochastic signals brings} their sensitivities to $\kpv \sim \mathcal{O}(0.1) \unitsk$ across all redshifts.  Making both replacements simultaneously {gives adiabatic stochastic sensitivities} of order $\kpv \sim \mathcal{O}(0.1) \unitsk$ at low redshifts and $\kpv \sim \mathcal{O}(0.1-1) \unitsk$ at high redshifts.  If we instead take $\knl(a) \rightarrow k_R(a) \approx \knl(a)/2.8$ in the parity-violating redshift-space bispectrum signals, motivated by the smaller suppression scale associated with redshift-space counterterms, the sensitivities to $B_{t,-}^{r}$, $B_{t_1t_2t_3}^{r,-,\rm stoch}$, and $B_{t,-}^{r,\rm ss}$ increase by a factor of approximately $8$, while the sensitivity to $B_{t,-}^{r,\rm stoch}$ increases by a factor of approximately $60$.  {The sensitivities to $B_{t,-,v_I}^{r}$ and $B_{t,-,v_I}^{r,\rm ss}$ are unchanged.} Finally, starting again from our original estimates, normalizing the relative velocity as $v_I^i / c$ instead of $v_I^i / v_{\rm NL}$, keeping the dimensionless EFT coefficients fixed, reduces $\kpv^{S/N=1}$ {for all four relative-velocity contributions in \tabref{kpvtab} by a factor} of $v_{\rm NL}/c = a H f / (c \, \knl(a))$, which is approximately $3.2 \times 10^{-4}$, $2.1 \times 10^{-4}$, $6.7 \times 10^{-5}$, and $2.0 \times 10^{-5}$ at $z = 0.57$, $1.23$, $3$, and $5$, respectively.}

\begin{figure}[t!]
  \centering
  \includegraphics[height=0.45\textwidth]{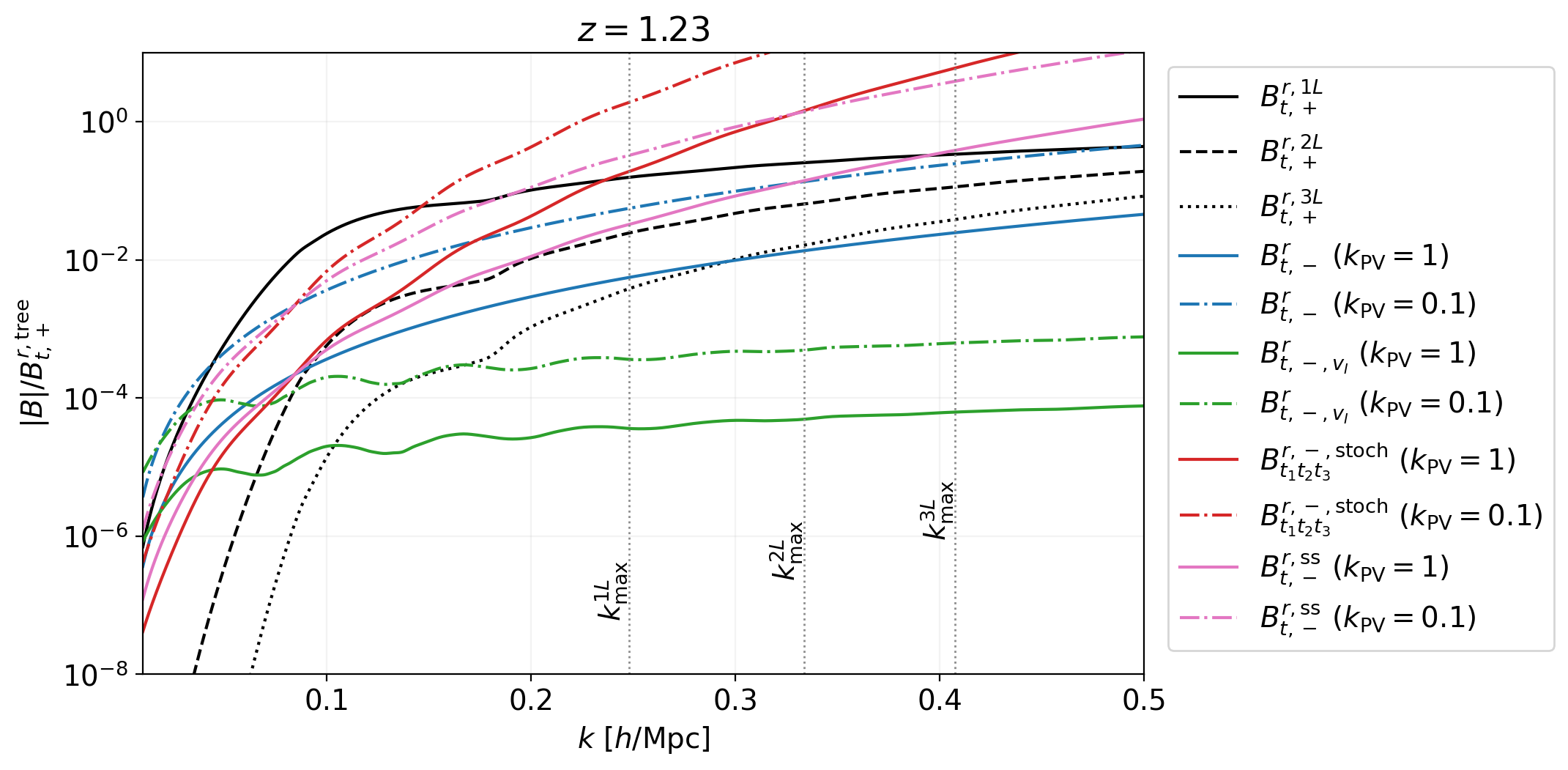}
  \caption{$z = 1.23$ DESI-like.  The vertical dotted lines indicate $k_{\rm max}^{1L}$, $k_{\rm max}^{2L}$, and $k_{\rm max}^{3L}$, from left to right, found using \eqn{kmaxest}.  Here, adiabatic response, semi-stochastic, and multi-tracer stochastic contributions appear to be the leading signals of parity violation with the given scales $\kpv$, with the one-loop bispectrum analysis potentially being sensitive to them.  The relative velocity contribution is subleading.}\label{bispz123}
\end{figure}

\begin{figure}[t!]
  \centering
  \includegraphics[height=0.45\textwidth]{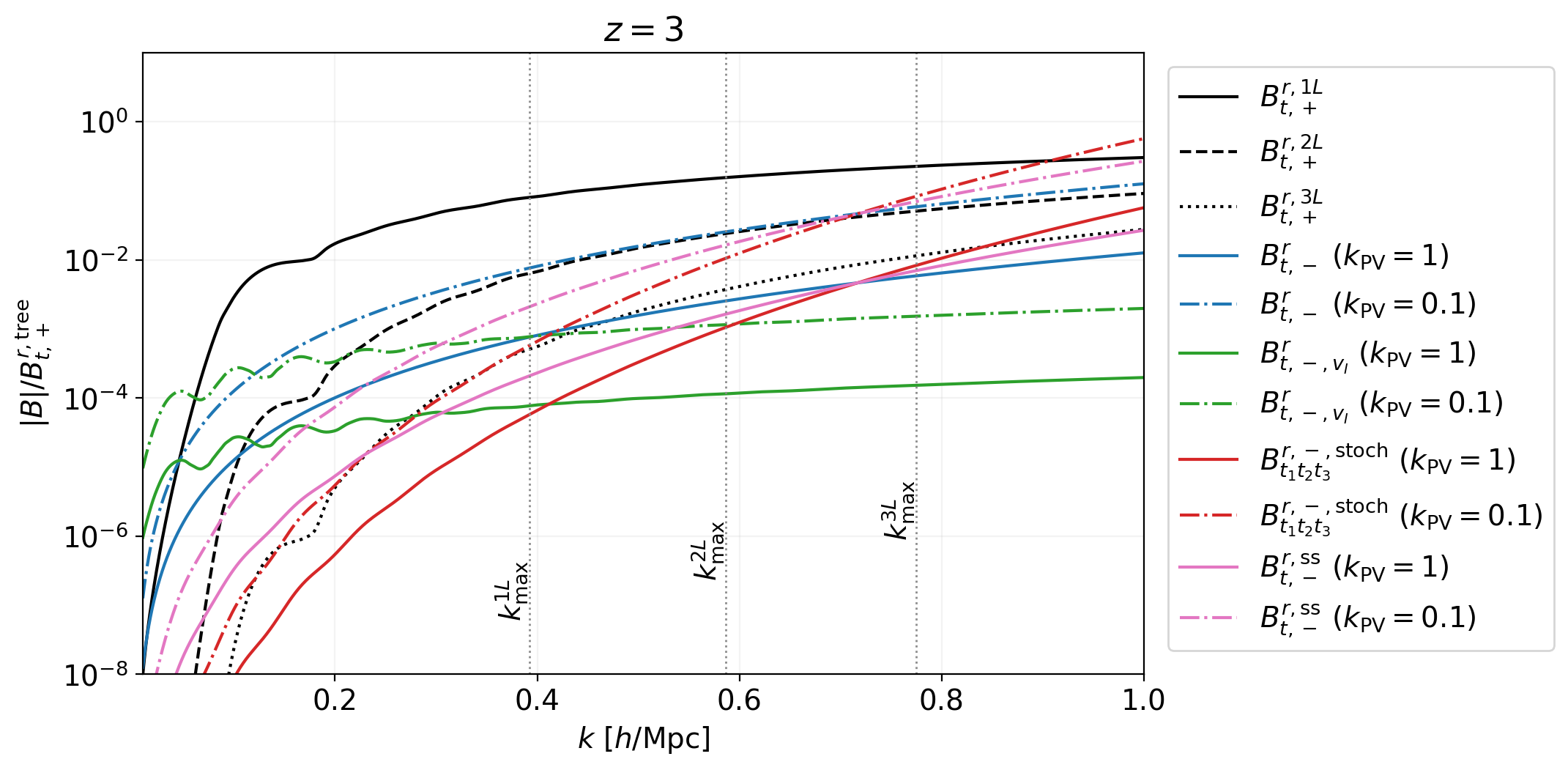}
  \caption{$z = 3$ Neutral hydrogen. The vertical dotted lines indicate $k_{\rm max}^{1L}$, $k_{\rm max}^{2L}$, and $k_{\rm max}^{3L}$, from left to right, found using \eqn{kmaxest}.  Here, deterministic contributions (including from the relative velocity) appear to be the leading signals of parity violation with the given scales $\kpv$, with the one- or two-loop bispectrum analysis potentially being sensitive to them. }\label{bispz3}
\end{figure}

\begin{figure}[t!]
  \centering
  \includegraphics[height=0.45\textwidth]{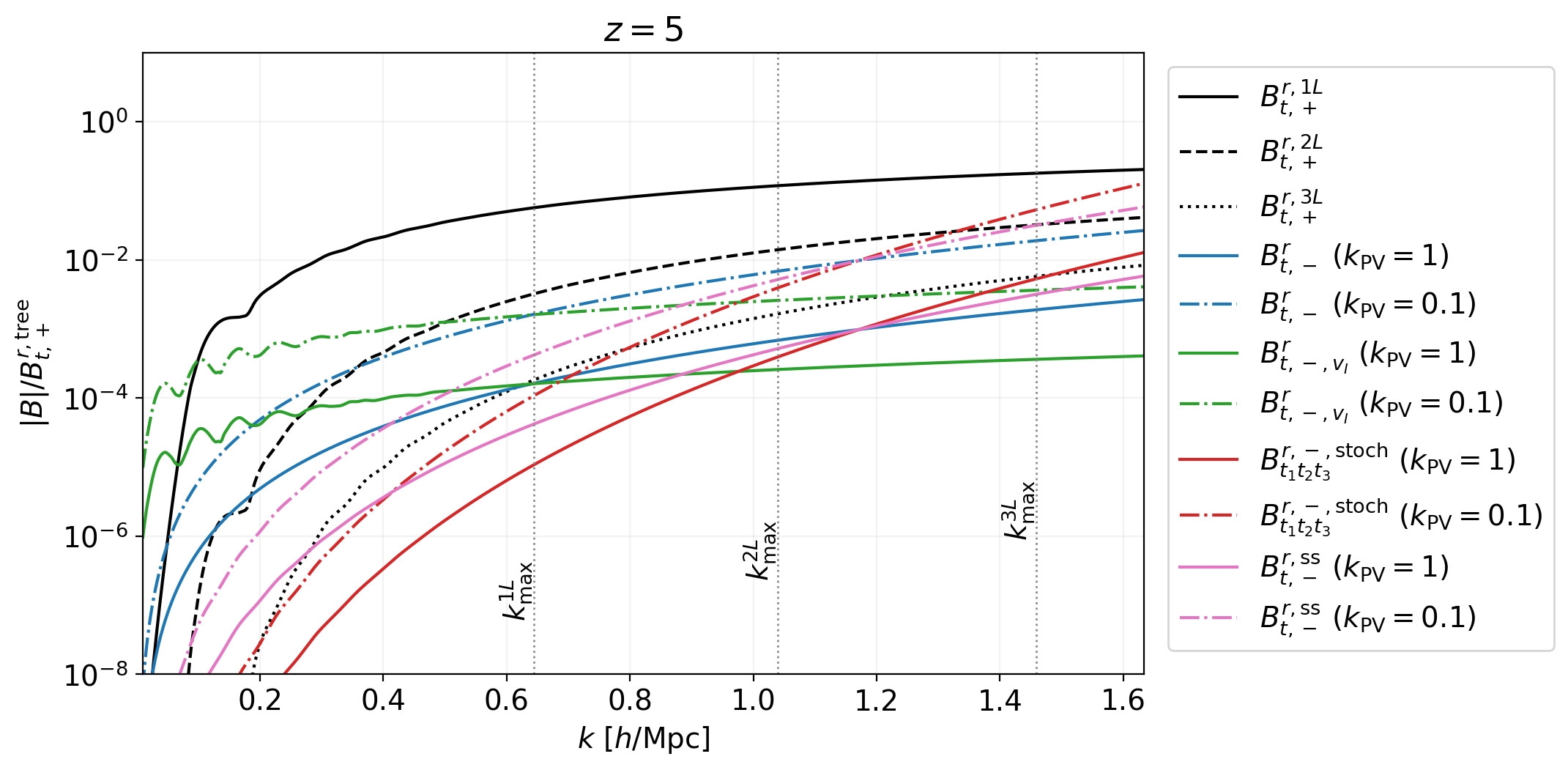}
  \caption{$z = 5$ Neutral hydrogen.   The vertical dotted lines indicate $k_{\rm max}^{1L}$, $k_{\rm max}^{2L}$, and $k_{\rm max}^{3L}$, from left to right, found using \eqn{kmaxest}.  {At this redshift, $B_{t,-,v_I}^{r}$ gives the largest estimated bispectrum sensitivity to $\kpv$ at one and two loops in \tabref{kpvtab}.  At three loops, the semi-stochastic term $B_{t,-,v_I}^{r,\rm ss}$, which is not shown here, gives a comparable sensitivity.}}\label{bispz5}
\end{figure}

\begin{figure}[t!]
  \centering
  \includegraphics[height=0.45\textwidth]{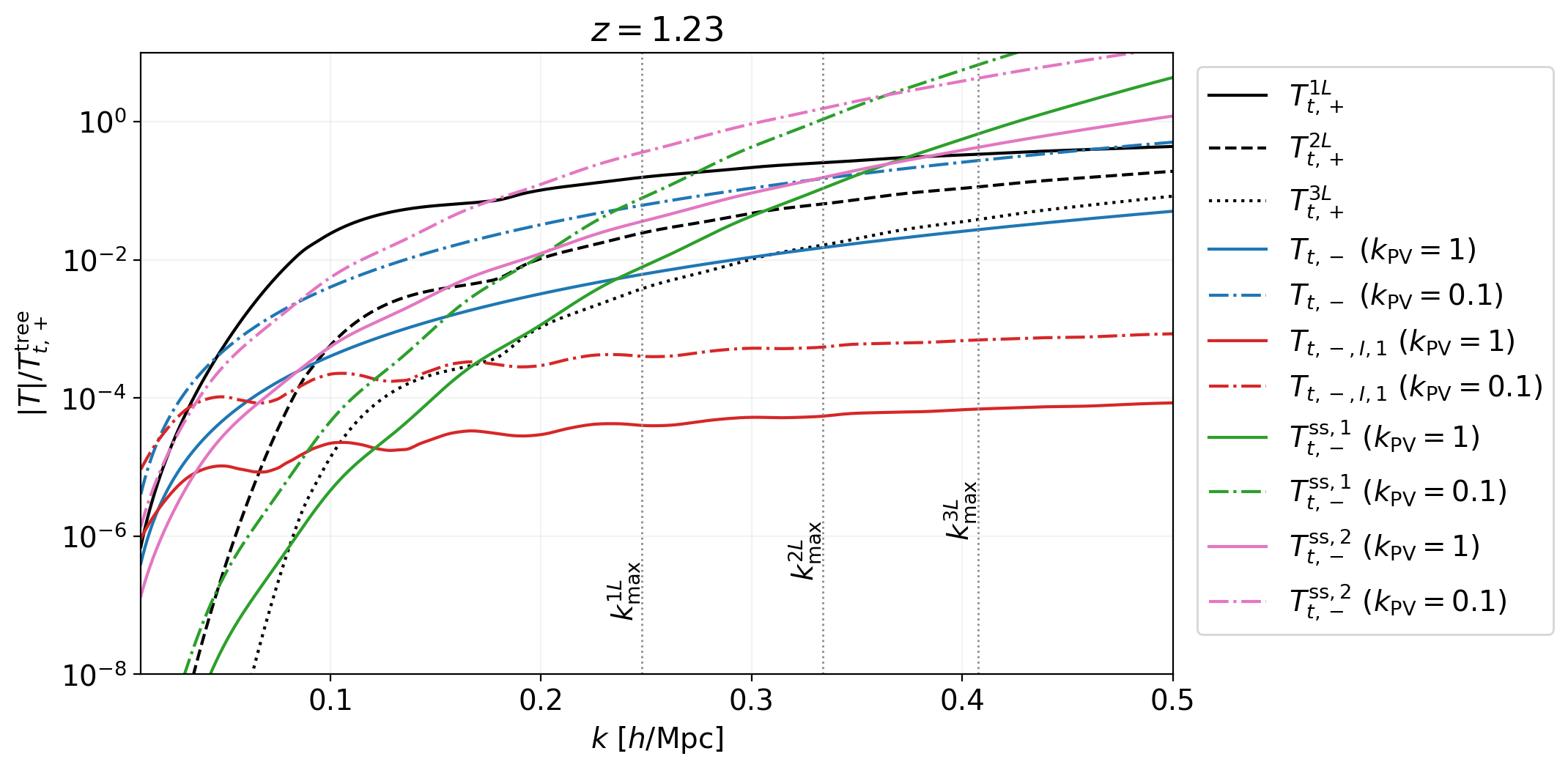}
  \caption{$z = 1.23$ DESI-like.  The vertical dotted lines indicate $k_{\rm max}^{1L}$, $k_{\rm max}^{2L}$, and $k_{\rm max}^{3L}$, from left to right, found using \eqn{kmaxest}.  Here, adiabatic semi-stochastic contributions appear to be the leading signals of parity violation with the given scales $\kpv$, with the one- or two-loop trispectrum analysis potentially being sensitive to them.  Baryonic isocurvature signals appear to always be subdominant.}\label{z123}
\end{figure}

\begin{figure}[t!]
  \centering
  \includegraphics[height=0.45\textwidth]{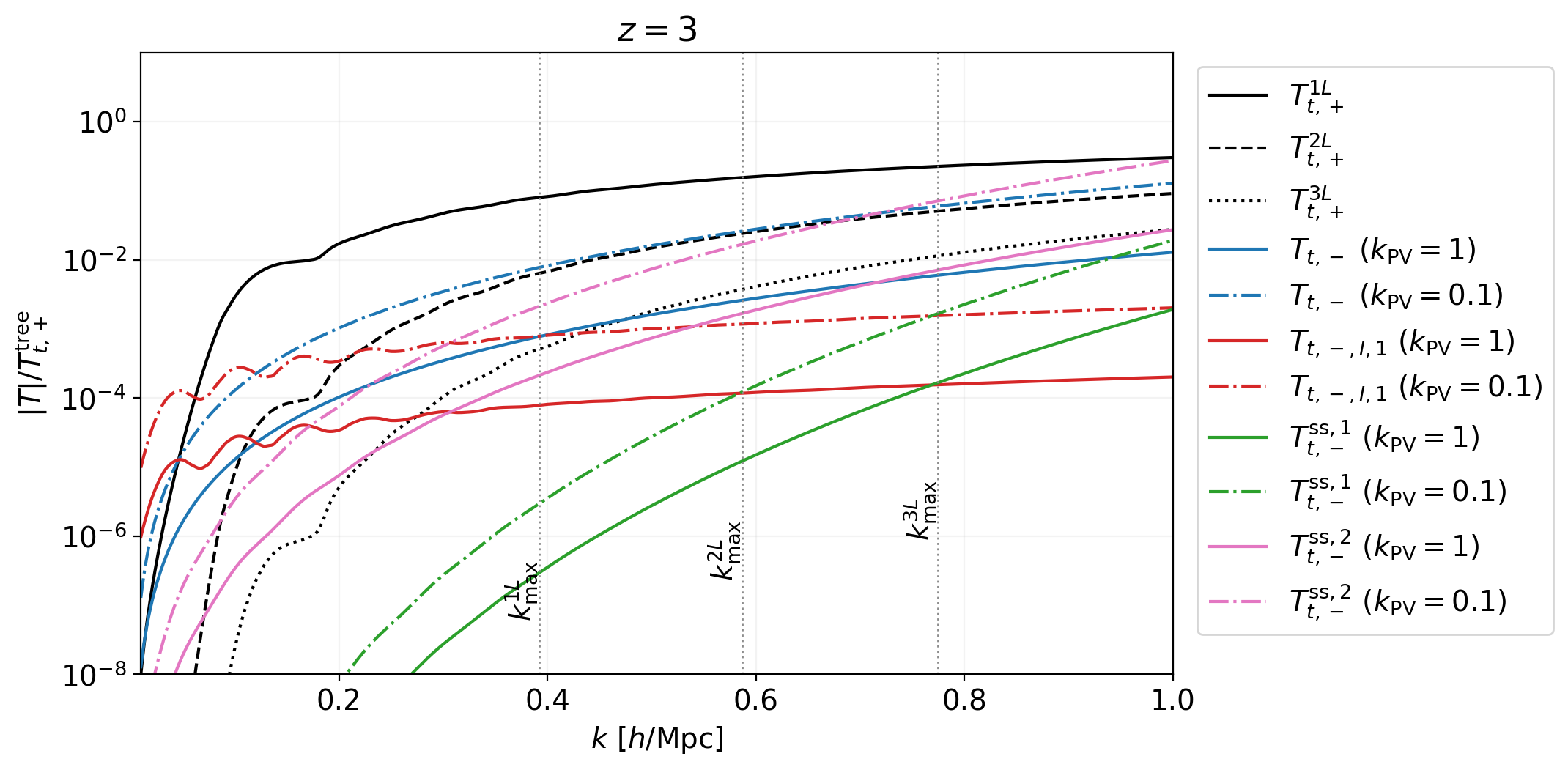}
  \caption{$z = 3$ Neutral hydrogen. The vertical dotted lines indicate $k_{\rm max}^{1L}$, $k_{\rm max}^{2L}$, and $k_{\rm max}^{3L}$, from left to right, found using \eqn{kmaxest}.  The relative-velocity contribution $T_{t,-,I,1}$ gives a larger estimated sensitivity to $\kpv$ than the adiabatic response $T_{t,-}$ at all three loop orders in \tabref{kpvtab}.}\label{z3}
\end{figure}

\begin{figure}[t!]
  \centering
  \includegraphics[height=0.45\textwidth]{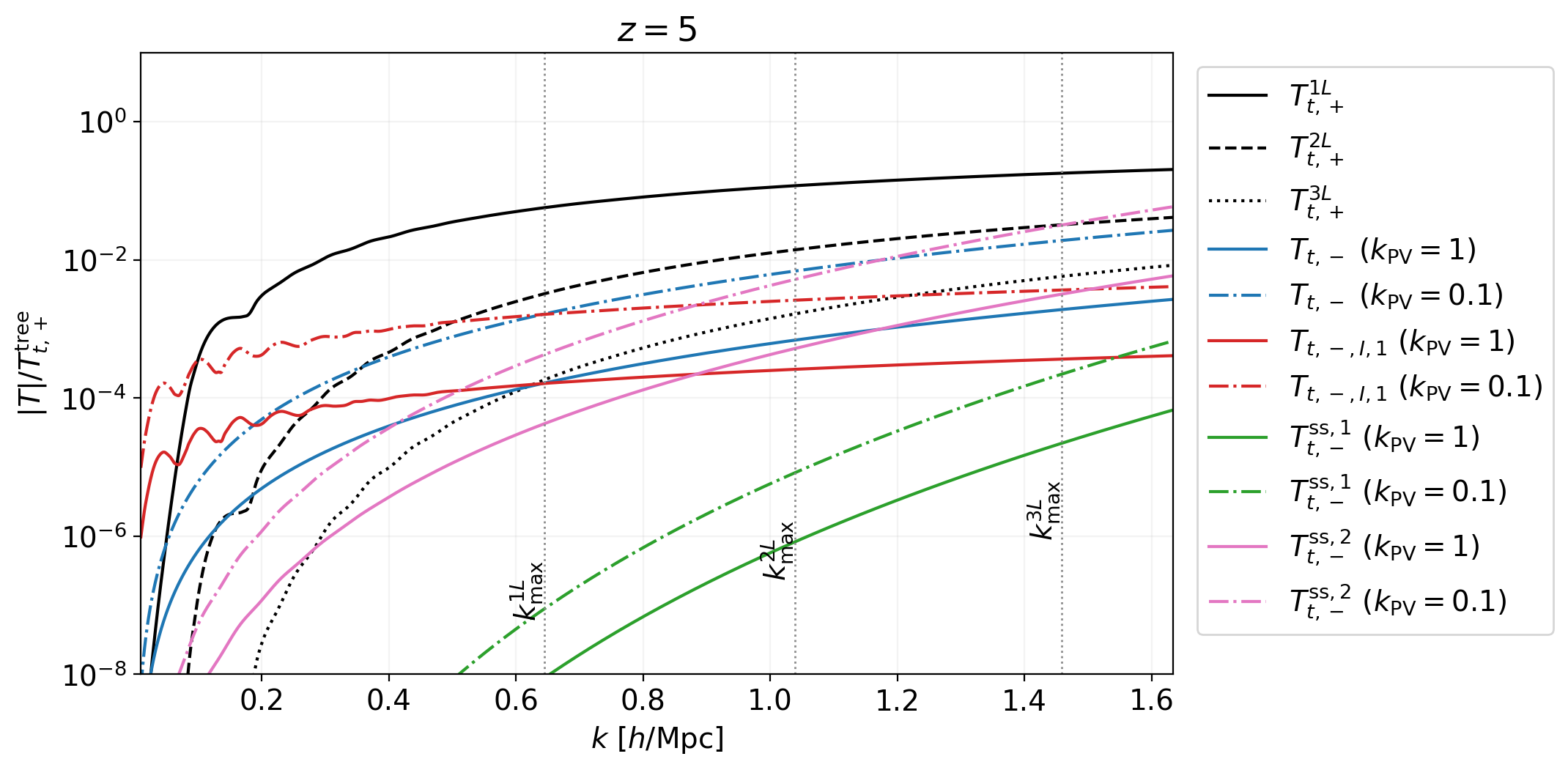}
  \caption{$z = 5$ Neutral hydrogen.  The vertical dotted lines indicate $k_{\rm max}^{1L}$, $k_{\rm max}^{2L}$, and $k_{\rm max}^{3L}$, from left to right, found using \eqn{kmaxest}.  The relative-velocity contribution $T_{t,-,I,1}$ gives a larger estimated sensitivity to $\kpv$ than the adiabatic response $T_{t,-}$ at all three loop orders in \tabref{kpvtab}.}\label{z5}
\end{figure}

  We can visualize the sizes of these parity-violating signals, for the bispectrum in Figs.  \ref{bispz123} -  \ref{bispz5} and for the trispectrum in Figs.  \ref{z123} - \ref{z5}, for a DESI-like galaxy survey at $z_{\rm eff} = 1.23$ and possible neutral hydrogen surveys (following \cite{Villaescusa-Navarro:2018vsg, Crichton:2021hlc, Randrianjanahary:2023rgp}) at $z_{\rm eff} = 3$ and $z_{\rm eff} = 5$, respectively.  To make these plots, we use the general scalings given in \secref{pvbispsec} and \secref{pvsec}, {together with the relative-velocity response terms $B_{t,-,v_I}^{r}$ and $T_{t,-,I,1}$ in \eqn{brmtestiso} and \eqn{finalisoscalings}, respectively.}  We include all factors of $\bar n_t$, $b_1$, $\knl(a)$, and $f(a)$, set the EFT coefficients to one, and display two example values of the parity-violating scale, $\kpv = 1 \unitsk$ and $\kpv = 0.1 \unitsk$.  For comparison, we also plot the one-loop, two-loop, and three-loop parity-even adiabatic estimates.   While not showing the full shape dependence of our signals, these plots give an idea of the $k$-dependence of the various signals that we have considered.  The sizes of the various contributions show similar trends to the $\kpv$ sensitivity estimates of \tabref{kpvtab}.  In the plots, the relative-velocity terms have an enhanced signal at small $k$, which can lead to more sensitivity in \tabref{kpvtab} from squeezed configurations.  These plots do not represent the equilateral configurations (which vanish for many parity-odd signals considered here), but rather configurations where all wavenumbers are comparable but different.

%
%
\subsection{How small can $\kpv$ be?}

Although most analyses of tracer surveys have not looked explicitly for parity-violating signals, it does not mean that arbitrarily large parity-violating physics (i.e. arbitrarily small $\kpv$) is consistent with current observations.  Parity-odd operators in the EFT also contribute to parity-even observables, although the parity-odd operators must enter through an even number of insertions.  Given that the standard bias expansion already includes all possible contractions of the fields, the contribution to parity-even observables from parity-odd operators is expected to be formally degenerate with those biases.  That said, if $\kpv$ is too small, it would show up in a data analysis as unnaturally large bias parameters.  Since this has not been observed in the standard one-loop analyses (see for example \cite{DAmico:2022osl}), we can conclude that these effects cannot be much bigger than the parity-even one-loop terms.\footnote{Barring any highly tuned cancellations.}

We can estimate this lower bound on $\kpv$ by computing the contribution to the power spectrum (which \emph{must be} parity-even) from the parity-odd operators that we found in this work, \eqn{delta2rtmpv} in particular, and comparing that to the standard one-loop power spectrum.    Using the second-order parity-violating kernel \eqn{bisppvkernel}, we have the contribution to the power spectrum
\be
P^{t,r}_{-, 22} ( k , \hat k \cdot \hat z , a ) = 2 \int_{\qvec} \left| K_{t,-}^{r,(2)} ( \qvec , \kvec-\qvec , \hat z ; a ) \right|^2 P_{11}(q,a) P_{11}(|\kvec-\qvec|,a) \ ,
\ee
where the vertical bars mean the complex modulus (since the kernel is purely imaginary).  Taking the term proportional to $f$ in $K_{t,-}^{r,(2)} $ for simplicity, we have explicitly
\begin{align}
\begin{split}
P^{t,r}_{-,22} ( k , \hat k \cdot \hat z , a ) \supset {}&
\frac{f^2(c_{v_\tau}+c_{\pi_t})^2}{2\knl^4\kpv^2}(\kvec\cdot\hat z)^2 \\
&\times \int_{\qvec} \frac{(\epsilon^{ijk}q^i k^j\hat z^k)^2[\qvec\cdot(\kvec-\qvec)]^2[q^2-|\kvec-\qvec|^2]^2}{q^4|\kvec-\qvec|^4} P_{11}(q,a)P_{11}(|\kvec-\qvec|,a) \\
& = \frac{f^2(c_{v_\tau}+c_{\pi_t})^2}{2\knl^4\kpv^2}(\kvec\cdot\hat z)^2 \\
&\times \int_{\qvec} \Big[q^2k^2-(\qvec\cdot\kvec)^2-q^2(\kvec\cdot\hat z)^2-k^2(\qvec\cdot\hat z)^2
+2(\qvec\cdot\kvec)(\qvec\cdot\hat z)(\kvec\cdot\hat z)\Big] \\
&\times \frac{[\qvec\cdot(\kvec-\qvec)]^2[q^2-|\kvec-\qvec|^2]^2}{q^4|\kvec-\qvec|^4} P_{11}(q,a)P_{11}(|\kvec-\qvec|,a) \ .
\end{split}
\end{align}
We note that even if parity is not explicitly broken in the adiabatic sector, parity violation can be imprinted there through a bias proportional to $v^i_I$, \eqn{opivict}, giving the same contribution as above through the operator \eqn{viback}.

Next, we denote the standard one-loop contribution to the power spectrum from parity-even physics as $P^{t,r}_{+,1L} ( k , \hat k \cdot \hat z, a) = P^{t,r}_{+,22} ( k , \hat k \cdot \hat z, a ) + P^{t,r}_{+,13} ( k , \hat k \cdot \hat z, a) + P^{t,r}_{+,\rm ct} ( k , \hat k \cdot \hat z, a)  $ (see \cite{DAmico:2022ukl} for explicit expressions, for example).  We will demand that the signal-to-noise of the monopole generated by two insertions of the parity-violating operator, $P^{t,r}_{-,22,0}$, is less than some $\beta$ times that of the standard parity even signal, i.e. 
\be \label{snpsest}
\sum_i \left( \frac{P^{t,r}_{-,22,0} ( k_i , a )}{\sigma_{P_0}(k_i , a)}  \right)^2 \lesssim \beta^2 \sum_i \left( \frac{P^{t,r}_{+,1L,0}  ( k_i , a )}{\sigma_{P_0}(k_i , a)}  \right)^2 \ ,
\ee
for a Gaussian covariance with variance  $\sigma_{P_0}^2$ given by
\be
\sigma_{P_0}(k,a)^2 = \frac{4\pi^2}{k^2 V_{\rm eff}\delta k} \int_{-1}^{1}\frac{d\mu}{2} \left[\left(b_1+f(a)\mu^2\right)^2 P_{11}(k,a)+\frac{1}{\bar n_t}\right]^2 \ .
\ee
For BOSS, we evaluate both sums at $z_{\rm eff}=0.57$, over bins with $k_{\rm min}=0.01\unitsk$, $k_{\rm max}^{1L}=0.22\unitsk$, and $\delta k=0.01\unitsk$. We use $V_{\rm eff}=3.3\times10^9(h^{-1}{\rm Mpc})^3$ and $\bar n_t=2.1\times10^{-4}(h^{-1}{\rm Mpc})^{-3}$ from \tabref{paramstab}, together with $f=0.77$ and the cosmology used elsewhere in this work. For the parity-even contribution, we use the BOSS best-fit parameters from \cite{DAmico:2022osl}, tabulated in Tab.~4 of \cite{Braganca:2023pcp}. In the notation of \cite{DAmico:2022ukl}, the relevant bias parameters are
\be
b_1=1.9391 \ , \quad b_2=0.6047 \ , \quad b_3+15b_8=-4.832 \ , \quad b_5=1.0141 \ ,
\ee
where $b_3$ and $b_8$ enter the power spectrum only through the combination $b_3+15b_8$. The response counterterm parameters are
\be
c_1^h=5.4605 \ , \quad c_1^\pi=-1.5439 \ , \quad c_1^{\pi v}=1.3081 \ , \quad c_3^{\pi v}=-0.4785 \ .
\ee
We use $k_{\rm M}=\knl=0.7\unitsk$ and the smaller redshift-space counterterm scale $k_R=0.25\unitsk$. For the parity-odd contribution, we retain only the term proportional to $c_{v_\tau}+c_{\pi_t}$ in \eqn{bisppvkernel} and set this combination to unity.
Then, \eqn{snpsest} gives 
\be \label{minkpvest}
\kpv^{\rm BOSS}\gtrsim \frac{1.87\times10^{-3}}{\sqrt{\beta}}\unitsk \ .
\ee
Being quite lenient and taking $\beta = 10$, this gives $\kpv^{\rm BOSS}\gtrsim 6 \times10^{-4}\unitsk$.  Thus, for values of $\kpv$ much smaller than this, we would have expected to measure biases substantially larger than $\mathcal{O}(1)$ in BOSS.  Since we have not, we can conclude that $\kpv$ must be larger than (approximately) $10^{-4} \unitsk$ or $10^{-3} \unitsk $ at $z = 0.57$.    From \tabref{kpvtab}, we see that some templates could reach sensitivities near $\kpv \sim \mathcal{O}(0.1 -1) \unitsk$, so there is currently potentially about a two-order-of-magnitude observational window.

It is also interesting to consider the contribution from the linear relative velocity in \eqn{bisppvkerneliso}, which one might worry is enhanced in the IR limit of the loop integral.  Again, taking only the term proportional to $f$ for simplicity, we have
\begin{align}
\begin{split}
P^{t,r}_{-,22,v_I} ( k , \hat k \cdot \hat z , a ) \supset {}&
\frac{f^2 ( c_{\pi_t}^{v_I} )^2 d_{\theta_I} ( a )^2}{2 \kpv^2} ( \kvec \cdot \hat z )^2  \int_{\qvec} ( \epsilon^{ijk} q^i k^j \hat z^k )^2 \\
& \quad \times \left[ \frac{t_{\theta_I} ( q , a )}{q^2} - \frac{t_{\theta_I} ( | \kvec - \qvec | , a )}{| \kvec - \qvec |^2} \right]^2
P_{11} ( q , a ) P_{11} ( | \kvec - \qvec | , a ) \ .
\end{split}
\end{align}
Using that
\be
\int \frac{d^2 \hat z}{4 \pi} ( \kvec \cdot \hat z )^2 ( \epsilon^{ijk} q^i k^j \hat z^k )^2
= \frac{k^2}{15} \left[ q^2 k^2 - ( \qvec \cdot \kvec )^2 \right] \ ,
\ee
we can write the monopole as
\begin{align}
\begin{split} \label{p22vi0}
P^{t,r}_{-,22,v_I,0} ( k , a ) \supset {}&
\frac{f^2 ( c_{\pi_t}^{v_I} )^2 d_{\theta_I} ( a )^2 k^2}{30 \kpv^2}
\int_{\qvec} \left[ q^2 k^2 - ( \qvec \cdot \kvec )^2 \right] \\
& \quad \times \left[ \frac{t_{\theta_I} ( q , a )}{q^2} - \frac{t_{\theta_I} ( | \kvec - \qvec | , a )}{| \kvec - \qvec |^2} \right]^2
P_{11} ( q , a ) P_{11} ( | \kvec - \qvec | , a ) \ .
\end{split}
\end{align}
Using the same parameters as above, and setting $c_{\pi_t}^{v_I} = d_{\theta_I} ( a ) = 1$, we find from \eqn{snpsest} that
\be \label{minkpvestiso}
\kpv^{\rm BOSS} \gtrsim \frac{1.11 \times 10^{-5}}{\sqrt{\beta}} \unitsk \ .
\ee
Thus, taking $\beta = 10$, we find the considerably weaker lower bound $\kpv^{\rm BOSS} \gtrsim 4 \times 10^{-6} \unitsk$.  Thus, even though this template produces an enhanced signal in he squeezed limit of the bispectrum, the power-spectrum contribution is not very enhanced.\footnote{The enhancement in \eqn{p22vi0} from the relative velocity is of the same form as discussed in \cite{Lewandowski:2019txi} for clustering theories with an extra scalar field that induces a relative velocity with dark matter.  Both have a $1/q^2$ enhancement in the integral for small $q$, and both are proportional to the variance of the relative displacements.}  

As a final comment, since the term coming from the relative velocity $v^i_I$ \eqn{bisppvkerneliso} {is among the largest contributions at high redshift (see \tabref{kpvtab})}, we should also consider those bounds on $\kpv$.  Since, to our knowledge, a rigorous one-loop analysis has not been done at such high redshift, we can estimate the bound on $\kpv$ by comparing to the tree-level power spectrum.  Thus, requiring that 
\be
\sum_i \left( \frac{P^{t,r}_{-,22,v_I,0} ( k_i , a )}{\sigma_{P_0} ( k_i , a )} \right)^2 \lesssim \sum_i \left( \frac{P^{t,r}_{+,\rm tree,0} ( k_i , a )}{\sigma_{P_0} ( k_i , a )} \right)^2 \ ,
\ee
where the tree-level monopole is given by
\be
P^{t,r}_{+,\rm tree,0} ( k , a ) = \left( b_1^2 + \frac{2}{3} b_1 f + \frac{1}{5} f^2 \right) P_{11} ( k , a ) \ ,
\ee
and using the parameters in \tabref{paramstab} and the corresponding $k_{\rm max}^{1L}$ in \tabref{kmaxtab}, we find
\be
\kpv \gtrsim 1.2 \times 10^{-5} \unitsk \quad \text{at} \quad z = 3 \ , \qquad \kpv \gtrsim 2.9 \times 10^{-5} \unitsk \quad \text{at} \quad z = 5 \ .
\ee
Thus, although the contribution from the relative velocity to the parity-even power spectrum becomes more important at higher redshift, the corresponding lower bound on $\kpv$ is still much smaller than the values of $\kpv^{S/N=1}$ estimated in \tabref{kpvtab}.  In particular, at $z = 5$, there are almost five orders of magnitude between these two scales, even for a one-loop analysis.

%
\section{Conclusions}

In this work, we have explored the possibility that parity violation is generated at late times during the evolution of large-scale structure, even if the primordial initial conditions preserve parity.  Using the EFT of LSS, we have taken a bottom-up approach to this problem, allowing us to remain agnostic to the underlying microscopic origin of parity violation.  In this context, parity violation can enter tracer clustering in a number of different ways, for example through the dark-matter equations of motion, the bias expansion, or redshift-space counterterms related to products of the velocity.

We have focused on the bispectrum in redshift space (\secref{pvbispsec}) and the trispectrum in real space (\secref{pvsec}).  Notably, while the bispectrum of any three scalar fields in real space cannot have a parity-odd contribution, two of the five bispectrum quadrupoles in redshift space, which are usually not considered in analyses of galaxy clustering, are sensitive exclusively to parity violation (see \secref{rssmultipolessec}).  For a single tracer and considering only adiabatic modes, we have given a complete basis of the {leading parity-violating response terms and local stochastic and semi-stochastic contributions to the tree-level bispectrum} in redshift space, and of the leading {local} stochastic and semi-stochastic contributions to the tree-level trispectrum in real space (see also \appref{pvstochapp}).  {In \secref{nlcsec}, we have also given examples of non-locally-contributing stochastic terms in the redshift-space bispectrum that have the same derivative suppression as their local counterparts.}  {Perhaps most interestingly, we have shown in \secref{nlcsec} that, for adiabatic modes, a measurement of the non-locally-contributing parity-odd shape with a pole in the total momentum $\kvec = \kvec_1 + \kvec_2 + \kvec_3$ entering the third-order response kernel would point directly to parity violation in the dark-matter sector.}  We find that the leading response terms in both observables are suppressed by only three spatial derivatives, and have also shown explicitly in \appref{pv1loopapp} how such a term arises as a counterterm for the one-loop trispectrum.

As we discussed in \secref{pvisosec}, some particularly interesting effects arise in the presence of multiple fluids, such as CDM and baryons.  First, parity-violating interactions between the two fluids can generate signals that are degenerate with those coming from parity violation in the purely adiabatic sector.  Second, contributions involving the relative velocity $v_I^i$ can be considerably less derivative suppressed, and can have a $1/q$ enhancement in the squeezed limit, even for the equal-time bispectrum of a single tracer (see \secref{isobispsec}).  This is consistent with the equivalence principle, since a long-wavelength relative velocity cannot be removed by a time-dependent spatial translation.

Our rough estimates in \secref{resultssec}, summarized in \tabref{kpvtab}, suggest that some of these signals could be reasonably large.  In particular, we find that analyses of galaxy clustering at low redshifts could be sensitive to $\kpv \sim \mathcal{O}(0.001-1) \unitsk$, while analyses of neutral hydrogen clustering at high redshifts could potentially be sensitive to $\kpv \sim \mathcal{O}(1-20) \unitsk$, largely due to the enhanced relative-velocity contributions.  Interestingly, in the presence of a long-range dark force of the strength recently suggested by \cite{Clini:2026kdj}, we find that the sensitivities to parity violation coming from the relative-velocity terms can be further enhanced by one to two orders of magnitude (see \tabref{kpvdarkforcetab}).  We stress that the parity-odd stochastic terms are themselves genuine signals of parity violation, and in fact could be among the most promising contributions to look for at low redshifts, particularly in multi-tracer analyses.  Furthermore, we find that there can be a large range of values of $\kpv$ for which parity violation could be observable in parity-odd correlation functions while having a negligible effect on existing analyses of parity-even observables.

While a better understanding of the expected sizes of these signals will ultimately require studying specific microscopic models of parity violation, we believe that our results motivate more detailed forecasts, and most importantly, direct searches for late-time parity violation in current and upcoming large-scale structure datasets.

%
\section*{Acknowledgments} 
M.L. would like to acknowledge the organizers and participants of the Galaxies meet QCD workshop at ETH Zurich for stimulating conversations, and G. D'Amico, P. Zhang, and E. Salvioni for insightful discussions during the course of this work. 

%
%
\begin{appendix}

%
%
\section{Parity violation in the one-loop trispectrum} \label{pv1loopapp}

As is expected in the EFT of LSS, higher-derivative bias terms should renormalize the UV limits of loop diagrams.  Thus, the higher-derivative parity-violating terms that we found should renormalize the UV limits of parity-violating loop diagrams.  While we leave a full UV matching to future work, here we show that our expectations indeed seem supported.  

First, consider the following parity-violating term in the bias expansion
\be
\delta_t \supset \frac{c_5}{\kpv}\epsilon^{ijk} \delta \, r^{il}(\partial_l r^{jm} ) ( r^{km } - p^{km} )  \ .
\ee
Since $r^{ij}_{(1)} = p^{ij}_{(1)}$, the leading contribution from this operator is at fifth order, and is given by
\be \label{deltat5term}
\delta_t^{(5)} \supset \frac{c_5}{\kpv}\epsilon^{ijk} \delta^{(1)} \, r^{il}_{(1)} (\partial_l r^{jm}_{(1)} ) ( r^{km }_{(2)} - p^{km}_{(2)} )  \ .
\ee
Using that in the EdS approximation
\be 
r^{km}_{(2)} - p^{km}_{(2)} = \frac{2}{7} \frac{\partial_k \partial_m}{\partial^2} \left( ( \delta^{(1)})^2 - r^{ij}_{(1)} r^{ij}_{(1)} \right)  \ , 
\ee
and writing the inverse Laplacian using its Green's function $G( \xvec - \yvec) = -1 / (4 \pi |\xvec - \yvec|)$, we have (dropping the perturbative orders, since all fields are first order now)
\be
\delta_t^{(5)} ( \xvec )  \supset \frac{2 c_5}{7 \kpv}\epsilon^{ijk} \delta ( \xvec) \, r^{il} ( \xvec)  \partial_l r^{jm} ( \xvec)  \int d^3 y \, \partial_k \partial_m G(\xvec - \yvec) \left(  \delta( \yvec)^2  - r^{ab} ( \yvec) r^{ab} ( \yvec) \right) \ . 
\ee
Now taking the $\delta(\xvec)$ and one factor in each term under the integral to be short modes (denoted by ${}_s$), and averaging over the short modes, we have
\be
\langle \delta_t^{(5)} ( \xvec ) \rangle_s  \supset \frac{4 c_5}{7 \kpv}\epsilon^{ijk} \, r^{il} ( \xvec)  \partial_l r^{jm} ( \xvec)  \int d^3 y \, \partial_k \partial_m G(\xvec - \yvec) \left( \langle \delta_s ( \xvec) \delta_s(\yvec) \rangle \delta( \yvec)  - \langle \delta_s (\xvec) r^{ab}_s ( \yvec)\rangle r^{ab} ( \yvec) \right) \ . 
\ee
These are actually the only contractions that survive in the UV.  Indeed, contractions which leave the overall $\delta ( \xvec )$ uncontracted would have to produce a parity-odd scalar constructed from only two remaining long modes, which is impossible by rotational invariance.  Contracting $\delta ( \xvec )$ with $\partial_l r^{jm} ( \xvec )$ vanishes by isotropy, while contracting it with $r^{il} ( \xvec )$ gives a factor proportional to $\delta_K^{il}$, which gives zero since $\partial_i r^{jm}$ is symmetric under $i \leftrightarrow j$.

Now, using locality, we can Taylor expand the long modes around $\yvec = \xvec$ to get
\be \label{localexp}
r^{ab} ( \yvec ) = r^{ab} ( \xvec ) + ( y -x)^c \partial_c r^{ab} ( \xvec ) + \frac{1}{2} (y - x)^c (y-x)^d \partial_c \partial_d r^{ab} ( \xvec ) + \dots  \ .
\ee
At zero derivatives in the expansion of \eqn{localexp}, this gives
\begin{align}
\begin{split} \label{delta5uv0}
\langle \delta_t^{(5)} ( \xvec ) \rangle_s^{(0)}  & \supset \frac{4 c_5}{7 \kpv}\epsilon^{ijk} \, r^{il} ( \xvec)  \partial_l r^{jm} ( \xvec) \Bigg[ \delta( \xvec) \int d^3 y \, \partial_k \partial_m G(\xvec - \yvec) \langle \delta_s ( \xvec) \delta_s(\yvec) \rangle   \\
& \hspace{1in} -  r^{ab} ( \xvec) \int d^3 y \, \partial_k \partial_m G(\xvec - \yvec) \langle \delta_s (\xvec) r^{ab}_s ( \yvec)\rangle     \Bigg]  \ . 
\end{split}
\end{align}
Now, by homogeneity and isotropy, we must have 
\be
\int d^3 y \, \partial_k \partial_m G(\xvec - \yvec) \langle \delta_s (\xvec) r^{ab}_s ( \yvec)\rangle  = A \delta_K^{km} \delta_K^{ab} + B ( \delta_K^{ka} \delta_K^{mb} + \delta_{K}^{kb} \delta_K^{ma} ) 
\ee
where $A$ and $B$ are integrals over the short-mode power spectrum.  Plugging this into \eqn{delta5uv0} we have
\begin{align}
\begin{split} \label{delta5uv01}
\langle \delta_t^{(5)} ( \xvec ) \rangle_s^{(0)}  & \supset \frac{4 c_5}{7 \kpv}\epsilon^{ijk} \, r^{il} ( \xvec)  \partial_l r^{jm} ( \xvec) \left[ \delta( \xvec) \delta_K^{km} ( 3 A +2 B)   -  ( A \delta_K^{km} \delta ( \xvec) + 2 B  r^{km}   (\xvec) )    \right]  \ , 
\end{split}
\end{align}
which is zero because of the $\epsilon^{ijk}$.  

Next, the terms linear in $\yvec - \xvec$ in \eqn{localexp} vanish since the integrands are odd under $\yvec - \xvec \rightarrow - ( \yvec - \xvec )$, and the second-order terms give
\begin{align}
\begin{split} \label{delta5uv2}
\langle \delta_t^{(5)} ( \xvec ) \rangle_s^{(2)} & \supset \frac{2 c_5}{7 \kpv} \epsilon^{ijk} \, r^{il} ( \xvec ) \partial_l r^{jm} ( \xvec ) \int d^3 y \, (y-x)^c (y-x)^d \partial_k \partial_m G( \xvec - \yvec ) \\
& \quad \times \left[ \langle \delta_s ( \xvec ) \delta_s ( \yvec ) \rangle \partial_c \partial_d \delta ( \xvec ) - \langle \delta_s ( \xvec ) r_s^{ab} ( \yvec ) \rangle \partial_c \partial_d r^{ab} ( \xvec ) \right] \ .
\end{split}
\end{align}
Again, by homogeneity and isotropy, the integrals in \eqn{delta5uv2} must be proportional to all possible contractions of Kronecker deltas.  Since $\partial_c \partial_d r^{ab}$ is totally symmetric in its four indices, and $\partial_k \partial_m \delta = \partial^2 r^{km}$, there are only two possible terms, i.e.
\be
\langle \delta_t^{(5)} ( \xvec ) \rangle_s^{(2)} \supset \frac{2 c_5}{7 \kpv} \epsilon^{ijk} \, r^{il} \partial_l r^{jm} \left[ C \delta_K^{km} \partial^2 \delta + D \partial^2 r^{km} \right] \ ,
\ee
where $C$ and $D$ are integrals over the short-mode power spectrum with dimensions of length squared.  The first term again vanishes because of the contraction with $\epsilon^{ijk}$, leaving
\be
\langle \delta_t^{(5)} ( \xvec ) \rangle_s^{(2)} \supset \frac{2 c_5 D}{7 \kpv} \epsilon^{ijk} \, r^{il} (\partial_l r^{jm}) \partial^2 r^{km} \ ,
\ee
which is precisely the form of the counterterm in \eqn{poadia}.  Explicitly the coefficient $D$ is given by, defining $\vec r \equiv \yvec - \xvec$, 
\begin{align}
\begin{split}
D ={}& \frac{3}{2} \left( \hat p^k \hat p^m - \frac{1}{3} \delta_K^{km} \right) \int d^3 r \, ( \vec r \cdot \hat p )^2 \partial_k \partial_m G ( \vec r ) \\
& \hspace{1in} \times \left[ \langle \delta_s ( \xvec ) \delta_s ( \xvec + \vec r ) \rangle - \hat p^a \hat p^b \langle \delta_s ( \xvec ) r_s^{ab} ( \xvec + \vec r ) \rangle \right] \ .
\end{split}
\end{align}
Then, using
\be
\left( \hat p^k \hat p^m - \frac{1}{3} \delta_K^{km} \right) \partial_k \partial_m G ( \vec r ) = \frac{1 - 3 (\hat p \cdot \hat r )^2}{4 \pi r^3} \ ,
\ee
and doing the angular integration over $d^2 r$, we obtain
\be
D = - \frac{24}{35} \int_{0}^\infty dr  \, r \langle \delta_s ( \xvec ) \delta_s ( \xvec + \vec r) \rangle = - \frac{24}{35} \int_{\qvec} \frac{P_{11,s} ( q ) }{q^2} \ .
\ee
Thus, this coefficient is simply the UV loop.  It has units of $k^{-2}$, and since this was generated purely by the matter loops, we can expect that it is suppressed by the non-linear scale, i.e.
\be
D = \frac{d_1}{\knl^2} \ . 
\ee
So indeed, the fifth-order operator \eqn{deltat5term} evaluated in the one-loop UV limit has a term that is renormalized by our higher-derivative parity-violating term \eqn{poadia}.  This naturally suppresses our term \eqn{poadia} by $1 / (\kpv \knl^2)$, and is another way to understand our argument about the suppression in \secref{introsec}.  

As one further example of a parity-violating loop, consider the following semi-stochastic-type loop generated by\footnote{At fourth order, this is equivalent to the operator in Eq.~(55) of \cite{Cabass:2022oap}, with $c_4 / \kpv = 5 b_1^{(4)} R_{\rm PO} / 2$. }
\be
\delta_t \supset \frac{c_4}{\kpv} \epsilon^{ijk} r^{il} ( r^{lj} - p^{lj} ) \partial_k \delta \ .
\ee
 Evaluating at fourth order, and again using the EdS approximation, we have
\be
\delta_t^{(4)} \supset \frac{2 c_4}{7 \kpv} \epsilon^{ijk} r^{il}_{(1)} \left[ \frac{\partial_l \partial_j}{\partial^2} \left( (\delta^{(1)})^2 - r^{ab}_{(1)} r^{ab}_{(1)} \right) \right] \partial_k \delta^{(1)} \ ,
\ee
where all fields on the right-hand side are linear.  The corresponding symmetrized kernel is
\begin{align}
\begin{split}
K_{t,-}^{(4)} ( \kvec_1 , \kvec_2 , \kvec_3 , \kvec_4 ) ={}& \frac{2 i c_4}{7 \kpv} \operatorname*{sym}_{\{\kvec_1 , \dots , \kvec_4\}} \epsilon^{ijk} k_1^i (k_2 + k_3)^j k_4^k  \frac{\kvec_1 \cdot ( \kvec_2 + \kvec_3 )}{k_1^2 | \kvec_2 + \kvec_3 |^2} \left[ 1 - \frac{( \kvec_2 \cdot \kvec_3 )^2}{k_2^2 k_3^2} \right] \ .
\end{split}
\end{align}
This term could contribute to two types of one-loop diagrams in real space
\begin{align} \label{trisploopexpressions}
& T^{t,(I)}_{4211, -} \supset 24 P_{11}(k_3) P_{11}(k_4) K_1^{t} ( \kvec_3 ) K_1^{t} ( \kvec_4 ) \int_{\qvec} P_{11}(q) P_{11}( | \kvec_2 - \qvec | )  \\
& \hspace{1.5in} \times K_{t,-}^{(4)}( - \kvec_3 , - \kvec_4 , - \qvec , - \kvec_2 + \qvec  ) K_2^{t} ( \qvec , \kvec_2 - \qvec ) + \text{ 11 perms.} \ , \nonumber \\
& T^{t,(II)}_{4211, -} \supset 24 P_{11}(k_3) P_{11}(k_4) P_{11}( | \kvec_2 + \kvec_4 | ) K_1^{t} ( \kvec_3 ) K_1^{t} ( \kvec_4 ) K_2^{t} ( - \kvec_4 , \kvec_2 + \kvec_4 ) \nonumber \\
& \hspace{1.5in} \times \int_{\qvec} P_{11}(q) K_{t,-}^{(4)}( - \kvec_3 , - \kvec_2 - \kvec_4 , \qvec , - \qvec ) + \text{ 23 perms.}  \nonumber  \ . 
\end{align}
Immediately, we can see that $T^{t,(II)}_{4211, -} $ vanishes identically.  Plugging in $-\kvec_2 - \kvec_4 = \kvec_1 + \kvec_3$, $T^{t,(II)}_{4211, -} $ contains the integral
\be
\int_{\qvec} P_{11}(q) K_{t,-}^{(4)}( - \kvec_3 , \kvec_1 + \kvec_3 , \qvec , - \qvec ) \ ,
\ee
which is only a function of $\kvec_1 $ and $\kvec_3$.  Since there is no way to make a non-zero contraction of two vectors with $\epsilon^{ijk}$, this term must be zero.  Thus, in real space, parity violation cannot contribute through the exchange diagram with a loop connected to one of the vertices (Eq. (54) of \cite{Cabass:2022oap}).  The other diagram, $T^{t,(I)}_{4211, -}$, need not be zero, since the integral over $d^3 q$ is a function of three different wave vectors.  Since it contains two external factors of $P_{11}$, the UV limit is of the form of our {local} semi-stochastic terms \eqn{tminass2}, of which there are two possible shapes \eqn{ss1term2}.

%
%
\section{{Parity-violating stochastic terms in the trispectrum}} \label{pvstochapp}

In this Appendix, we derive a basis for {the leading local parity-violating stochastic and semi-stochastic contributions to the tree-level trispectrum in real space.}  In particular, we are interested in computing the parity-odd stochastic and semi-stochastic terms in 
\be \label{scalarins}
\langle \delta_t ( \kvec_1 ) \delta_t ( \kvec_2 ) \delta_t ( \kvec_3) \delta_t ( \kvec_4) \rangle \ , 
\ee
which is made from \emph{insertions of scalar operators} at each of the external momenta $\{ \kvec_1 , \kvec_2 , \kvec_3, \kvec_4\}$.  To find all of the possible forms, we will proceed in two steps.  First, we will find all of the forms whose \emph{final expression} is a scalar.  At the end of this stage, we could have more functional forms than can come from \eqn{scalarins}, because that list could include insertions of non-scalar operators at the external momenta, for example
\be
\langle A^{ij} ( \kvec_1 ) B^{jk} ( \kvec_2 ) C^{kl} ( \kvec_3) D^{li} ( \kvec_4) \rangle  \ .
\ee
The list of expressions at this stage is thus larger than or equivalent to the list that can come from \eqn{scalarins}.  In a second step, by explicit construction, we will show that all of the shapes that we find in the first step are constructible with scalar insertions, thus proving that the two bases are equivalent (up to the order that we work).  

We now construct, at lowest order in derivatives, the most general parity-odd scalar functions that can be built out of contractions of the external wave vectors and long modes with $\delta_K^{ij}$ and $\epsilon^{ijk}$, in a local derivative expansion.  In particular, the functions need to be non-zero after symmetrizing over   $\{ \kvec_1 , \kvec_2 , \kvec_3, \kvec_4\}$ and setting $\kvec_4 = - \kvec_1 - \kvec_2 - \kvec_3$.  The building blocks are the set of external momenta $\{ \kvec_1 , \kvec_2 , \kvec_3, \kvec_4\}$, and for the semi-stochastic terms, the long modes through the tidal tensor, which can appear as
\be
\frac{q^i q^jP_{11} ( q )}{q^2}  \ , 
\ee
where $\qvec$ can be either the external wavenumbers $\{ \kvec_1 , \kvec_2 , \kvec_3, \kvec_4\}$ ($P_{11}$ on an external leg), or a sum of two external wavenumbers $\kvec_a + \kvec_b$ ($P_{11}$ on an internal leg).  All indices can be contracted with $\delta_K^{ij}$ or $\epsilon^{ijk}$.  Because of isotropy and momentum conservation, the final answer must be proportional to $i \epsilon^{ijk} k_1^i k_2^j k_3^k$, as in \eqn{taudef}.  Thus, we can focus on the allowed functions $\tau ( \kvec_1 , \kvec_2 , \kvec_3 , \kvec_4)$, which must be parity even and real.  Furthermore, since $i \epsilon^{ijk} k_1^i k_2^j k_3^k$ is anti-symmetric under exchange of any two of the $\{ \kvec_1 , \kvec_2 , \kvec_3, \kvec_4\}$, only the part of $\tau ( \kvec_1 , \kvec_2 , \kvec_3 , \kvec_4)$ that is anti-symmetric under exchange of any two of the $\{ \kvec_1 , \kvec_2 , \kvec_3, \kvec_4\}$ contributes after symmetrization (we will call this \emph{totally antisymmetric} going forward).  When looking for the non-zero functional forms of the stochastic terms, we can therefore assume that $\tau ( \kvec_1 , \kvec_2 , \kvec_3 , \kvec_4)$ is totally antisymmetric without loss of generality.  

%
%
\subsection{Pure stochastic terms}
We start with the purely stochastic term $T_{-,A}^{\rm stoch}$ from \eqn{pvafull} which we can write as
\be \label{taustoch}
T_{-,A}^{\rm stoch} = \frac{i}{\kpv \knl^2 \bar n_t^3}  \operatorname*{sym}_{\{\kvec_1 , \dots , \kvec_4\}}  \epsilon^{ijk} k_1^i k_2^j k_3^k \, \tau^{\rm stoch} ( \kvec_1 , \kvec_2 , \kvec_3 , \kvec_4 ) \ . 
\ee
 We will now increase the overall scaling in $k_i$ of $\tau^{\rm stoch}$ to find the first non-zero scaling.  First of all, because of rotation invariance, $\tau^{\rm stoch}$ cannot scale with odd powers of the $\{ \kvec_1 , \kvec_2 , \kvec_3, \kvec_4\}$.  Then, $\tau^{\rm stoch} \sim \mathcal{O}(k^0)$ is obviously symmetric under exchange of any two momenta, so this contributes zero.  At $\tau^{\rm stoch} \sim \mathcal{O}(k^2)$, the only invariants that it can depend on are $\kvec_a \cdot \kvec_a$ or $\kvec_a \cdot \kvec_b$ for $a \neq b$, each of which is symmetric under exchanging some set of two momenta, so that contribution is zero.  Next, at $\tau^{\rm stoch} \sim \mathcal{O}(k^4)$, the complete list of invariants is
\be
\left\{k_a^4 , k_a^2 k_b^2 , k_a^2 ( \kvec_a \cdot \kvec_b) , k_a^2 ( \kvec_b \cdot \kvec_c) , ( \kvec_a \cdot \kvec_b)^2 , (\kvec_a \cdot \kvec_b) ( \kvec_a \cdot \kvec_c) , (\kvec_a \cdot \kvec_b ) ( \kvec_c \cdot \kvec_d)   \right\} \ ,
\ee
for $a \neq b \neq c \neq d$.  All of these terms are invariant under the exchange of some two momenta, so all of them contribute zero to \eqn{taustoch}.   Thus, the first order that can be non-zero is $\tau^{\rm stoch} \sim \mathcal{O}(k^6)$.

To find how many independent functional forms there are at $\tau^{\rm stoch} \sim \mathcal{O}(k^6)$, we can use momentum conservation $\kvec_4 = - \kvec_1 - \kvec_2 - \kvec_3$ and use a basis of rotationally invariant kinematic invariants, which we can take to be
\be \label{scalarbasis}
k_1^2 \ , \quad k_2^2 \ , \quad k_3^2 \ , \quad \kvec_1 \cdot \kvec_2 \ , \quad \kvec_1 \cdot \kvec_3 \ , \quad \kvec_2 \cdot \kvec_3 \ ,
\ee
to write
\begin{align}
\begin{split} \label{bartaustoch}
\bar \tau^{\rm stoch} ( \kvec_1 , \kvec_2 , \kvec_3) & \equiv \tau^{\rm stoch} ( \kvec_1 , \kvec_2 , \kvec_3 , - \kvec_1 - \kvec_2 - \kvec_3 ) \\
& = \sum_{\{n_a\}_{=3}} T_{n_1  n_2  n_3  n_4 n_5  n_6 } (k_1^2)^{n_1} (k_2^2 )^{n_2} (k_3^2 )^{n_3} (\kvec_1 \cdot \kvec_2 )^{n_4} ( \kvec_1 \cdot \kvec_3 )^{n_5} (\kvec_2 \cdot \kvec_3)^{n_6}  \ ,
\end{split}
\end{align}
where the notation $\{n_a\}_{=3}$ means the set of all $\{n_1 , n_2 , n_3 , n_4, n_5 , n_6 \}$ such that $n_1 + n_2 + n_3 + n_4 + n_5 + n_6  = 3$, and the $T_{n_1  n_2  n_3  n_4 n_5  n_6 } $ are constant coefficients.  There are a total of 56 terms in the sum.  Now, since the original $\tau^{\rm stoch}$ must be anti-symmetric when exchanging any two momenta, we must have 
\begin{align}
\begin{split} \label{taubarstocsym}
\bar \tau^{\rm stoch} ( \kvec_2 , \kvec_1 , \kvec_3)  & = - \bar \tau^{\rm stoch} ( \kvec_1 , \kvec_2 , \kvec_3) \\
\bar \tau^{\rm stoch} ( \kvec_1 , \kvec_3 , \kvec_2)  & = - \bar \tau^{\rm stoch} ( \kvec_1 , \kvec_2 , \kvec_3)  \\
\bar \tau^{\rm stoch} ( \kvec_1 , \kvec_2 , -\kvec_1-\kvec_2 - \kvec_3)  & = - \bar \tau^{\rm stoch} ( \kvec_1 , \kvec_2 , \kvec_3) \ . 
\end{split}
\end{align}
Imposing \eqn{taubarstocsym} on \eqn{bartaustoch} gives a set of linear constraints on the coefficients $T_{n_1  n_2  n_3  n_4 n_5  n_6 } $, which one can check is rank 54.  This means that there are two linearly independent shapes at this order, which we can take to be
\be
\tau^{\rm stoch} ( \kvec_1 , \kvec_2 , \kvec_3 , \kvec_4 ) = \frac{1}{\knl^6}   \operatorname*{anti}_{\{\kvec_1 , \dots , \kvec_4\}}  \left( c_1^{\rm stoch} (\kvec_1 \cdot \kvec_2)^2 (\kvec_1 \cdot \kvec_3) + c_2^{\rm stoch} k_1^2 k_2^2 ( \kvec_1 \cdot \kvec_3)  \right) \ . 
\ee
where we have defined the antisymmetrization operator
\be
\operatorname*{anti}_A  f(a_1 , \dots , a_n) = \frac{1}{n!}  \sum_{\sigma \in S_n}  \text{sign}(\sigma)  f( a_{\sigma(1)}, \dots , a_{\sigma(n)} ) \ , 
\ee
for a set $A = \{a_1 , \dots , a_n \}$ with $n$ elements, where $S_n$ is the permutation group of $n$ elements.

These two shapes can be realized with scalar insertions from the following correlations
\be
\frac{1}{\kpv \knl^8} \langle X ( \xvec_1 ) X(\xvec_2 ) X ( \xvec_3) \left( \epsilon^{ijk} ( \partial_i \partial_l \partial_m \partial_n X ( \xvec_4) ) ( \partial_j \partial_l \partial_m X(\xvec_4) ) (\partial_k \partial_n X ( \xvec_4)) \right) \rangle 
\ee
and
\be
\frac{1}{\kpv \knl^8} \langle X ( \xvec_1 ) X(\xvec_2 ) X ( \xvec_3) \left( \epsilon^{ijk} ( \partial_i \partial_l \partial^2 X ( \xvec_4) ) ( \partial_j \partial^2 X(\xvec_4) ) (\partial_k \partial_l X ( \xvec_4)) \right) \rangle 
\ee
where we can take $X$ to be a Gaussian stochastic field with correlation \eqn{stochx}.  Thus, we have shown the two most general {local} contributions to $T_{-,A}^{\rm stoch} $ at order $\mathcal{O}(k^9)$.  

%
\subsection{Semi-stochastic terms with one $P_{11}$} 

Naively, there could be two types of contributions with one factor of $P_{11}$: the first is $P_{11}$ evaluated on an external momentum $P_{11} ( k_a)$, and the second is $P_{11}$ evaluated at the sum of two external momenta $P_{11} ( | \kvec_a + \kvec_b| )$ for $a \neq b$.  Below, we will show that the second possibility is not possible, so we start with the first possibility. 

To find the contribution with the least number of derivatives, we use the tidal tensor $r_A^{ij}$ for the long modes.  In this case, the most general {local} form of $T^{\text{ss},1}_{-,A}$ from \eqn{tminass1} is
\be
T^{\text{ss},1}_{-,A} = \frac{i}{\kpv \bar n_t^2}  \operatorname*{sym}_{\{\kvec_1 , \dots , \kvec_4\}}  \epsilon^{ijk} k_1^i k_2^j   \frac{k_3^k k_3^l P_{11} ( k_3 ) }{k_3^2}\,  \tau^l_{\text{ss},1} ( \kvec_1 , \kvec_2 , \kvec_3 , \kvec_4 ) \ ,
\ee
where without loss of generality we have chosen $\kvec_3$ to be the wave vector of the long mode (the case of $\kvec_4$ being the long mode is included in the symmetrization).  With the long-mode fixed to $\kvec_3$, we need $k_3^l \tau^l_{\text{ss},1} ( \kvec_1 , \kvec_2 , \kvec_3 , \kvec_4 )$ to be antisymmetric under the exchange of any of the $\{ \kvec_1 , \kvec_2 , \kvec_4\}$.  Similar to what we did above, we can define
\be \label{bartauss1}
 \bar \tau_{\text{ss},1} ( \kvec_1 , \kvec_2 , \kvec_3 ) \equiv k_3^l \tau^l_{\text{ss},1} ( \kvec_1 , \kvec_2 , \kvec_3 , -\kvec_1 - \kvec_2 -\kvec_3)
\ee
in which case we must have
\begin{align}
 \bar \tau_{\text{ss},1} ( \kvec_2 , \kvec_1 , \kvec_3 )  & = -  \bar \tau_{\text{ss},1} ( \kvec_1 , \kvec_2 , \kvec_3 )  \ , \label{bartaucond1} \\
  \bar \tau_{\text{ss},1} ( \kvec_1 , - \kvec_1 - \kvec_2 - \kvec_3 , \kvec_3 )  & = -  \bar \tau_{\text{ss},1} ( \kvec_1 , \kvec_2 , \kvec_3 )  \ .  \label{bartaucond2}
\end{align}
We will again work with the rotationally invariant scalar invariants \eqn{scalarbasis}.  Rotation invariance means that $ \bar \tau_{\text{ss},1} $ cannot scale like an odd power of $k_a$.  From the definition \eqn{bartauss1}, there is no $\bar \tau_{\text{ss},1}  \sim \mathcal{O}(k^0)$.  At $\bar \tau_{\text{ss},1}  \sim \mathcal{O}(k^2)$, we can have
\be
\bar \tau_{\text{ss},1} ( \kvec_1 , \kvec_2 , \kvec_3 ) = \frac{1}{\knl^2}  \left(a\, k_3^2 + b \,  \kvec_3 \cdot \kvec_1 + c \, \kvec_3 \cdot \kvec_2 \right) \ ,
\ee
but \eqn{bartaucond1} implies that $a = 0$ and $c = -b$.  Further imposing \eqn{bartaucond2} gives
\be
b \kvec_3 \cdot ( 3 \kvec_1 + \kvec_3) = 0 \ ,
\ee
which implies $ b = 0$.  Thus the first order that can possibly be non-zero is $\bar \tau_{\text{ss},1} \sim \mathcal{O}(k^4)$.  

To find the possible shapes at $\bar \tau_{\text{ss},1} \sim \mathcal{O}(k^4)$, we again expand in invariants, taking into account that there must be at least one factor of $\kvec_3$
\be
\bar \tau_{\text{ss},1}  ( \kvec_1 , \kvec_2 , \kvec_3) = \sum_{S_{\text{ss},1}}  B_{n_1  n_2  n_3  n_4 n_5  n_6 } (k_1^2)^{n_1} (k_2^2 )^{n_2} (k_3^2 )^{n_3} (\kvec_1 \cdot \kvec_2 )^{n_4} ( \kvec_1 \cdot \kvec_3 )^{n_5} (\kvec_2 \cdot \kvec_3)^{n_6}  \ , 
\ee
where $S_{\text{ss},1}$ is the set of all $\{n_1 , n_2 , n_3 , n_4, n_5 , n_6 \}$ such that $n_1 + n_2 + n_3 + n_4 + n_5 + n_6  = 2$ and $n_3 + n_5 + n_6 \geq 1$.  There are 15 such combinations.  We then impose \eqn{bartaucond1} and \eqn{bartaucond2} on the coefficients  $B_{n_1  n_2  n_3  n_4 n_5  n_6 } $, finding rank 14, so there is one independent linear combination
\begin{align}
\begin{split} \label{ss1term}
\bar\tau_{\text{ss},1}(\kvec_1,\kvec_2,\kvec_3)
=\frac{c_{\text{ss},1}}{\knl^4}\Big[
&\kvec_3\cdot(\kvec_1+\kvec_2)(k_1^2-k_2^2)+\kvec_3\cdot(\kvec_1+\kvec_3)
\big(|\kvec_1+\kvec_2+\kvec_3|^2-k_2^2\big)
\\
&+\kvec_3\cdot(\kvec_2+\kvec_3)
\big(k_1^2-|\kvec_1+\kvec_2+\kvec_3|^2\big)
\Big] \ .
\end{split}
\end{align}
This shape can be realized with scalar insertions from the correlation
\be
\frac{1}{\kpv \knl^4 } \langle X( \xvec_1 ) X ( \xvec_2 ) \delta^{(1)}_A  ( \xvec_3) \left( \epsilon^{ijk} r^{kl}_{A,(1)} ( \xvec_4) \partial_l [(\partial_i \partial^2 X ( \xvec_4)) \partial_j X ( \xvec_4)] \right) \rangle  \ ,
\ee
where again $X$ is a Gaussian stochastic field with correlation \eqn{stochx}.  For reference, this contribution can also come from a correlation like 
\be
\frac{1}{\kpv \knl^3 } \langle  \partial_i X^i ( \xvec_1) \partial_j X^j ( \xvec_2) \delta^{(1)}_A ( \xvec_3 )  r^{kl}_{A,(1)} ( \xvec_4) \partial_k \partial_m X^{ml} ( \xvec_4) \rangle
\ee
using the non-Gaussian and parity-odd stochastic correlation
\begin{align}
\langle X^i ( \kvec_1 ) X^j ( \kvec_2) X^{ml} ( \kvec_3 ) \rangle_{\rm PV}' & = \frac{i}{\knl \bar n_t^2}\Big[
c_1 \delta^{ml} \epsilon^{ija} (k_1-k_2)^a
+ c_2 \epsilon^{ijm} (k_1-k_2)^l 
+ c_3 \epsilon^{ijl} (k_1-k_2)^m \nonumber \\
&\qquad
+ c_4 \delta^{ij} \epsilon^{mla} k_3^a
+ c_5 \left(
\delta^{im} \epsilon^{lja}
+ \delta^{jm} \epsilon^{lia}
\right) k_3^a \nonumber
\\
&\qquad
+ c_6 \left(
\delta^{il} \epsilon^{mja}
+ \delta^{jl} \epsilon^{mia}
\right) k_3^a
\Big]
+ \mathcal{O}(k^3) \  .
\end{align}
Here, the correlation between the stochastic fields is determined by isotropy and symmetry in exchanging the fields at $\kvec_1$ and $\kvec_2$.  Parity-odd noise terms in the two-point function were also discussed in \cite{Kurita:2025hmp}.  

Finally, we can exclude the appearance of $P_{11}$ evaluated on the internal exchange line, i.e. a factor of $P_{11} ( | \kvec_a + \kvec_b|)$ for $a \neq b$, in the following way.  First, of all, this form must come from a $2211$ type correlation where the long mode is in a composite operator at two different spatial points, i.e.
\begin{align}
\begin{split} \label{internalline}
& \langle X_1 ( \xvec_1 ) X_2 ( \xvec_2 ) \left( X_3^{ij} ( \xvec_3) r^{ij}_{A,(1)} ( \xvec_3) \right) \left( X_4^{kl}( \xvec_4) r^{kl}_{A,(1)} ( \xvec_4) \right) \rangle  =  \\
& \quad \quad \quad  \langle X_1 ( \xvec_1 ) X_2 ( \xvec_2 ) X_3^{ij} ( \xvec_3) X_4^{kl}( \xvec_4)   \rangle \langle r^{ij}_{A,(1)} ( \xvec_3) r^{kl}_{A ,(1)} ( \xvec_4) \rangle \ .
\end{split}
\end{align}
The most general expression can contain spatial derivatives acting on the $r^{ij}_{A,(1)}$ contracted with more indices on the stochastic fields, but as we will argue below, this will not change our conclusions.
Now, using the cumulant expansion, we can write 
\begin{align}
\begin{split} \label{cumexp}
 \langle X_1 ( \xvec_1 ) X_2 ( \xvec_2 ) X_3^{ij} ( \xvec_3) X_4^{kl}( \xvec_4)   \rangle & = \langle X_1 ( \xvec_1 ) X_2 ( \xvec_2) \rangle \langle X_3^{ij} ( \xvec_3 ) X_4^{kl} ( \xvec_4) \rangle \\
 & + \langle X_1 ( \xvec_1) X_3^{ij} ( \xvec_3) \rangle \langle X_2(\xvec_2) X_4^{kl} ( \xvec_4) \rangle  \\
 & + \langle X_1 ( \xvec_1) X_4^{kl} ( \xvec_4) \rangle \langle X_2 ( \xvec_2 ) X_3^{ij}  ( \xvec_3) \rangle \\
 & +  \langle X_1 ( \xvec_1 ) X_2 ( \xvec_2 ) X_3^{ij} ( \xvec_3) X_4^{kl}( \xvec_4)   \rangle_c \ , 
\end{split}
\end{align}
where the subscript ${}_c$ stands for connected part.  The first term on the right-hand side of \eqn{cumexp} only contributes to the disconnected trispectrum, so we can ignore it.  The last term in \eqn{cumexp} involves the integration of $P_{11}$ in a loop created by the connected stochastic four-point function, and so the functional form is the same as the stochastic terms with no factor of $P_{11}$, and as shown in the previous subsection, these terms start at $\mathcal{O}(k^9)$.  Thus, we can also ignore that contribution and focus on
\be
 \langle r^{ij}_{A,(1)} ( \xvec_3) r^{kl}_{A,(1)} ( \xvec_4) \rangle  \left( \langle X_1 ( \xvec_1) X_3^{ij} ( \xvec_3) \rangle \langle X_2(\xvec_2) X_4^{kl} ( \xvec_4) \rangle +  \langle X_1 ( \xvec_1) X_4^{kl} ( \xvec_4) \rangle \langle X_2 ( \xvec_2 ) X_3^{ij}  ( \xvec_3) \rangle \right) \ .
\ee
Both terms above will have the same form, so we can further focus on the first one, which in Fourier space is
\begin{align}
\begin{split} \label{fsexchange}
& P_{11}(| \kvec_1 + \kvec_3|) \frac{(k_1 + k_3)^i(k_1+k_3)^j}{|\kvec_1 + \kvec_3|^2} \langle X_1 ( \kvec_1 ) X_3^{ij} ( -\kvec_1) \rangle' \\
& \hspace{1in} \times  \frac{(k_1 + k_3)^k (k_1+k_3)^l}{|\kvec_1 + \kvec_3|^2} \langle X_2 ( \kvec_2 ) X_4^{kl} ( -\kvec_2) \rangle' \ . 
\end{split}
\end{align}
Now, because of isotropy, the two point stochastic correlation can be written
\be \label{2indexstoch}
\langle X_1 ( \kvec_1 ) X_3^{ij} ( -\kvec_1) \rangle'  = A_{13}(k_1^2) \delta^{ij}_K + B_{13} ( k_1^2) k_1^i k_1^j + i C_{13} ( k_1^2) \epsilon^{ijk} k_1^k \ .
\ee
Thus, the only possible parity-odd structure can come from the $C_{13} $ term, which however vanishes when it's indices are contracted
\be
(k_1+ k_3)^i (k_1 + k_3)^j \epsilon^{ijk} k_1^k = 0 \ . 
\ee
Thus, any parity-odd contribution with $P_{11}$ on an internal line vanishes.   One could also have considered higher derivatives acting on the $r^{ij}_A$ in \eqn{internalline}.  This would simply add extra powers of $\kvec_1 + \kvec_3$ to \eqn{fsexchange}, but it would not change the fact that the final contraction is zero.   Thus, we have shown the single most general contribution to $T^{\text{ss},1}_{-,A} $ at order $\mathcal{O}(k^5)$, \eqn{ss1term}.

%
\subsection{Semi-stochastic terms with two $P_{11}$}

For the semi-stochastic terms with two factors of $P_{11}$, as above, the $P_{11}$ can be on internal or external lines.  Below, we will show that $P_{11}$ on an internal line does not give a parity-odd contribution, so we focus on the case of both $P_{11}$ on an external line.

To find the contribution with the least number of derivatives, we use the tidal tensor $r_A^{ij}$ for the long modes.  In this case, the most general {local} form of $T^{\text{ss},2}_{-,A}$ from \eqn{tminass2} is
\be
T^{\text{ss},2}_{-,A} = \frac{i}{\kpv \bar n_t}  \operatorname*{sym}_{\{\kvec_1 , \dots , \kvec_4\}}  \epsilon^{ijk} k_3^k   \frac{k_1^i k_1^l P_{11} ( k_1 ) }{k_1^2}   \frac{k_2^j k_2^m P_{11} ( k_2 ) }{k_2^2} \,  \tau^{lm}_{\text{ss},2} ( \kvec_1 , \kvec_2 , \kvec_3 , \kvec_4 ) \ ,
\ee
where without loss of generality we have chosen $\kvec_1$ and $\kvec_2$ to be the wave vector of the long modes.  With the long modes fixed to $\kvec_1$ and $\kvec_2$, we need $k_1^l k_2^m \tau^{lm}_{\text{ss},2} ( \kvec_1 , \kvec_2 , \kvec_3 , \kvec_4 ) $ to be antisymmetric under the exchanges $\kvec_1 \leftrightarrow \kvec_2$ and $\kvec_3 \leftrightarrow \kvec_4$.  Similar to what we did above, we can define
\be \label{bartauss2}
 \bar \tau_{\text{ss},2} ( \kvec_1 , \kvec_2 , \kvec_3 ) \equiv k_1^l k_2^m \tau^{lm}_{\text{ss},2} ( \kvec_1 , \kvec_2 , \kvec_3 ,  -\kvec_1 - \kvec_2 -\kvec_3) \ , 
\ee
in which case we must have
\begin{align}
\bar \tau_{\text{ss},2}(\kvec_2,\kvec_1,\kvec_3)
&= -\bar \tau_{\text{ss},2}(\kvec_1,\kvec_2,\kvec_3)
\ , \label{bartauss2cond1} \\
\bar \tau_{\text{ss},2}
(\kvec_1,\kvec_2,-\kvec_1-\kvec_2-\kvec_3)
&= -\bar \tau_{\text{ss},2}(\kvec_1,\kvec_2,\kvec_3)
\ . \label{bartauss2cond2}
\end{align}
We will again work with the rotationally invariant scalar invariants \eqn{scalarbasis}.  Rotation invariance means that $ \bar \tau_{\text{ss},2} $ cannot scale like an odd power of $k_a$.  From the definition \eqn{bartauss2}, at $\bar \tau_{\text{ss},2}  \sim \mathcal{O}(k^2)$, we can only have $\bar \tau_{\text{ss},2} (\kvec_1,\kvec_2,\kvec_3) \propto  \kvec_1 \cdot \kvec_2$, but this is symmetric under $\kvec_1 \leftrightarrow \kvec_2$, so it does not contribute.  At $\bar \tau_{\text{ss},2}  \sim \mathcal{O}(k^4)$, we can expand in invariants, taking into account that we need at least one factor of $\kvec_1$ and one factor of $\kvec_2$, 
\be
\bar \tau_{\text{ss},2}(\kvec_1,\kvec_2,\kvec_3) = \sum_{S_{\text{ss},2}}  C_{n_1  n_2  n_3  n_4 n_5  n_6 } (k_1^2)^{n_1} (k_2^2 )^{n_2} (k_3^2 )^{n_3} (\kvec_1 \cdot \kvec_2 )^{n_4} ( \kvec_1 \cdot \kvec_3 )^{n_5} (\kvec_2 \cdot \kvec_3)^{n_6} 
\ee
where $S_{\text{ss},2}$ is the set of all $\{n_1 , n_2 , n_3 , n_4, n_5 , n_6 \}$ such that $n_1 + n_2 + n_3 + n_4 + n_5 + n_6  = 2$, $2 n_1 + n_4 + n_5 \geq 1$, and $2 n_2 + n_4 + n_6 \geq 1$.  There are 10 such combinations.  Imposing \eqn{bartauss2cond1} and \eqn{bartauss2cond2} on the coefficients $C_{n_1  n_2  n_3  n_4 n_5  n_6 }$, we find a system of linear equations of rank 8, meaning that we have two independent contributions
\begin{align}
\begin{split} \label{ss1term2}
\bar\tau_{\text{ss},2}(\kvec_1,\kvec_2,\kvec_3)
=\frac{1}{\knl^2}\Big\{
&c_1^{\text{ss},2}(\kvec_1\cdot\kvec_2)
\Big[k_1^2-k_2^2+2(\kvec_1-\kvec_2)\cdot\kvec_3\Big]
\\
&+c_2^{\text{ss},2}
\Big[(k_1^2-k_2^2)(\kvec_1\cdot\kvec_2)
+2k_1^2(\kvec_2\cdot\kvec_3) -2k_2^2(\kvec_1\cdot\kvec_3)\Big]
\Big\} \ .
\end{split}
\end{align}
The shape proportional to $c_1^{\text{ss},2}$ can be produced from the scalar insertion
\be
\frac{1}{\kpv \knl^2} \langle \delta_A^{(1)} (\xvec_1) \delta_A^{(1)}(\xvec_2) X ( \xvec_3) \left( \epsilon^{ijk} r^{il}_{A,(1)} ( \xvec_4) (\partial_j r^{lm}_{A,(1)} ( \xvec_4) ) \partial_k \partial_m X(\xvec_4) \right) \rangle  \ ,
\ee
while the shape proportional to $c_2^{\text{ss},2}$ can be produced from the scalar insertion
\be
\frac{1}{\kpv \knl^2} \langle \delta_A^{(1)} (\xvec_1) \delta_A^{(1)}(\xvec_2) X ( \xvec_3) \left( \epsilon^{ijk} (\partial_i \delta_A^{(1)} ( \xvec_4) ) r^{jl}_{A,(1)} ( \xvec_4 ) \partial_k \partial_l X ( \xvec_4)  \right) \rangle  \ ,
\ee
where again $X$ is a stochastic field with correlation \eqn{stochx}.  

 Finally, we can exclude the appearance of any $P_{11}$ evaluated on an internal exchange line, i.e. a factor of $P_{11} ( | \kvec_a + \kvec_b|)$ for $a \neq b$.  Firstly, this type of term must come from a 2211 type contraction where the long mode is in a composite operator at two different spatial points, i.e.
\begin{align}
\begin{split} \label{ss2p11mid}
\langle \delta^{(1)}_A ( \xvec_1) \left( C_{ijkl} r^{ij}_{A,(1)} ( \xvec_2) r^{kl}_{A,(1)} ( \xvec_2) \right) \left( X_1^{mn} ( \xvec_3) r^{mn}_{A,(1)} ( \xvec_3) \right) X_2 ( \xvec_4) \rangle \ ,
\end{split}
\end{align}
where $C_{ijkl}$ is constant.  The most general expression can contain spatial derivatives acting on the $r^{ij}_{A,(1)}$ contracted with more indices on the coefficients $C$ or the stochastic fields, but as we will argue below, this will not change our conclusions.  The connected part of \eqn{ss2p11mid} in Fourier space reads 
\begin{align}
\begin{split} \label{fsexchange2}
&2 C_{ijkl}
\frac{k_1^i k_1^j}{k_1^2}
\frac{(k_1+k_2)^k (k_1+k_2)^l}{|\kvec_1+\kvec_2|^2}
\frac{(k_1+k_2)^m (k_1+k_2)^n}{|\kvec_1+\kvec_2|^2}
\\
&\qquad\qquad\times
P_{11}(k_1)
P_{11}(|\kvec_1+\kvec_2|)
\langle X_1^{mn}(-\kvec_4) X_2(\kvec_4) \rangle' \ .
\end{split}
\end{align}
Using the parity-odd part of \eqn{2indexstoch} again gives zero for this term.  Thus, the parity-odd contribution with $P_{11}$ on an internal line vanishes.   One could also have considered higher derivatives acting on the $r^{ij}_A$ in \eqn{ss2p11mid}.  This would simply add extra powers of $\kvec_1 + \kvec_2$ or $\kvec_1$ to \eqn{fsexchange2}, but it would not change the fact that the final contraction is zero.   Thus, we have found the two independent contributions to $T^{\text{ss},2}_{-,A} $ at order $\mathcal{O}(k^3)$, \eqn{ss1term2}.

%
%
\section{Dark matter coupled to baryons} \label{baryonsapp}

For concreteness, let us introduce the relevant equations for dark matter coupled to baryons. First, we define the adiabatic and isocurvature perturbations
\be
\delta_A \equiv w_c \delta_c + w_b \delta_b \andd \delta_I \equiv \delta_c - \delta_b \ , 
\ee
and the inverse
\be
\delta_c = \delta_A + w_b \delta_I \andd \delta_b = \delta_A - w_c \delta_I \ , 
\ee
where we used that $w_c + w_b = 1$.  We also have the same definitions for the velocities, so $v^i_I$ is the relative velocity.  We also use the following normalization of the velocity divergence $\theta$
\be
\theta \equiv -  \frac{\partial_i v^i}{a H f} \ . 
\ee
The equations of motion are (see e.g. \cite{Lewandowski:2014rca, Braganca:2020nhv})
\begin{equation}
\label{eomvel2}
\begin{split}
& \dot{\delta}_c  +  a^{-1} \partial_i((1 + \delta_c) v_c^i) = 0 \ ,  \\
&\dot{v}_c^i + H   v^i_c  + a^{-1}\partial_i \Phi    + a^{-1} v^j_c \partial_j v^i_c    = - a^{-1} \frac{\partial_j \tau^{ij}_c }{\bar \rho_c ( 1 + \delta_c )}  + a^{-1} \frac{\gamma^i}{\bar \rho_c ( 1 + \delta_c)}  \ , \\
& \dot{\delta}_b  +  a^{-1} \partial_i((1 + \delta_b) v_b^i) = 0 \ ,  \\
&\dot{v}_b^i + H   v^i_b  + a^{-1}\partial_i \Phi    + a^{-1} v^j_b \partial_j v^i_b    = - a^{-1} \frac{\partial_j \tau^{ij}_b }{\bar \rho_b ( 1 + \delta_b )}  - a^{-1} \frac{\gamma^i}{\bar \rho_b ( 1 + \delta_b)} \ . 
\end{split}
\end{equation}
where
\be
a^{-2} \partial^2 \Phi = \frac{3}{2} \om H^2 \delta_A \ . 
\ee

Assuming adiabatic initial conditions, we can write the linear solutions as the product of transfer functions and the initial curvature perturbation $\zeta ( \kvec)$ from inflation
\be \label{transferfndef}
\delta^{(1)}_{c}  ( \kvec , a ) = T_{c} ( k , a ) \zeta ( \kvec ) \andd \delta^{(1)}_{b}  ( \kvec , a ) = T_{b} ( k , a ) \zeta ( \kvec )  \ , 
\ee
and the curvature perturbation satisfies 
\be
P_{\zeta} ( k ) = \frac{2 \pi^2}{k^3} A_s \left(  \frac{k}{k_0} \right)^{n_s - 1} \ , 
\ee
where $A_s$ is the scalar amplitude and $n_s$ is the scalar tilt.  Because \eqn{transferfndef} is linear in the transfer functions, we can also define the adiabatic and isocurvature transfer functions
\be \label{tatidef}
T_A ( k , a ) \equiv w_c T_c ( k , a)  + w_b T_b (k,a) \andd T_I ( k , a)  \equiv T_c (k,a) - T_b ( k , a  ) \ , 
\ee
such that 
\be \label{transferfndefai}
\delta^{(1)}_{A}  ( \kvec , a ) = T_{A} ( k , a ) \zeta ( \kvec ) \andd \delta^{(1)}_{I}  ( \kvec , a ) = T_{I} ( k , a ) \zeta ( \kvec )  \ . 
\ee

%
\section{Parameter estimations} \label{estapp}

%
\subsection{Basic parameter estimation}

Suppose we have some measured data $D_i$ that is well described by 
\be \label{dataexp}
D_i = \mathcal{T}_i^{(0)} + g_{\rm true} \mathcal{T}_i^{(1)} + \epsilon_i \ ,
\ee
where $\mathcal{T}_i^{(0)}$ and $\mathcal{T}_i^{(1)}$ are known templates, $g_{\rm true}$ is the true value of an unknown parameter, and $\epsilon_i$ is Gaussian noise satisfying $\langle \epsilon_i \rangle = 0$ and $ \langle \epsilon_i \epsilon_j \rangle = \sigma_i^2 \delta_{ij}$.  
We assume independent errors with known variances that do not depend on $g$. 

For a candidate value $g$, the theory prediction is
\be
\mathcal{T}_i(g) = \mathcal{T}_i^{(0)} + g \mathcal{T}_i^{(1)} \ ,
\ee
and the residual with respect to the data is
\be
D_i - \mathcal{T}_i(g) = (g_{\rm true} - g) \mathcal{T}_i^{(1)} + \epsilon_i \ .
\ee
We can estimate $g$ by minimizing the $\chi^2$ between the data and the theory prediction
\be
\chi^2(g) =
\sum_i \frac{(D_i - \mathcal{T}_i(g) )^2}{\sigma_i^2}
\ ,
\ee
holding the observed data fixed. Differentiating gives
\be
\frac{\partial \chi^2}{\partial g}
=
-2 \sum_i
\frac{\mathcal{T}_i^{(1)} (D_i - \mathcal{T}_i(g) )}{\sigma_i^2}
\ .
\ee
Setting this derivative to zero, we obtain the best-fit estimator
\be
\hat g =
 \left[ \sum_i \frac{(\mathcal{T}_i^{(1)})^2}{\sigma_i^2} \right]^{-1}  \sum_i
\frac{\mathcal{T}_i^{(1)} (D_i - \mathcal{T}_i^{(0)})}{\sigma_i^2}
\ ,
\ee
and substituting the expression for the data \eqn{dataexp} gives
\be
\hat g =
g_{\rm true}
+
\left[ \sum_i \frac{(\mathcal{T}_i^{(1)})^2 }{ \sigma_i^2} \right]^{-1} \sum_i \frac{ \mathcal{T}_i^{(1)} \epsilon_i }{ \sigma_i^2}
\ .
\ee
Thus, averaging over noise realizations, we find that the mean of the estimator is the truth
\be
\langle \hat g \rangle = g_{\rm true} \ ,
\ee
and the variance of the estimator is given by
\begin{align}
\begin{split}
\sigma_g^2
&\equiv \left\langle (\hat g - g_{\rm true})^2 \right\rangle =
 \left[
\sum_i \frac{ (\mathcal{T}_i^{(1)})^2 }{ \sigma_i^2}
\right]^{-2} \sum_{i,j}
\frac{\mathcal{T}_i^{(1)} \mathcal{T}_j^{(1)}}{\sigma_i^2 \sigma_j^2}
\langle \epsilon_i \epsilon_j \rangle =
\left[
\sum_i \frac{(\mathcal{T}_i^{(1)})^2}{\sigma_i^2}
\right]^{-1}
\ .
\end{split}
\end{align}
The expected significance of the additional signal, relative to $g=0$, is therefore
\be ( S/N )^2 ( g )  = \sum_i \frac{( g \mathcal{T}^{(1)}_i)^2 }{\sigma_i^2} = 
\frac{g^2}{\sigma_g^2} \ ,
\ee
and so is given by the signal-to-noise of the theoretical template $g \mathcal{T}^{(1)}_i$, which is just the size of $g^2$ compared with the variance $\sigma^2_g$ (which may depend on $\mathcal{T}_i^{(0)}$ through the covariance, for example). 

For most of our examples in this work, we have $g = 1/\kpv$. The expected significance becomes
\be
\frac{g}{\sigma_g}
=
\frac{1}{\kpv \sigma_g}
=
\frac{1}{\kpv}
\left[
\sum_i \frac{(\mathcal{T}_i^{(1)})^2}{\sigma_i^2}
\right]^{1/2}
\ .
\ee
Thus, the value of $\kpv$ when the signal-to-noise is equal to $s$, $\kpv^{S/N = s}$, is given by 
\be
s \, k_{\rm PV}^{S/N=s} \sigma_g =1 \ ,
\ee
which gives in particular the $1\sigma$ value
\be \label{kpvreacheq}
k_{\rm PV}^{S/N=1} 
=
\left[
\sum_i \frac{(\mathcal{T}_i^{(1)})^2}{\sigma_i^2}
\right]^{1/2}
\ .
\ee
Values of $\kpv$ below this scale produce a stronger signal, while values above it produce a weaker signal. 

%
\subsection{Bispectrum and trispectrum estimates} \label{bisptrispest}

We start by estimating the parity-violating bispectrum quadrupole signals, the analogues of $\mathcal{T}^{(1)}_i$ above.  Here, we will do the calculation for a representative shape and apply that correction to all shapes, but of course one can easily extend this to get the exact expressions for all shapes.  First we factor out the $\hat z$ dependence as, for example, (with $\hat n = \kvec_1 \times \kvec_2 / | \kvec_1 \times \kvec_2|$)
\be
B^{r,-} ( \kvec_1 , \kvec_2 , \kvec_3 ; \hat z )  = (\hat k_1 \cdot \hat z ) (\hat n \cdot \hat z ) B^{r,-}(k,a) \ ,
\ee
where $B^{r,-}(k,a) $ is the remaining factor, and we schematically write its full wavevector dependence as simply $k$.  We then plug this expression into the expression for the parity-violating quadrupole, the first line of \eqn{bispquadspv} for example, to get
\begin{align}
\begin{split}
\bar B^{r,-}_{\rm quad} ( k , a)  = 5 \sqrt{3} B^{r,-}(k,a)  \int \frac{d^2 \hat z}{4 \pi} (\hat k_1 \cdot \hat z )^2 (\hat n \cdot \hat z )^2   = \frac{B^{r,-}(k,a)}{\sqrt{3}} \ , 
\end{split}
\end{align}
so we see that we should divide by $\sqrt{3}$ to get the contribution to the quadrupole.  Given the explicit expressions in this work, one can easily work out all of the exact quadrupoles, but we have checked that at leading order in $f$, $1 / \sqrt{3}$ is a representative factor, and is good enough for our order-of-magnitude estimates here.

Next, we will estimate the bispectrum quadrupole errors.  First we will rescale the power spectrum errors by the ratio of the bispectrum signal-to-noise to the power spectrum signal-to-noise, and then we will convert that to the bispectrum quadrupole errors.  We start with the cumulative signal-to-noise up to $k_{\rm max}$ for the power spectrum 
\be \label{snpsum}
\left( S/N \right)^2_P ( k_{\rm max} , a )  = \sum^{k_{\rm max}}_{k} \left( \frac{P(k ,a)}{\sigma_P(k ,a)} \right)^2 \ ,
\ee
where
\be
\sigma_P(k,a)^2 = \frac{4 \pi^2}{k^2 V_{\rm eff} \delta k} \left[ P(k,a) + \frac{1}{\bar n_t } \right]^2 \ ,
\ee
and in real space, we can take $P(k,a) = b_1^2 P_{11}(k,a)$.  Next, we use that, in the perturbative regime neglecting shot noise (we will correct for this later), we can estimate the cumulative signal-to-noise up to $k$ for the bispectrum in terms of that for the power spectrum as \cite{Spezzati:2025zsb}
\be \label{snptob}
\left( S/N \right)^2_B ( k , a ) \sim  2 \Delta^2 ( k , a ) \left( S/N \right)^2_P ( k , a )  \ , 
\ee
where
\be \label{delta2}
\Delta^2 ( k , a ) \equiv \int_0^k \frac{dq}{2 \pi^2} q^2 P_{11} ( q , a ) \ . 
\ee
The cumulative signal-to-noise of a bispectrum multipole in the diagonal Gaussian approximation can be written as
\be \label{longestside}
\left( S/N \right)^2_B ( k_{\rm max} , a )  = \sum_{k_1}^{k_{\rm max}} \sum_{k_2}^{k_1} \sum_{k_3}^{k_2}  \Theta_H(k_2+k_3 - k_1 ) \left|  \frac{B(k_1, k_2 , k_3, a)}{\sigma_B(k_1,k_2,k_3,a)} \right|^2  \ ,
\ee
where the Heaviside theta function $\Theta_H$ enforces the triangle condition.  The sums run over bins of side lengths, and the ordering counts each triangle once. The uncertainty $\sigma_B$ already includes the number of Fourier triangles contributing to each bin (including different orientations).  In order to get order-of-magnitude estimates, we replace the full signal by one that only depends on the largest side, i.e $B(k_1, k_2 , k_3, a) \rightarrow B(k_1 , a)$, to get 
\be \label{snbapprox}
\left( S/N \right)^2_B ( k_{\rm max} , a )  \sim \sum_{k}^{k_{\rm max}}  \left| \frac{B(k,a)}{\tilde \sigma_B ( k , a)} \right|^2 \ ,
\ee
where 
\be
\frac{1}{\tilde \sigma_B ( k , a)^2} = \sum_{k_2}^{k} \sum_{k_3}^{k_2}  \Theta_H(k_2+k_3 - k ) \frac{1}{\sigma_B(k,k_2,k_3,a)^2} \ , 
\ee
such that \eqn{snbapprox} has the interpretation that the contribution from a given $k$ represents the combined information from all triangle configurations whose largest side lies in that bin.  We note that there is no particular justification for the replacement $B(k_1, k_2 , k_3, a) \rightarrow B(k_1 , a)$, and in a full calculation, this will not be possible.  However, for the purposes of our estimates, it still captures the derivative suppression well enough.  

Next, using \eqn{snbapprox} and \eqn{snptob}, we have that the contribution from a fixed $k$ bin is, still ignoring shot noise, 
\begin{align}
\begin{split} \label{ptoberrors}
\left| \frac{B(k,a)}{\tilde \sigma_B ( k , a)} \right|^2 & \approx   \left( S/N \right)^2_B ( k+\delta k/2, a )  - \left( S/N \right)^2_B ( k - \delta k/2, a )   \\
& \approx  \delta k \frac{d}{dk} \left( 2  \Delta^2 ( k , a ) \left( S/N \right)^2_P ( k , a )  \right)   \\
& \approx \frac{2 k^2 \delta k P_{11} ( k , a ) }{2 \pi^2} \left( S/N \right)^2_P ( k , a )  + 2 \Delta^2 ( k , a ) \left( \frac{P(k ,a)}{\sigma_P(k ,a)} \right)^2  \ ,
\end{split}
\end{align}
where we used that
\be
\delta k \frac{d}{dk}\left( S/N \right)^2_P ( k , a )  \approx  \left( \frac{P(k ,a)}{\sigma_P(k ,a)} \right)^2  \ . 
\ee
The above expression is approximately true when ignoring shot noise (since \eqn{snptob} is approximately true when ignoring shot noise).  To approximately include the effect of shot noise, we notice that $\tilde \sigma_B^2$ contains one more power of the power spectrum than $\sigma_P^2$.  Thus, we can use \eqn{ptoberrors} including the shot noise in $\sigma_P^2$, but we should add one extra factor to account for the extra power spectrum in $\tilde \sigma_B^2$.  Thus, we will take
\be
\left| \frac{B(k,a)}{\tilde \sigma_B ( k , a)} \right|^2  \sim \left( \frac{1}{1 + 1 / (\bar n_t P(k,a)) }  \right) \left( \frac{k^2 \delta k P_{11} ( k , a ) }{ \pi^2} \left( S/N \right)^2_P ( k , a )  +2  \Delta^2 ( k , a ) \left( \frac{P(k ,a)}{\sigma_P(k ,a)} \right)^2   \right)  \ . 
\ee

As the final step to estimating the quadrupole error $\tilde \sigma_B^{\rm quad} $, we neglect the angular dependence of the Gaussian covariance. With our multipole normalization, the quadrupole variance is then the standard $2 \ell + 1 = 5$ times the reference monopole variance, giving
\be
\left| \frac{B(k,a)}{\tilde \sigma_B^{\rm quad} ( k , a)} \right|^2  \approx \frac{1}{5} \left| \frac{B(k,a)}{\tilde \sigma_B ( k , a)} \right|^2 \ . 
\ee

We now consider the scaling templates for our parity-violating signals, see for example \eqn{brmtest}.  Although these scalings capture the overall momentum dependence, they of course miss any dependence on the specific momentum configurations.  In order to account for the fact that the signal might actually be smaller or larger than the naive scaling (because of various cancellations, squeezed-limit enhancements, etc.), we include an overall correction factor $\epsilon_{\rm shape}^2$ by computing the sum over configurations of the full parity-violating signal squared divided by the sum over configurations of the leading tree-level signal squared, i.e.
\be \label{epsshape}
\epsilon_{\rm shape}^2 ( k,a)  \left| \frac{\mathcal{T}^{(1)}(k,a)}{\mathcal{T}_{\rm tree}(k,a)} \right|^2_{\rm scaling} = \frac{ \sum_i N_i |\mathcal{T}^{(1)}(i,a)|^2 }{  \sum_i N_i \mathcal{T}_{\rm tree}(i,a)^2} \ ,
\ee
where $\mathcal{T}^{(1)}$ is the full parity-violating theory template (either bispectrum quadrupole or real-space trispectrum, for example the quadrupole of \eqn{bpvshapeexp}), and $\mathcal{T}_{\rm tree}$ is the full leading tree-level expression.  For the bispectrum, the numerator uses the parity-odd quadrupole $(2,4)$, the denominator uses the parity-even tree-level monopole, and the squared scaling ratio on the left includes the factor $1/3$ appearing in \eqn{kpvbispest}.

The sum over $i$ is the sum over all bins that have a maximum external wavenumber $k$, and $N_i$ is the number of Fourier configurations contributing to bin $i$.  We include this factor because, for example, there are many fewer Fourier configurations contributing to a squeezed bin than to a bin where all of the external wavenumbers are comparable.  More explicitly, fixing $k_1 = k$, in the continuum limit we have, up to overall factors that cancel in \eqn{epsshape},
\begin{align}
\begin{split}
\text{bispectrum:} \quad & \sum_i N_i \ \rightarrow \ \int dk_2 \, dk_3 \, k_1 k_2 k_3 \ , \\
\text{trispectrum:} \quad & \sum_i N_i \ \rightarrow \ \int dk_2 \, dk_3 \, dk_4 \, dK_{12} \, d\phi \, k_1 k_2 k_3 k_4 \ ,
\end{split}
\end{align}
where $K_{12} \equiv | \kvec_1 + \kvec_2 |$ is the length of one of the diagonals of the quadrilateral, and $\phi$ is the angle between the two triangles sharing that diagonal.  These measures follow simply from integrating over the Fourier wave vectors subject to momentum conservation and integrating out the overall orientation of the configuration.  We integrate over all allowed configurations satisfying $k = k_1 \geq k_2 \geq k_3 \geq k_{\rm min}$ for the bispectrum and $k = k_1 \geq k_2 \geq k_3 \geq k_4 \geq k_{\rm min}$ for the trispectrum, with $k_{\rm min} = 0.01 \unitsk$.

Thus, $\epsilon_{\rm shape}$ approximately captures how much of the scaling template signal is actually present over the full set of configurations.\footnote{For the purposes of our numerical estimates, we make the replacements $\partial t_{\theta_I}/\partial \log k \rightarrow t_{\theta_I}$ and $\partial t_{\delta_I}/\partial \log k \rightarrow t_{\delta_I}$ in the scaling relations \eqn{brmtestiso2} and \eqn{finalisoscalings}, since the suppression associated with differences of transfer functions evaluated at different wavenumbers is already accounted for by the full templates entering the calculation of $\epsilon_{\rm shape}$.}  The tree-level expressions on the right-hand side of \eqn{epsshape} depend on the biases $b_i$, which we do not know for all of the samples that we consider in this work, so we fix $b_1$ from \tabref{paramstab} and sample the remaining biases uniformly in the interval $[-b_1 , b_1]$ and take the median value of $\epsilon_{\rm shape}$.  For each loop order, we evaluate $\epsilon_{\rm shape}$ at $k = k_{\rm max}^{\ell L}(a)$ and use this value for all bins entering our signal-to-noise estimate.

This gives our final estimate of the sensitivity to $\kpv$, using \eqn{kpvreacheq} to estimate the value when the signal-to-noise is equal to one, $k_{\rm PV}^{S/N = 1}$, as a function of the loop order $\ell L$ up to which the data are sensitive, as  
\be \label{kpvbispest}
k_{\rm PV}^{S/N = 1} (a;\ell L)
\simeq
\epsilon_{\rm shape}(k_{\rm max}^{\ell L},a) \left[
\sum_{k}^{k_{\rm max}^{\ell L}(a)}
\frac{
\displaystyle \frac{1 }{3}
\left|
\frac{\kpv B^{r,-}(k,a)}
{B_{t,r,+}^{\rm tree}(k,a)}
\right|^2
}{
\displaystyle
\left[
\frac{\tilde\sigma^{\rm quad}_B(k,a)}
{B_{t,r,+}^{\rm tree}(k,a)}
\right]^2
}
\right]^{1/2}
\ .
\ee
The quantity $k_{\rm PV}^{S/N = 1}$ is the value of $\kpv$ when the expected signal is comparable to data error, and values $\kpv < k_{\rm PV}^{S/N = 1}$ produce a larger signal, and are thus easier to measure.    For the templates $B^{r,-}(k,a)$, we use the estimated scalings found in \secref{pvbispsec}.

We can do a very similar set of approximations to find an estimate for the sensitivity of the trispectrum to $\kpv$.  First, we note that \cite{Spezzati:2025zsb} 
\be \label{snptob2}
\left( S/N \right)^2_T ( k , a ) \sim C_T  [\Delta^2 ( k , a ) ]^2 \left( S/N \right)^2_P ( k , a )  \ , 
\ee
for $C_T \sim \mathcal{O}(1)$ (we take $C_T = 2$ below to be the same coefficient as for the bispectrum).
This gives (again assuming no shot noise)
\begin{align}
\begin{split} \label{ptoterrors}
\left| \frac{T(k,a)}{\tilde \sigma_T( k , a)} \right|^2  &\approx  4 \Delta^2 ( k , a ) \frac{k^2 \delta k P_{11} ( k , a ) }{2 \pi^2} \left( S/N \right)^2_P ( k , a )  +2 [\Delta^2 ( k , a )]^2 \left( \frac{P(k ,a)}{\sigma_P(k ,a)} \right)^2  \ .
\end{split}
\end{align}
Now, to make an approximate correction to include shot noise, we notice that $\tilde \sigma_T^2$ contains two more powers of the power spectrum than $\sigma_P^2$.  Thus, we can use \eqn{ptoterrors} including the shot noise in $\sigma_P^2$, but we should add two extra factors to account for the extra power spectra in $\tilde \sigma_T^2$, i.e. 
\begin{align}
\begin{split} \label{ptoterrorsshot}
\left| \frac{T(k,a)}{\tilde \sigma_T( k , a)} \right|^2  &\sim \left(  \frac{1}{1 + 1/(\bar n_t P(k,a))}\right)^2   \\
& \quad \times \left[ 4 \Delta^2 ( k , a ) \frac{k^2 \delta k P_{11} ( k , a ) }{2 \pi^2} \left( S/N \right)^2_P ( k , a )  +  2 [\Delta^2 ( k , a )]^2 \left( \frac{P(k ,a)}{\sigma_P(k ,a)} \right)^2  \right]  \ .
\end{split}
\end{align}
Thus, our final estimate for $\kpv$ is
\be \label{kpvtrispest}
k_{\rm PV}^{S/N=1}(a;\ell L)
\simeq
\epsilon_{\rm shape}(k_{\rm max}^{\ell L},a) \left[
\sum_{k}^{ k_{\rm max}^{\ell L}(a)}
\frac{
\displaystyle
 \left|
\frac{\kpv T_-(k,a)}
{T_{t,+}^{\rm tree}(k,a)}
\right|^2
}{
\displaystyle
\left[
\frac{\tilde\sigma_T(k,a)}
{T_{t,+}^{\rm tree}(k,a)}
\right]^2
}
\right]^{1/2}
\ .
\ee
For the templates $T_-(k,a)$, we use the estimated scalings found in \secref{pvsec}.

\end{appendix}

%
%
%
%

 \bibliographystyle{JHEP}
 \small
\bibliography{references_3}

 \end{document}